\documentclass[11pt]{article}
\usepackage[margin=1in]{geometry}
\usepackage[T1]{fontenc}
\usepackage{lmodern}
\usepackage{graphicx}
\usepackage{amsmath}
\usepackage{booktabs}
\usepackage{array}
\usepackage{pdflscape}
\usepackage{float}
\usepackage[hidelinks,hyperfootnotes=false]{hyperref}
\usepackage[numbers,super,sort&compress]{natbib}
\usepackage{url}
\title{Conflict-of-interest rules in grant review can be gamed}
\author{Haining Wang and Jing Su\\
\small Department of Biostatistics and Health Data Science, Indiana University School of Medicine,\\
\small Indianapolis, Indiana, USA}

\date{}

\begin{document}
\maketitle
\begingroup
\renewcommand{\thefootnote}{}
\footnotetext{Corresponding authors: \href{mailto:hw56@iu.edu}{hw56@iu.edu} (H.W.) and \href{mailto:su1@iu.edu}{su1@iu.edu} (J.S.)}
\endgroup

\begin{abstract}
Conflict-of-interest rules aim to protect impartiality but can let applicants exclude a reviewer by recruiting someone from that reviewer's institution.
Whether applicants exploit this opportunity and with what consequences remain unclear.
We analyzed over 57,000 funded applications in the US, the UK, and Switzerland.
Across all four funders, opportunities to exclude closely matched reviewers were common.
At the US National Institutes of Health (NIH), applicants appeared to recruit more often from recently listed reviewers' institutions than from former reviewers' institutions, even when recruitment meant sharing grant leadership, one of the costliest ways to trigger recusal.
For the three best-matched reviewers' institutions, the excess was 4.5 per 1,000 institutions (95\% CI $-0.5$ to 9.3) and 2.6 after adjustment for prior collaboration and funding.
For a funding-line proposal, historical review scores suggest that excluding a reviewer who would score it two points too harshly on NIH's nine-point scale could raise its funding chances from 23\% to 50\%.
Panels generally stood to lose less expertise from institutional ties than from recent collaborations. Targeted recruitment could make institutional exclusions just as costly.
Funders could protect expertise by adopting practices in use elsewhere, including substitute reviewers, less predictable panel membership, and narrower conflict rules.
\end{abstract}

\section{Main}
Grant review requires both expertise and impartiality. Securing one can come at the expense of the other \citep{li2017expertise}.
Excluding an applicant's collaborators can remove scientists who know the work well. Yet applicants with ties to reviewers have fared better than comparable applicants \citep{wenneras1997nepotism,sandstrom2025reliability}.
To protect impartiality, funders often adopt bright-line rules for conflicts of interest \citep{lee2013bias,baldwin2026referees,kaplow1992rules}.
The US National Institutes of Health (NIH), for example, excludes reviewers who share an institution (typically a school within a university) with anyone in a major role on the application (the institutional tie). It also excludes reviewers who have collaborated or published with that person in the past three years (the collaborative tie) \citep{nih_coi,gallo2016frequency}.

\begin{figure}[!tp]
\centering
\makebox[\textwidth][c]{\includegraphics[page=1,width=180mm]{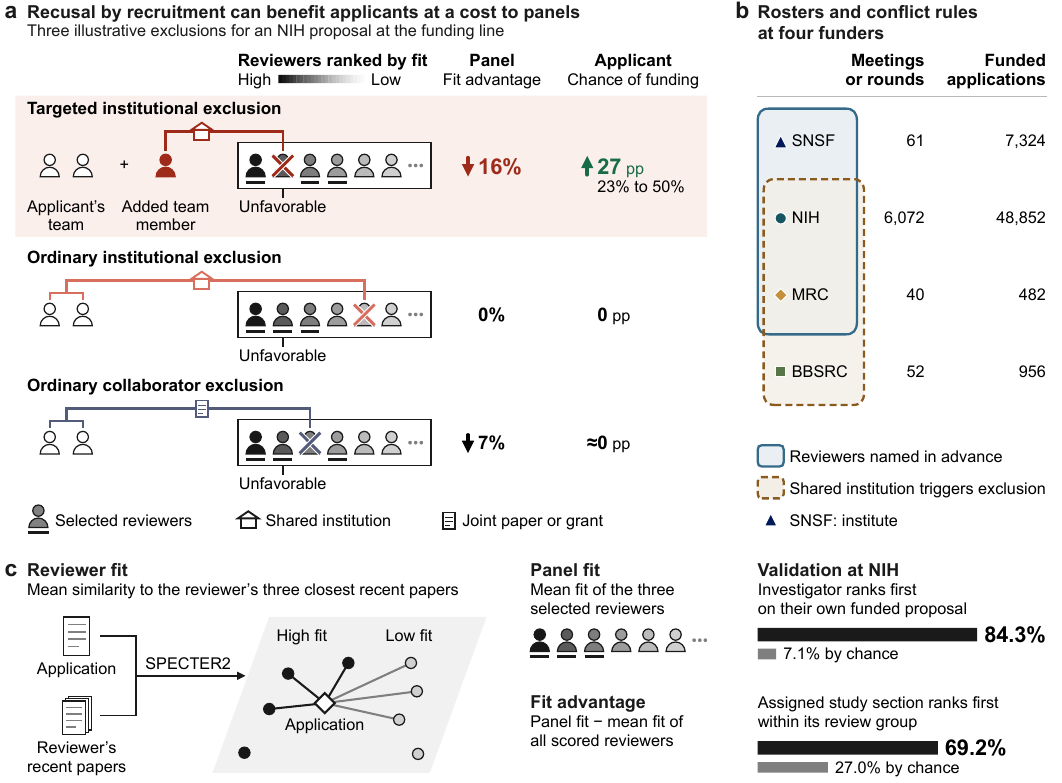}}
\linespread{1}\let\normalsize\footnotesize
\caption{\textbf{Recusal by recruitment and study design.}
\textbf{a}, Three illustrative exclusions for an NIH proposal at the funding line. Recruiting someone from the unfavorable reviewer's institution disqualifies that reviewer. In the other two examples, an existing institutional or collaborative tie disqualifies someone else. Underlines mark the three best-matched eligible reviewers. The panel's fit advantage is their mean fit minus the roster mean. For each example, we excluded only the reviewer at the indicated rank. Across 48,726 NIH applications, we divided the total loss in panel fit by the total initial fit advantage. We averaged funding probabilities across these same applications. Figure~\ref{fig:oppprice}a excludes all reviewers covered by each conflict. At a 10\% funding rate, the funding line falls near the 96th percentile of proposal quality. Excluding a reviewer who scores the proposal two points too harshly on NIH's nine-point scale would raise its chance of funding from 23\% to 50\% (27 percentage points, pp). This reviewer ranks second here and first in Fig.~\ref{fig:incentive}.
\textbf{b}, NIH, MRC, and BBSRC treat a shared institution as a conflict. At NIH, this typically means a school within a university. At SNSF, we counted shared institutes. NIH, MRC, and SNSF name reviewers in advance. BBSRC lists potential reviewers, only some of whom attend. Extended Data Figs.~\ref{fig:flow} and~\ref{fig:flowother} trace application selection at NIH and the other three funders, respectively. Extended Data Tables~\ref{tab:cohort}--\ref{tab:price} report sample sizes by analysis.
\textbf{c}, We used SPECTER2 to compare the application's title and abstract with each reviewer's papers from the preceding five years. Lines connect the application to each reviewer's three closest papers. Bars show how often investigators ranked first among standing reviewers for their own funded applications (2,960 reviewer--application pairs) and how often the assigned study section ranked first within its review group (1,988 applications). Gray bars show chance.}
\label{fig:design}
\end{figure}

A rule that limits funders' discretion can give applicants a say in who reviews their work.
An applicant's existing collaborations typically predate the funding cycle, whereas recruiting a team member can create an institutional conflict immediately.
An applicant who expects a reviewer to be unduly harsh could trigger recusal by recruiting a colleague from that reviewer's institution for a major role (Fig.~\ref{fig:design}a).
The applicant can disclose the affiliation in full and let the funder enforce the rule.
We call this strategy `recusal by recruitment'.

What applicants stand to gain depends on how the reviewer would judge the proposal. What the panel stands to lose depends on who can take that reviewer's place.
For the panel, an institutional exclusion might seem less costly than a collaborative one.
Recent collaborators typically work on related problems, whereas two researchers at the same university may work in entirely different fields.
Yet the breadth of a university also gives applicants more ways to exclude a particular expert.
How readily applicants can exploit these rules and how much is at stake for either side remain unclear \citep{li2017expertise,fuchs2026homophily,onishi2022ties,xu2019strategyproof,jecmen2023bidding}.

Funders differ in how readily applicants can create an institutional conflict, how well applicants can anticipate whom it will exclude, and how easily an excluded expert can be replaced (Fig.~\ref{fig:design}b).
Unlike NIH, the Swiss National Science Foundation (SNSF) considers how closely applicants and reviewers are linked within an institution \citep{snsf_coi}.
At NIH, standing reviewers usually serve on a review committee (study section) for several years \citep{nih_terms2010}, and their names are public \citep{nih_rosters}.
SNSF and the UK's Medical Research Council (MRC) also name reviewers in advance. By contrast, the UK's Biotechnology and Biological Sciences Research Council (BBSRC) lists potential reviewers. Who attends a BBSRC meeting depends in part on the applications received \citep{bbsrc_membership}.
At NIH, temporary reviewers recruited after applications arrive can take the place of excluded experts.

We examined over 57,000 funded applications across these four funders.
To measure the expertise available to each panel, we ranked reviewers by how closely their publications matched each proposal and simulated panels of the three best-matched eligible reviewers (Fig.~\ref{fig:design}c).
For about half of US applications and most UK and Swiss applications, we identified a potential recruit at the institution of the reviewer whose work most closely matched the proposal.

At NIH, such affiliations had tangible consequences for reviewer eligibility.
Among funded applications led jointly by investigators at different institutions, one in five would have lost at least one eligible reviewer solely because of an outside investigator's affiliation.
Even when recruitment meant sharing leadership of a grant, applicants appeared to recruit more often from recently listed reviewers' institutions than from former reviewers' institutions. The difference was not confined to the closest matches and narrowed after adjustment for prior funding and collaboration.

For an applicant, the incentive can be substantial. Based on historical review scores, we estimated that excluding a reviewer who would score a funding-line proposal two points too harshly on NIH's nine-point scale could raise its chance of funding from 23\% to 50\%.
For the panel, the cost depended on whom the applicant targeted. In our NIH simulations, targeting a particular reviewer cost panels little expertise on average. Teams rarely had a way to exclude a given reviewer among the three best matches, but when they did, the loss could be substantial.

We tested how well funders could protect expertise when applicants chose the institution predicted to cause the greatest loss.
At SNSF, narrowing the conflict rule removed most of the loss from ordinary exclusions but left much of the loss from targeting intact when applicants could recruit across a broad field.
At NIH, less predictable panel membership reduced the loss, and adding temporary reviewers roughly halved the share of the panel's fit advantage lost to targeting.

\section{Results}\label{sec:results}

\subsection{Reviewer fit and panel composition}

We measured reviewer fit as the mean similarity between a proposal and the reviewer's three closest recent papers (Fig.~\ref{fig:design}c, Methods).
Investigators should be among the best matches for their own proposals. We tested this prediction at NIH by ranking each investigator alongside the other standing reviewers at the first meeting they attended as a standing member after the award. Investigators ranked first in 84.3\% of cases, compared with 7.1\% by chance.
Reviewer fit also predicted where NIH sent proposals for review. Among study sections in the same integrated review group, the assigned section ranked first in 69.2\% of cases, compared with 27.0\% by chance (Extended Data Fig.~\ref{fig:validation}).

NIH assigns at least three reviewers to each application but does not disclose individual assignments \citep{nih_gps_review,nih_first_level}.
We therefore simulated panels of the three eligible standing reviewers whose research best matched each proposal and filled vacancies in order of fit (Fig.~\ref{fig:design}a).
In the UK and Switzerland, we assessed expertise only among members of the committees, boards, and councils that consider applications after external review.

Panel fit was the mean fit of the three selected reviewers. Selecting reviewers for their expertise gives a panel an advantage over a random selection from the same roster.
We measured this \textit{fit advantage} as the difference between panel fit and the roster mean. The cost of an exclusion was the share of that advantage lost after replacement.

\subsection{The cost of impartiality}

\begin{figure}[!tp]
\centering
\makebox[\textwidth][c]{\includegraphics[page=2,width=180mm]{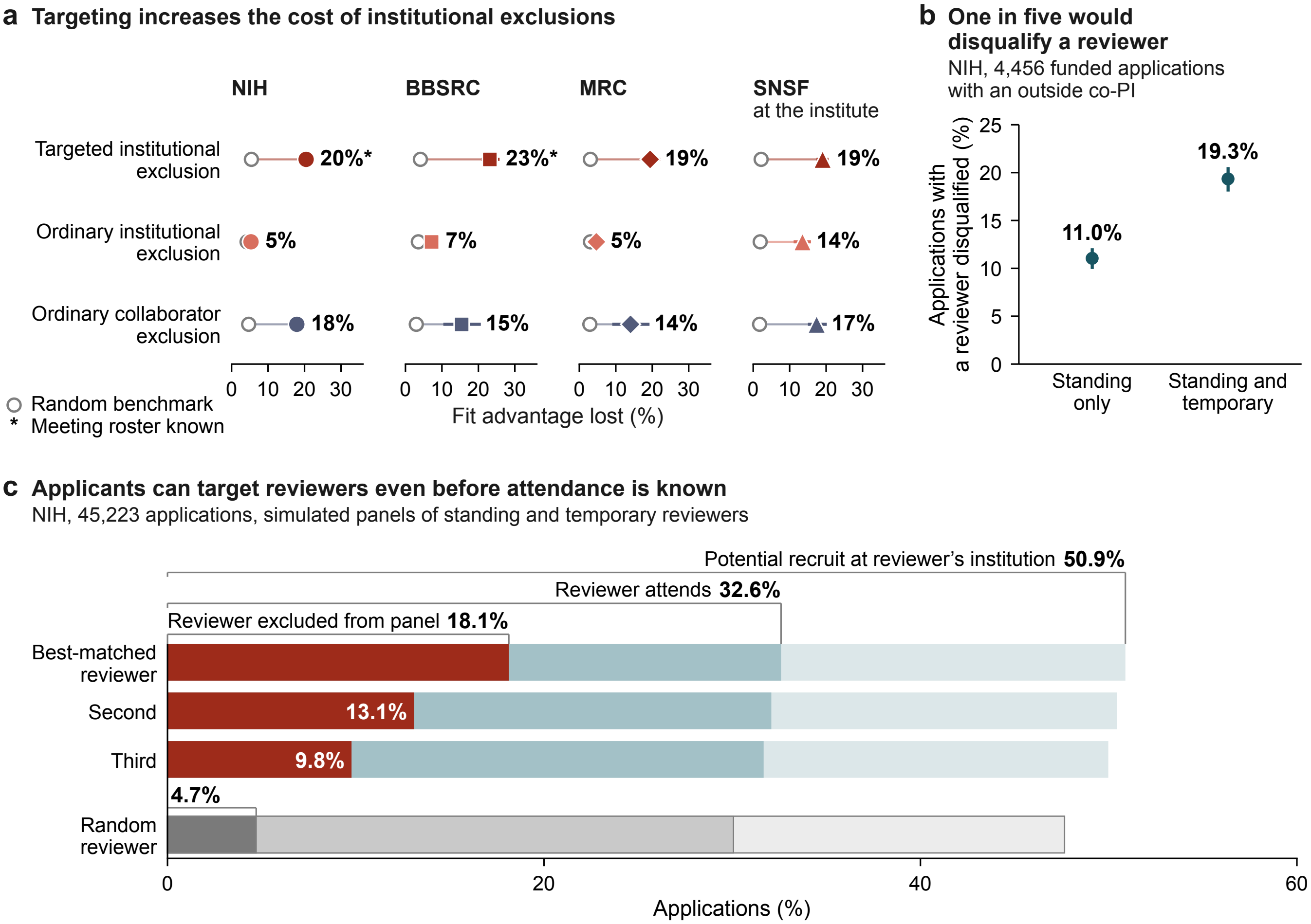}}
\linespread{1}\let\normalsize\footnotesize
\caption{\textbf{Recusal by recruitment across four research funders.}
\textbf{a}, Share of the panel's fit advantage lost to each type of exclusion. The advantage is the difference between the mean fit of the three panel members and the roster mean. Ordinary exclusions cover applications affected by the tie. For targeting, we chose the most costly exclusion among outside institutions with a potential recruit (institutes at SNSF). We used meeting rosters at NIH and BBSRC, board membership on the meeting date as a proxy for attendance at MRC, and membership at the deadline at SNSF. Open symbols show random removal of the same number of reviewers for ordinary exclusions and random choice among eligible institutions for targeting.
\textbf{b}, Of 4,456 funded NIH applications with an outside co-PI, 862 would have lost at least one otherwise eligible standing or temporary reviewer solely because of an outside co-PI's affiliation. These included 492 applications that would have lost a standing reviewer.
\textbf{c}, Each bar shows nested shares of all 45,223 NIH applications. From light to dark, the target's institution had a potential recruit, the target also attended, and recruitment would have excluded the target from the simulated panel. We used two separate sets of five papers per reviewer to rank targets on rosters from the year before the due date and to select panel members. Gray bars show a randomly chosen target.
Error bars in \textbf{a} and \textbf{b} show 95\% confidence intervals.}
\label{fig:oppprice}
\end{figure}

At NIH, excluding reviewers from a team member's institution ordinarily cost panels little more expertise than removing reviewers at random. Excluding recent collaborators cost much more (Fig.~\ref{fig:oppprice}a).

Among applications affected by the institutional tie, panels lost 5.3\% of their fit advantage (95\% CI 4.8 to 5.9), compared with 4.3\% when we removed the same number of eligible reviewers at random.
For exclusions of recent collaborators, the corresponding losses were 17.9\% (95\% CI 16.8 to 18.9) and 4.7\%.

The difference lay in which reviewers the rules excluded.
Reviewers linked only by a shared institution ranked first in fit about as often as expected by chance. Recent collaborators ranked first more than twice as often as expected, even after we set aside papers coauthored with any of the application's principal investigators (PIs) (Extended Data Fig.~\ref{fig:reach}).

At both UK funders, panels also lost more expertise to collaborative ties than to institutional ties.
At SNSF, where we defined institutional ties at the institute level, even ordinary institutional exclusions were costly. Among affected applications, panels lost 13.5\% (95\% CI 11.5 to 15.4) of their fit advantage, compared with 1.9\% at random (Extended Data Table~\ref{tab:price}).

Recruitment gives applicants some control over which reviewers become ineligible. To assess the risk to panels, we identified the institution whose exclusion was predicted to cost the most expertise.

At NIH, we assumed that applicants knew the meeting roster. We set aside reviewers whose existing ties would disqualify them regardless of whom the team recruited (\textit{fixed ties}). We then considered outside institutions with both an eligible reviewer and a potential recruit funded through the same study section in the preceding five years (Methods).

Targeting cost panels about a fifth of their fit advantage at all four funders (Fig.~\ref{fig:oppprice}a). Across 45,385 NIH applications, panels of standing reviewers lost 20.4\% of their fit advantage under targeting, compared with 5.5\% when we chose at random from the same institutions.
At BBSRC, MRC, and SNSF, where potential recruits had been funded in the same broad field, losses under targeting ranged from 19.0\% to 23.1\%.

\subsection{Opportunity for gaming}

Among 48,852 funded NIH applications for major research grants (R01 and R37) in fiscal years 2014--2026, 4,456 (9.1\%) included an additional principal investigator (co-PI) from another institution.
In 862 of these applications (19.3\%, 95\% CI 18.0 to 20.6), an outside co-PI's affiliation alone would have disqualified at least one standing or temporary reviewer at the meeting (Fig.~\ref{fig:oppprice}b).

We next assessed whether applicants could exclude a particular reviewer by recruiting someone from that reviewer's institution.
We identified a potential recruit at the best-matched reviewer's institution for about half of NIH applications, 82.2\% of BBSRC applications, and 72.0\% of MRC applications (Extended Data Fig.~\ref{fig:edopportunity}a).
At SNSF, the share fell from 66.5\% to 22.7\% when we narrowed the search from the proposal's broad field to its own discipline (\hyperlink{si-snsf-discipline}{Supplementary Information}).

A reviewer listed before submission may never see the proposal. At NIH, we selected targets from study section rosters in the year before the due date and formed panels from the standing and temporary reviewers who subsequently attended.
Across 45,223 applications, recruitment could have displaced the best match on the earlier rosters from the simulated panel in 18.1\% of cases (95\% CI 17.3 to 18.9), compared with 4.7\% for a randomly chosen reviewer (Fig.~\ref{fig:oppprice}c).

Yet in 70\% of the outside co-PI roles we could trace in the NIH coauthorship network, the investigator had already published with another team member (\hyperlink{si-prior-coauthors}{Supplementary Information}).
Restricting recruitment to prior coauthors reduced the share of applications in which applicants could displace the best match from 18.1\% to 0.6\% (Extended Data Fig.~\ref{fig:edopportunity}b).

\subsection{Incentive for the applicant}

\begin{figure}[!t]
\centering
\makebox[\textwidth][c]{\includegraphics[page=3,width=180mm]{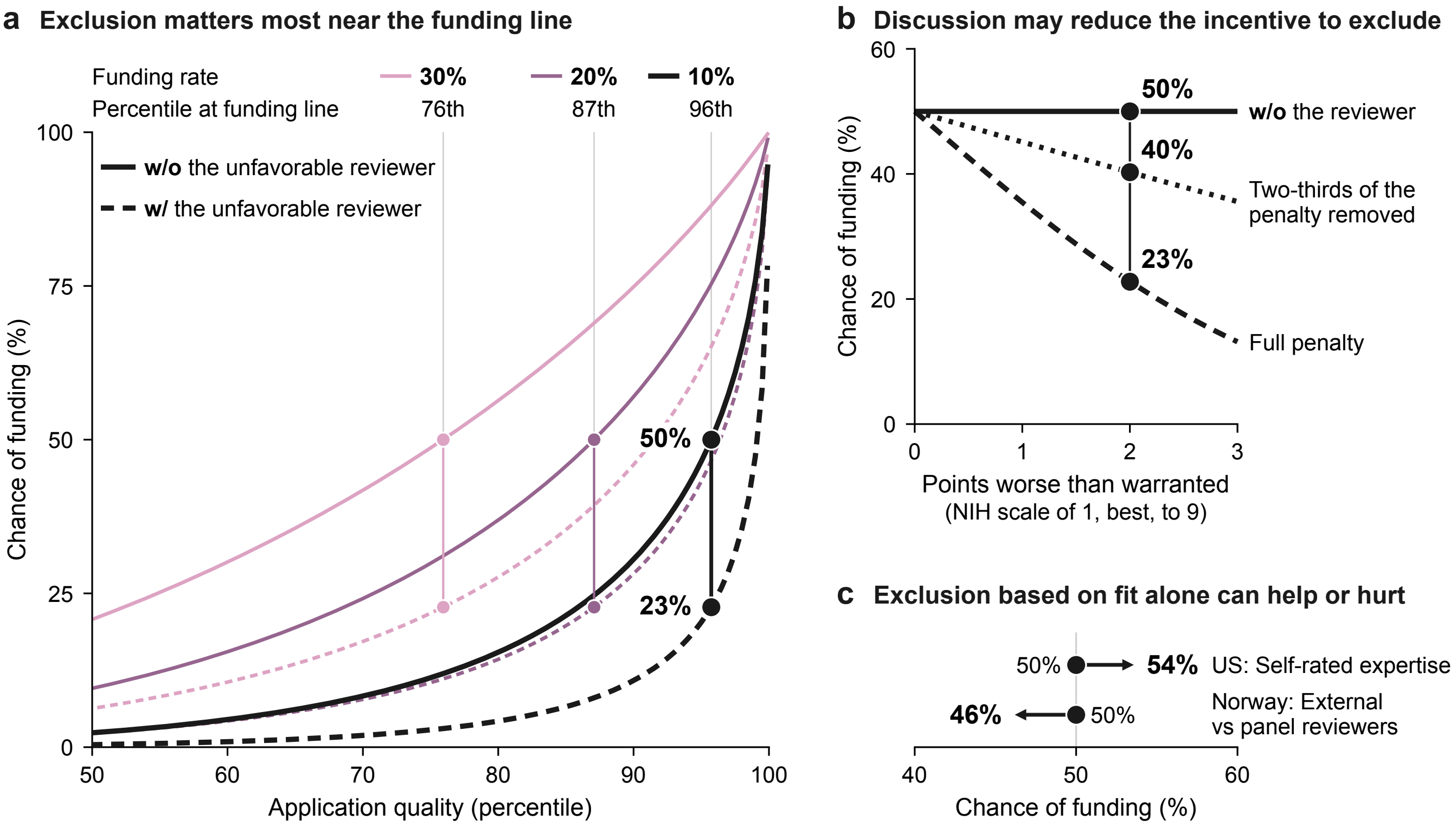}}
\linespread{1}\let\normalsize\footnotesize
\caption{\textbf{Incentives to exclude a reviewer.}
The reviewer ranked fourth by fit replaces the best-matched reviewer.
\textbf{a}, The best-matched reviewer scores the proposal two points worse than warranted on NIH's scale of 1 (best) to 9. The deviation has its full effect on the mean of three scores. From light to dark, curves show funding rates of 30\%, 20\%, and 10\%. Vertical segments compare the chances of funding with (dashed) and without (solid) this reviewer at each funding line (50\% under impartial review).
\textbf{b}, For a proposal at the funding line, discussion may reduce the penalty that a harsh review imposes on the mean score. The curves show the chance of funding if the full penalty remains (dashed), if discussion removes two thirds of it (dotted), or if the reviewer is excluded (solid).
\textbf{c}, Arrows show how excluding the best-matched reviewer on fit alone changes the chance of funding at the funding line. Both estimates use the same 47,157 NIH applications. We estimated score shifts from differences in self-rated expertise among US reviewers (Gallo et al.\citep{gallo2016influence}) or from differences between external experts and panel reviewers in Norway (Hesselberg et al.\citep{hesselberg2026disagree}). Each shift applies in full (Methods).}
\label{fig:incentive}
\end{figure}

For an applicant, the value of excluding a reviewer depends on how that reviewer would score the proposal.
Using historical review scores, we estimated that applicants who anticipate an unduly harsh score stand to gain most near the funding line, where a proposal has an even chance of funding under impartial review (Fig.~\ref{fig:incentive}a).

On NIH's nine-point scale, two points can separate an `excellent' score (3) from a `good' one (5) \citep{nih_scoring2015}.
If one of three reviewers scored a funding-line proposal two points too harshly and the penalty carried through in full, excluding that reviewer would raise the estimated chance of funding from 23\% to 50\%.

{\interlinepenalty=10000
Reviewers on the same panel tend to agree more after discussion \citep{erosheva2020nih,pier2017comments}. Yet their scores can converge without changing the mean.
Even if discussion removed two thirds of the penalty, excluding the reviewer would still raise the chance of funding from 40\% to 50\% (Fig.~\ref{fig:incentive}b).\par}

Excluding a reviewer on the basis of expertise alone could backfire.
At a US funder, reviewers who rated their own expertise higher scored the same application less favorably \citep{gallo2016influence}. In Norway, by contrast, external experts scored the same applications more favorably than panel reviewers did \citep{hesselberg2026disagree}.
For the same NIH proposals at the funding line, excluding the best-matched reviewer would raise the chance of funding from 50\% to 54\% under the US estimate but lower it to 46\% under the Norwegian estimate (Fig.~\ref{fig:incentive}c).

\subsection{Recusal by recruitment in practice}

\begin{figure}[!tp]
\centering
\makebox[\textwidth][c]{\includegraphics[page=4,width=180mm]{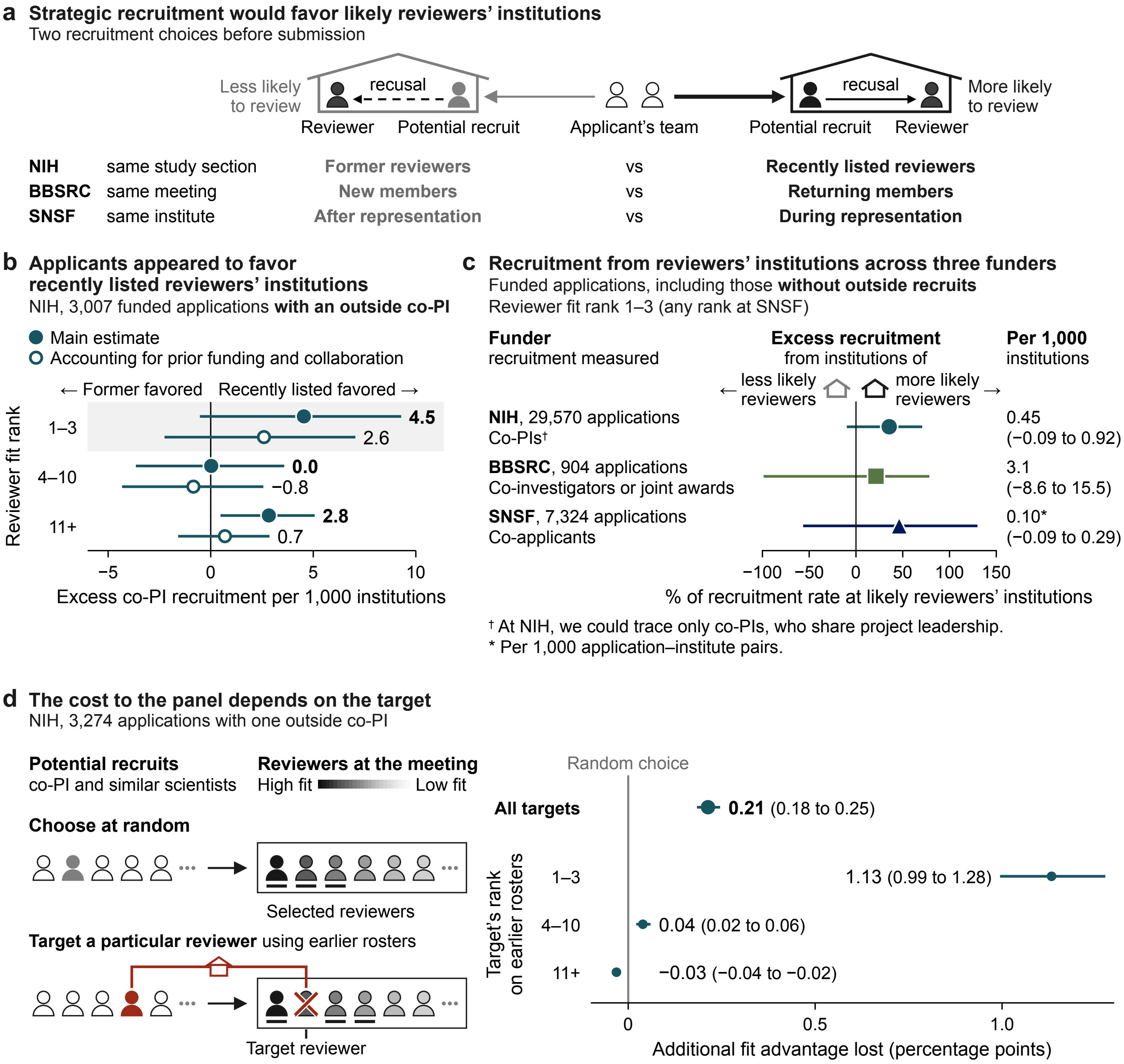}}
\linespread{1}\let\normalsize\footnotesize
\caption{\textbf{Recruitment from reviewers' institutions and panel expertise.}
\textbf{a}, Houses represent institutions. Before submission, applicants could more readily anticipate a reviewer's presence in the group on the right. BBSRC members attended the same meeting. We followed SNSF institutes during and after representation on the Research Council.
\textbf{b}, Recently listed NIH reviewers appeared on rosters within a year of the deadline and former reviewers last appeared one to three years earlier. Each institution took its best-matched reviewer's rank. Estimates adjust for application, institution size, and reviewer publication count (filled circles), then also for prior funding and collaboration (open circles).
\textbf{c}, We counted co-PIs at NIH, co-investigators or joint awards at BBSRC, and co-applicants at SNSF. The adjusted difference (right minus left in \textbf{a}) is shown relative to the rate on the right and per 1,000 institutions (application--institute pairs at SNSF).
\textbf{d}, Filled icons on the left mark the chosen recruit. In this example, targeting the second reviewer brings the fourth onto the panel (underlined). Points show additional loss relative to random choice in percentage points, overall and by the target's rank on earlier rosters. The last row covers 3,146 applications.
Bars show 95\% confidence intervals from resampling NIH study sections (253 in \textbf{b}, 267 in \textbf{c}, 285 in \textbf{d}), 52 BBSRC meetings, or 165 SNSF institutes. For MRC, see \protect\hyperlink{si-mrc-use}{Supplementary Information}.}
\label{fig:use}
\end{figure}

We could observe whom applicants recruited, but not whom they hoped to exclude.
NIH's public award records identify investigators who share project leadership but reveal little about those in less demanding roles \citep{nih_exporter}. Applicants appeared to recruit outside co-PIs more often from recently listed reviewers' institutions than from former reviewers' institutions.
To compare institutions active in the same field, we used rosters of the same study section. Recently listed reviewers held a seat in the year before the estimated due date. Former reviewers last served one to three years earlier (Fig.~\ref{fig:use}a). We classified both groups without regard to subsequent attendance.

We could make this comparison for 3,007 funded NIH applications with an outside co-PI. Each institution took the rank of its best-matched reviewer.
For ranks 1--3, the observed recruitment rate was nearly twice as high at recently listed reviewers' institutions as at former reviewers' institutions (12.9 versus 6.9 per 1,000 institutions).
After accounting for differences between applications, institution size, and reviewers' publication counts, the estimated excess was 4.5 per 1,000 institutions (95\% CI $-0.5$ to 9.3). Further adjustment for prior funding and collaboration reduced it to 2.6 ($-2.2$ to 7.1, Fig.~\ref{fig:use}b and Extended Data Table~\ref{tab:duedate}).

The excess extended beyond the closest matches. Among the top three, it was greater when the reviewer did not subsequently serve as a standing member (Supplementary Table~\ref{tab:served}). When institutions gained a standing seat, we found no clear increase in recruitment relative to matched institutions (\hyperlink{si-seatchange}{Supplementary Information}).

To compare recruitment across funders, we included applications with and without outside team members (Fig.~\ref{fig:use}c).
At BBSRC, attendance depends in part on the applications received \citep{bbsrc_membership}, so we compared the institutions of returning and new members at the same meeting.
At SNSF, we compared how often the same institute supplied a co-applicant during and after its representation on the Research Council \citep{snsf_panels,snsf_coi,snsf_reports}.
Neither comparison showed a clear excess of recruitment from likely reviewers' institutions, although both confidence intervals allowed for substantial increases. At MRC, too few applications qualified for a precise estimate (\hyperlink{si-mrc-use}{Supplementary Information}).

The reviewer an applicant most wants to exclude need not be the one the panel can least afford to lose. We therefore simulated the cost of targeting a particular reviewer (Fig.~\ref{fig:use}d).
For each of 3,274 NIH applications with one outside co-PI, we identified up to ten other scientists working on similar topics. These scientists and the actual co-PI formed the pool of potential recruits.

We took each eligible reviewer on earlier rosters in turn as the target. Under random recruitment, teams chose from the full pool. Under targeted recruitment, they chose at random among recruits whose affiliation would disqualify that reviewer. If no recruit could do so, both strategies used the full pool. We measured panel fit at the subsequent meeting.

Compared with random recruitment, targeting increased the share of the panel's fit advantage lost by 0.21 percentage points on average (95\% CI 0.18 to 0.25).
The additional loss was close to zero for lower-ranked targets but reached 1.13 percentage points (95\% CI 0.99 to 1.28) when the target ranked among the three best matches on earlier rosters.
Even in this group, teams could trigger a given reviewer's recusal only 9\% of the time. When they could, targeting that reviewer increased the share lost by 11.9 percentage points (95\% CI 10.9 to 13.1, \hyperlink{si-target-reviewer}{Supplementary Information}).

\subsection{Sources of resilience}

Funders can limit the cost of strategic recruitment without knowing why a team member was recruited. To test each safeguard, we returned to the scenario in which applicants recruited from the institution predicted to cost the panel the most expertise.

\begin{figure}[!htbp]
\centering
\makebox[\textwidth][c]{\includegraphics[page=5,width=180mm]{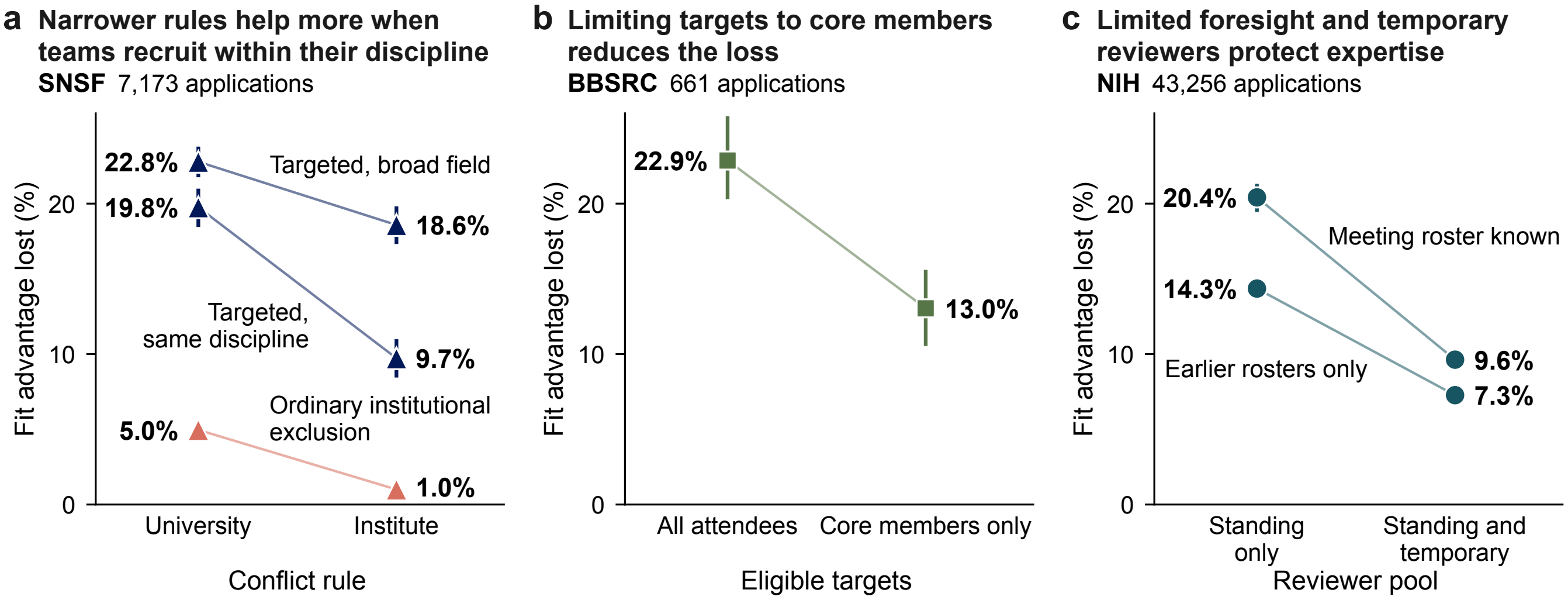}}
\linespread{1}\let\normalsize\footnotesize
\caption{\textbf{Funders can limit the loss of expertise.}
Each panel compares the same applications within one funder. Points show the share of the panel's fit advantage lost to targeted institutional exclusions. At SNSF, light red points show the loss from ordinary institutional exclusions.
\textbf{a}, At SNSF, both rules started from the same panel before any institutional exclusion. We included all applications, counting zero loss when no reviewer was excluded. Fig.~\ref{fig:oppprice}a reports ordinary losses only for affected applications. Narrowing the rule from the university to the institute reduced ordinary losses by 80\%.
\textbf{b}, At BBSRC, applicants knew who would attend in both scenarios. They could target the institution of any attendee or only those of core members who attended.
\textbf{c}, At NIH, we compared panels of standing reviewers with panels drawn from both standing and temporary reviewers. Applicants used either the meeting roster or rosters from the year before the due date.
Error bars show 95\% confidence intervals from resampling field--deadline combinations at SNSF, meetings at BBSRC, and study sections at NIH.}
\label{fig:resilience}
\end{figure}

At SNSF, narrowing the conflict rule from the university to the institute removed most of the loss from ordinary exclusions but left much of the loss from targeted exclusions intact when applicants could recruit across a broad field (Fig.~\ref{fig:resilience}a).

The narrower rule spared many reviewers but few of the best matches. Across the same 7,173 applications, the average number of reviewers excluded by targeting fell from 3.1 to 1.0. Yet among the three best matches before any institutional exclusion, it fell only from 1.2 to 1.0. The rule offered greater protection when applicants had fewer recruitment options. It reduced the loss from targeting by 18\% when applicants could recruit across the broad field and by 51\% when they could recruit only within the proposal's main discipline (\hyperlink{si-snsf-boundaries}{Supplementary Information}).

At BBSRC, experts drawn from a larger pool join core committee members for each meeting \citep{bbsrc_pool,bbsrc_membership}. Even when applicants knew who would attend, restricting their targets to the institutions of attending core members reduced the share of the panel's fit advantage lost to targeting by more than two fifths (Fig.~\ref{fig:resilience}b).

At NIH, uncertainty about who would review the proposal also protected expertise. Across 43,256 applications, relying on earlier rosters rather than the meeting roster reduced the share of the fit advantage lost to targeting by about 30\% for panels of standing reviewers (Fig.~\ref{fig:resilience}c).

Even when the intended reviewer attended, another expert could take their place. NIH recruits temporary reviewers for individual meetings after receiving applications. On the same applications, temporary reviewers improved the panel's initial fit and reduced the loss when an expert was excluded. Together, these effects roughly halved the share of the panel's fit advantage lost to targeting, whether applicants knew the meeting roster or relied on earlier rosters (Fig.~\ref{fig:resilience}c, \hyperlink{si-four-scenarios}{Supplementary Information}).

\section{Discussion}\label{sec:discussion}

Grant applicants can influence who reviews their work even when they disclose every conflict and funders apply the rules as intended.
Recruiting someone from a reviewer's institution can oblige the reviewer to step aside.

An applicant has reason to exclude a harsh reviewer. A panel has reason to retain an expert. The two need not be the same person.
Earlier work at NIH showed that reviewers can be both better informed and more biased when evaluating proposals in their own field \citep{li2017expertise}.
An applicant might welcome the exclusion of a biased reviewer or of a well-informed critic. In either case, the applicant has helped decide whose judgment counts.

NIH asks applicants to justify requests to exclude reviewers. A scientific review officer decides whether to grant them \citep{nih_arf,niaid_arf}.
Recruiting a reviewer's colleague or recent collaborator can make recusal mandatory (\hyperlink{si-collaborators}{Supplementary Information}).
A US district court found that BellSouth hired a judge's relative as counsel to force the judge's recusal \citep{bellsouth2003}.

One way to influence a decision is to change who makes it.
In elections, adding or removing voters to influence the outcome is known as \textit{electoral control} \citep{bartholdi1992control}.
In conference peer review, a procedure can prevent reviewers from advancing their own submissions through strategic scoring, provided the set of conflicts is fixed \citep{xu2019strategyproof}.
In grant review, that set is itself open to strategic choice. Applicants can change it before anyone scores a proposal.

Two scientists at the same university may have little expertise in common. An ordinary institutional exclusion may therefore cost the panel little. Yet an applicant can recruit one scientist to exclude the other. Even when few scientists would make suitable recruits, one may share an institution with a reviewer the panel can ill afford to lose.

A review system can be vulnerable to manipulation yet resilient to the loss of expertise.
Whether applicants can exclude a particular reviewer depends on their ability to create a conflict (\textit{controllability}) and to anticipate whom it will exclude (\textit{foresight}).
What the panel loses depends on whether another expert can take that reviewer's place (\textit{replaceability}).

How much protection a narrower rule offers depends in part on how freely applicants can choose their collaborators.
In our SNSF simulations, applicants able to recruit across a broad field could still cause much of the loss of expertise simply by choosing an institute within the university they had targeted under the broader rule (\hyperlink{si-snsf-boundaries}{Supplementary Information}).
Funders can also protect expertise without making conflicts harder to create.
At NIH, temporary reviewers could fill gaps left by excluded standing reviewers (\hyperlink{si-observed-loss}{Supplementary Information}).
Replacing an expert can protect the panel without removing the applicant's incentive to exclude that expert.

The same scientific networks supply both reviewers and collaborators.
An institution may supply both because its scientists have expertise relevant to the proposal.
At NIH, institutions were already more likely than comparable institutions to supply a co-PI before gaining a standing seat.
Among the three best matches, the excess in recruitment from recently listed reviewers' institutions was greater when the reviewer did not subsequently serve as a standing member.
Recruiting a reviewer's colleague could reflect a search for expertise, an effort to exclude the reviewer, or both.

Excluding the best-matched reviewer could either help or hurt an applicant (Fig.~\ref{fig:incentive}c).
Applicants may know more about a reviewer's likely judgment than public records can reveal.
Even then, uncertainty about who will review the proposal and the cost of recruiting a new team member may deter them from acting \citep{becker1968crime,chetty2011adjustment,kleven2013notches}.
In most outside co-PI appointments we could trace at NIH, the recruit had already published with someone on the team. Yet few applications had such a collaborator at the best-matched reviewer's institution.

At NIH, the most visible route to recusal is also one of the most demanding.
Adding a PI requires sharing authority over the project and submitting a leadership plan \citep{nih_mpi}.
Co-investigators named as senior/key personnel and Other Significant Contributors can trigger the same institutional exclusion without sharing leadership.
Even a letter of support can disqualify its author from reviewing the application \citep{nih_coi2012}.
Strategic recruitment may be most common where it costs applicants the least and leaves the least public evidence.

Conflict rules may also discourage collaboration. An applicant might forgo a collaborator to keep a favorable reviewer. Such omissions could mask recruitment aimed at excluding an unfavorable reviewer.
Conflict rules could thus shape who does the science as well as who judges it.

We observed only funded applications. If excluding an unfavorable reviewer improves an applicant's chances of funding, strategic recruitment could be overrepresented among successful applications.
Missing affiliations and unscored reviewers leave some exclusions unobserved. Our comparison could also miss strategic recruitment if it was rare or concentrated in a few study sections (\hyperlink{si-detection}{Supplementary Information}).

Our estimates of what panels lose and applicants gain depend on how reviewers are assigned and how their scores enter the decision.
NIH publishes meeting rosters but does not identify who reviewed each proposal. We therefore used the three best-matched eligible standing reviewers as a proxy (\hyperlink{si-assignment}{Supplementary Information}).
The full study section's vote could dilute the effect of one unfavorable score. Two panels can give a proposal the same score while drawing on very different expertise. A loss of fit need not imply a worse decision.

Funders can identify where recusals leave gaps in expertise without having to infer anyone's motives.
They could link recorded recusals to the roles and affiliations of contributors listed on all applications, including unsuccessful ones.
For each recusal, they could check whether any eligible reviewer matched the proposal as closely as the excluded expert.
Recurring gaps would identify fields in which funders need more reviewers.

Transparency cuts both ways. Publishing reviewers' names in advance helps applicants anticipate exclusions. Delaying publication \citep{cihr_review,jsps_rule} limits foresight, although earlier rosters may still guide applicants.
After funding decisions, however, greater transparency could help reveal patterns of recruitment. Funders could publish contributors' names, roles, and affiliations, including those of people who simply wrote a letter of support.

Funders can narrow the scope of a conflict rule or assess individual cases. Before narrowing a rule, they could test how much expertise it would preserve when teams recruit within their discipline and when they recruit more widely.
Assessing ties across departments within a university case by case \citep{dfg_coi} could make exclusions harder to predict but may be difficult to administer at scale \citep{kaplow1992rules}.
Expanding the pool of qualified reviewers offers a way to protect expertise while keeping rosters public and recusal automatic. Where gaps recur, funders could recruit specialists through early-career reviewer programs at NIH and the Canadian Institutes of Health Research \citep{nih_ecr,cihr_rit}.

A bright line can make a conflict easy for funders to verify. It can also make one easy for applicants to create.
Protecting impartiality depends in part on how much say applicants have in who steps aside. Preserving expertise depends on who can take their place.

\section*{Methods}\label{sec:methods}

\subsection*{Study design and data}

We linked funded applications to reviewer rosters at four funders. We used reviewers' publications to estimate the expertise panels lost to recusal and historical scores to estimate applicants' chances of funding. We then examined whom applicants recruited and compared safeguards across funders.

NIH RePORTER identified 75,078 new and renewal R01 and R37 awards in fiscal years 2014--2026, including 54,091 reviewed by standing study sections. RePORTER names the section but omits the meeting date. We inferred the review cycle from the award notice month and budget start date (Supplementary Table~\ref{tab:cycle}) and matched each application to a meeting only if its section met once in that cycle. We used standard due dates, one month later for renewals and resubmissions. The final sample included 48,852 applications at 6,072 meetings of 305 sections (Extended Data Fig.~\ref{fig:flow} and Extended Data Table~\ref{tab:cohort}). We checked these assignments against cycles inferred from application numbers (\hyperlink{si-cycle}{Supplementary Information}).

NIH meeting rosters distinguish standing reviewers serving multiyear terms from temporary reviewers recruited for individual meetings \citep{nih_rosters}. We used standing reviewers unless otherwise specified.
At the UK Biotechnology and Biological Sciences Research Council (BBSRC), we used attendance records for 52 committee meetings held after external review in 2018--2022 (956 funded applications) \citep{bbsrc_committees,bbsrc_guide,gtr}.
At the UK Medical Research Council (MRC), four boards funded 482 applications at 40 meetings in 2018--2022 \citep{mrc_meetings,mrc_decisions,gtr}. Membership lists served as a proxy for attendance at 33 meetings covering 387 applications.
At the Swiss National Science Foundation (SNSF), we used the members of the relevant division in office at the call deadline (7,324 funded applications across 61 funding rounds, 2015--2024) \citep{snsf_reports,snsf_data}.
For sample selection and coverage, see Extended Data Fig.~\ref{fig:flowother}, Extended Data Table~\ref{tab:cohort_funders}, and \hyperref[sm:1]{Supplementary Methods S1}.

\subsection*{Reviewer fit and validation}

We linked applicants and reviewers to OpenAlex \citep{priem2022openalex} (\hyperref[sm:1]{Supplementary Methods S1} and \hyperref[sm:2]{S2}). For the main ranking, we compared each proposal with each reviewer's articles and preprints from the five years before the meeting at NIH or the application deadline elsewhere \citep{charlin2013toronto}. We included papers with at most 50 authors. At NIH, we omitted papers coauthored with any principal investigator (PI) on the application to keep collaborations from inflating fit.

We encoded titles and abstracts with SPECTER2 and its proximity adapter \citep{cohan2020specter,singh2023scirepeval,stelmakh2023gold}, using titles alone for papers without abstracts. For each reviewer with at least three eligible papers, we measured fit by averaging the three highest cosine similarities to the proposal. At NIH, we scored 89.6\% of 759,877 standing reviewer--application pairs. Ranked applications had at least five scored reviewers (48,796 of 48,852 at NIH).

We compared SPECTER2, TF-IDF, and MedCPT \citep{jin2023medcpt} at NIH. Using papers predating the award, we tested how often investigators ranked first on their own proposals. We also ranked the assigned study section against others in the same cycle, first across all sections and then within its integrated review group (Extended Data Fig.~\ref{fig:validation}). We chose SPECTER2 because it gave the highest mean reciprocal rank in the initial within-group comparison. All three measures performed similarly on a second, overlapping sample (\hyperref[sm:3]{Supplementary Methods S3}).

\subsection*{Conflicts of interest}\label{sec:flags}

At NIH, reviewers must generally recuse themselves if they share an institution or have recently collaborated with someone in a major role on the application \citep{nih_coi,nih_coi2012}. Public award records identify the contact PI and any additional PIs (co-PIs). We call institutional and collaborative ties identified from public records \textit{visible ties}.

\textit{Institutional tie.}
We counted a tie if a reviewer worked at the applicant institution or shared a co-PI's institution as of the due date.
We treated campuses in different states separately \citep{cfr_52h}.
NIH allows reviewers in one school of a university to review applications from another under certain conditions \citep{nih_coi2012}. At universities with multiple schools in NIH records, we counted a tie if the schools matched or either school was unknown.

Award records identified institutions for 48.2\% of 14,403 co-PI appearances, counting each co-PI once per application. A language model selected affiliations from a closed list using public award and publication records. It saw neither the applicant institution nor the reviewer roster. We checked 1,396 assignments by hand. Final coverage was 95.3\% (\hyperref[sm:2]{Supplementary Methods S2}).

\textit{Collaborative tie.}
We counted a tie if a reviewer and a PI had coauthored an article or preprint with at most 20 authors in the three years before the meeting or had both served as PIs on another NIH grant active during that period.
NIH specifies no numerical author cutoff \citep{nih_coi,nih_coi2012}. We tested other author limits using coauthored papers alone (\hyperref[sm:2]{Supplementary Methods S2}).

Each year we recorded how often each tie occurred and involved the best match. We compared observed ranks with those expected under random allocation of ties within publication-count groups (Extended Data Fig.~\ref{fig:reach} and \hyperref[sm:4]{Supplementary Methods S4}).

\textit{Fixed ties.}
Fixed ties would exclude a reviewer regardless of the recruit's affiliation. At NIH these included a match to the applicant institution, a collaborative tie to any PI, or service as a PI on the application. We broadened institutional matching to avoid attributing existing conflicts to recruitment (\hyperref[sm:2]{Supplementary Methods S2}). We ranked potential targets among standing reviewers without fixed ties.

\textit{Other funders.}
At BBSRC and MRC, we counted a shared research organization as an institutional tie and treated conflicted members as absent from the review \citep{ukri_doi,mrc_meetings}.
SNSF considers institutional size and structure when assessing conflicts \citep{snsf_coi}. We counted a shared institute as an institutional tie.
For comparability, we used a three-year coauthorship window before the deadline at all three funders and also tested a five-year window for opportunity and cost at MRC and SNSF (\hyperlink{si-five-years}{Supplementary Results}).

\textit{Potential recruits.}
We looked for investigators funded at that reviewer's institution (institute at SNSF). At NIH, we considered contact PIs on new or renewal awards reviewed by the same study section and issued in the five years before the due date. We excluded application PIs and standing reviewers at the meeting. For the topic-matched recruits in Fig.~\ref{fig:use}d, see \textit{Targeting a particular reviewer}.

Elsewhere, we excluded application teams and reviewer pool members. At BBSRC, we used awards from the same committee at least two rounds earlier because the preceding round's awards were unknown at the deadline. At MRC, we used the preceding two years of awards from the same board. At SNSF, we considered responsible applicants whose projects in the same division began in the preceding five years (\hyperref[sm:1]{Supplementary Methods S1}).

\subsection*{Cost to the panel}

NIH assigns at least three reviewers per application \citep{nih_gps_review}. We selected the three best-matched eligible reviewers at each funder and filled vacancies in order of fit. Eligible pools comprised NIH standing reviewers, BBSRC attendees, MRC board members, or SNSF division members.

\textit{Independent assessment of fit.}
To assess fit independently of selection, we randomly split papers into two sets, keeping each paper in the same set across reviewers and applications. We sampled five papers per reviewer from each set, omitting reviewers with too few papers in either. The three closest papers in one set determined fit for panel selection, replacements, and institutional targeting. The other set measured fit before and after exclusion. Reversing their roles in 20 splits gave up to 40 evaluations per application (\hyperref[sm:4]{Supplementary Methods S4}).

Each evaluation required at least five scored reviewers on the roster and at least four eligible reviewers after ordinary exclusions or before targeting an institution. We could assess panel fit for 48,726 of the 48,796 ranked NIH applications.

\textit{Loss of fit advantage.}
Panel fit was the mean fit of the three panel members. The roster mean included all scored reviewers, even those ineligible to serve. At NIH, we calculated this mean using only standing reviewers at the meeting, even when temporary reviewers could serve on the panel.

For each application $i$, we averaged panel fit before exclusion ($F_{i,\mathrm{before}}$), panel fit after replacement ($F_{i,\mathrm{after}}$), and roster fit ($\bar F_i$) across the relevant evaluations (\hyperref[sm:4]{Supplementary Methods S4}). We divided the total loss in panel fit by the total initial fit advantage.
\[
\text{Share of fit advantage lost} =
\frac{\sum_i (F_{i,\mathrm{before}}-F_{i,\mathrm{after}})}
     {\sum_i (F_{i,\mathrm{before}}-\bar F_i)}.
\]
An exclusion that left the panel intact contributed zero loss. We pooled losses and initial advantages across applications because an individual panel's fit advantage could be close to zero or even negative on the papers held out for evaluation.

\textit{Ordinary exclusions.}
We assessed institutional and collaborative ties separately. Reviewers with both ties counted as collaborators. We excluded PIs on the application throughout.
We formed the initial panel from reviewers with no ties and those in the category under study. We then removed all reviewers in that category and filled any vacancies. We included only applications with at least one affected reviewer. For the random benchmark, we calculated the exact expected loss from removing the same number of reviewers uniformly at random from the initial pool.

\textit{Targeted institutional exclusions.}
After setting aside reviewers with fixed ties, we considered outside institutions represented by an eligible reviewer and a potential recruit. Another school of the applicant's university could qualify at NIH. At SNSF, we used institutes. For each institution we excluded its reviewers and filled vacancies, omitting choices that left fewer than three reviewers. We compared the choice predicted to cost the panel the most fit with the average over the same institutions, weighted equally (\hyperref[sm:4]{Supplementary Methods S4}).

\textit{Comparisons on the same applications.}
On applications allowing both comparisons, we excluded collaborators before targeting an institution. Both losses used the fit advantage before either exclusion (Extended Data Table~\ref{tab:price} and Supplementary Fig.~\ref{fig:commonNIH}).

\subsection*{Opportunity for gaming}

\textit{Eligibility at NIH.}
For 4,456 NIH applications, we removed only institutional conflicts attributable to outside co-PIs, retaining all other conflicts. We counted applications on which this restored eligibility to at least one reviewer, first among standing reviewers and then including temporary reviewers (Fig.~\ref{fig:oppprice}b). No fit score was required.

\textit{Availability of potential recruits.}
Using all eligible papers in the five-year window, we asked whether the best match on each ranked application had a potential recruit at their institution (Extended Data Fig.~\ref{fig:edopportunity}a). The random benchmark was the fraction of scored standing reviewers without fixed ties whose institutions had a recruit, averaged equally across applications. At NIH, an institution unlinked to award records counted as having no recruit. We required two years of funding history at BBSRC and MRC (416 and 289 applications) and varied the disciplinary scope at SNSF (\hyperref[sm:1]{Supplementary Methods S1}).

At NIH, we also restricted recruits to a PI's coauthors and their coauthors, then to direct coauthors alone. We applied the same definitions to actual outside co-PIs with OpenAlex records for both the co-PI and at least one other PI (\hyperref[sm:4]{Supplementary Methods S4}).

\textit{Excluding a reviewer chosen in advance.}
For Fig.~\ref{fig:oppprice}c, we assumed that applicants knew their study section. We ranked eligible standing reviewers listed in the preceding year using five papers per reviewer available by the due date. Five different papers per reviewer determined panel selection among standing and temporary attendees.

For each of the three highest-ranked targets we recorded whether a recruit was available at the target's institution, whether the target also attended, and whether recruitment would then have displaced the target from the panel. All three shares used the same 45,223 applications, including those without a recruit. We averaged over valid evaluations within applications and then equally across applications. The random benchmark weighted all eligible targets equally, including the top three. Extended Data Fig.~\ref{fig:edopportunity}b,c varies coauthorship restrictions and the papers used for ranking (\hyperref[sm:5]{Supplementary Methods S5}).

\subsection*{Incentive for the applicant}

We estimated the gain from replacing one assigned reviewer, first when applicants anticipated a harsh score and then when they knew only the reviewer's fit. For Fig.~\ref{fig:incentive}, the fourth-ranked reviewer replaced the first on 47,157 NIH applications where a university-wide exclusion replaced one reviewer. For Fig.~\ref{fig:design}a, we used the 48,726 applications with panel fit estimates, placed the harsh reviewer second, and excluded only the reviewer shown. The expected gain scales with the probability that the reviewer would have been assigned.

\textit{Reviewer scores.}
We calibrated scores using 13,221 preliminary overall impact scores on 4,554 NIH R01 applications \citep{erosheva2020nih}. The standard deviation was 1.69 NIH points. Differences between applications explained 35\% of the variance.

We reversed the NIH scale so that higher scores favored funding. Each score combined standard normal application quality, a systematic deviation, and a normal error. Errors were independent conditional on quality and fit. We estimated the association between expertise and error variance from scores on the same application at a US funder \citep{gallo2016influence}.

\textit{Funding decisions.}
Funding required the mean of three scores to exceed a cutoff calibrated to fund 10\%, 20\%, or 30\% of applications with a representative panel. We held the cutoff fixed because only one applicant acted. At each quality level, we averaged funding probabilities equally across applications before and after replacement. The funding line was the quality at which impartial review gave a 50\% chance of funding (\hyperref[sm:6]{Supplementary Methods S6}).

\textit{An unfavorable reviewer.}
Preliminary scores differed by at least two points in 42\% of 13,005 within-application reviewer pairs. In Fig.~\ref{fig:incentive}a, the best match scored the proposal two points worse than warranted on NIH's scale of 1 (best) to 9 (worst). Fit affected score variance alone.

\textit{Scores after discussion.}
We varied the penalty in Fig.~\ref{fig:incentive}b. If discussion preserves the mean, the penalty counts in full. We also gave it one third of its weight, holding error variance fixed. We derived this benchmark from preliminary and final scores on 2,375 NIH applications \citep{erosheva2020nih}, assuming a linear, nondecreasing response to preliminary scores and equal weights for the penalty and other errors (\hyperref[sm:6]{Supplementary Methods S6}).

\textit{Exclusion based on expertise alone.}
For Fig.~\ref{fig:incentive}c we replaced the penalty with two alternative relationships between fit and mean score. We equated one roster standard deviation of fit with one standard deviation of self-rated expertise at a US funder \citep{gallo2016influence} or with the difference between external experts and panel members in Norway \citep{hesselberg2026disagree}. We applied each shift in full to the same NIH panels. Greater expertise implied scores 0.14 standard deviations less favorable under the US estimate and 0.15 more favorable under the Norwegian estimate (\hyperref[sm:6]{Supplementary Methods S6}).

\subsection*{Recusal by recruitment in practice}

\textit{Recruitment at NIH.}
To compare institutions active in the same field, we used earlier rosters of the same study section (Fig.~\ref{fig:use}a). Meetings from January 2017 through April 2026 allowed three years of history. Recently listed reviewers held a standing seat in the year before the estimated due date. Former reviewers last held one more than one but at most three years earlier. We excluded former reviewers' universities represented in the preceding year and classified both groups independently of subsequent attendance.

Of 3,752 applications with an outside co-PI and a linked applicant institution, 3,007 had both groups (64,808 application--institution pairs across 253 study sections). Each institution counted once per application. The outcome was whether it hosted an outside co-PI.

We ranked each institution's best match against scored standing reviewers listed in the preceding year, using papers from the five years before the deadline. We grouped ranks into 1--3, 4--10, and 11 or lower, retaining pairs without scores separately. A linear probability model estimated the excess per 1,000 institutions in each band, adjusting for rank band, institution size, and reviewer publication count with one fixed effect per application. The second model added 13 measures of prior funding, field activity, and collaboration on the same observations and bootstrap draws (Fig.~\ref{fig:use}b).

We also compared institutions conditional on attendance (Extended Data Table~\ref{tab:duedate}), tracked recruitment around gains and losses of seats, and compared similar study sections (\hyperref[sm:7]{Supplementary Methods S7}).

\textit{Recruitment across funders.}
We included applications with and without outside participants (Fig.~\ref{fig:use}c). At NIH, this expanded the sample to 29,570 applications across 267 study sections without adding recruitment events.

At BBSRC, applications help determine attendance \citep{bbsrc_membership}. We therefore compared institutions of returning members with those represented only by new members at the same meeting. We counted co-investigators and joint awards on 904 applications with both groups across 52 meetings. We fitted a linear probability model with application fixed effects, NIH rank bands, institution size, and reviewer publication count.

At SNSF, we compared each institute within a division during and after its representation on the Research Council \citep{snsf_data}. We excluded the grant holder's institute and rounds before representation began. We modeled the probability of supplying a co-applicant with application and institute-by-division fixed effects. All 7,324 applications contributed regardless of reviewer fit (\hyperref[sm:7]{Supplementary Methods S7}).

\textit{Targeting a particular reviewer.}
For 3,274 NIH applications across 285 study sections, we compared two ways of choosing a co-PI (Fig.~\ref{fig:use}d). Each pool included the actual outside co-PI and up to ten scientists matched to that investigator by research topic using five years of publications before the deadline. We sought substitutes among contact PIs awarded qualifying NIH research grants through any study section in that period, excluding team members and reviewers listed on the assigned section in the preceding year (\hyperlink{si-copi-design}{Supplementary Methods S7}).

We set aside the outside co-PI and identified standing reviewers on the preceding year's rosters without fixed ties to the remaining team. We took each scored reviewer in this group in turn as the target. Random recruitment weighted all candidates equally. To exclude a target, we gave equal weight to candidates whose affiliation would disqualify that reviewer. If none qualified, we used random recruitment.

At the meeting we applied the school rule to each candidate's affiliation. We selected the three best remaining matches and measured fit on the other set of papers. We retained targets who did not attend and applications without substitutes. We averaged over targets within evaluations and evaluations within applications, then divided the difference in summed losses by the summed initial advantage. We repeated this paired comparison by the target's rank on earlier rosters.

\textit{Detecting strategic recruitment.}
We reassigned co-PIs on 0.25\% to 3\% of NIH applications to recently listed institutions in the top band. Holding funding decisions fixed, we compared detection when reassignments were dispersed across study sections or concentrated in a few (\hyperref[sm:7]{Supplementary Methods S7} and \hyperlink{si-detection}{Supplementary Results}).

\subsection*{Sources of resilience}

\textit{Institutional boundaries at SNSF.}
We applied university and institute rules to the same 7,173 applications (Fig.~\ref{fig:resilience}a). Both started with the three best matches without collaborative ties, before any institutional exclusion. Ordinary exclusions used only the responsible applicant's own unit. For each rule we chose the unit predicted to cause the greatest loss among those with a potential recruit. We counted exclusions from the pool and the initial panel, varying the disciplinary range of recruitment (\hyperlink{si-snsf-boundaries}{Supplementary Information}).

We retained unaffected applications with zero loss. In Fig.~\ref{fig:oppprice}a, ordinary exclusions covered only affected applications and targeting began after excluding members of the applicant's own institute.

\textit{Reviewer information and availability at NIH.}
We crossed two sources of information (meeting or earlier rosters) with two reviewer pools (standing reviewers alone or with temporary reviewers) on 43,256 applications with eligible targets in all four scenarios (Fig.~\ref{fig:resilience}c). We set aside fixed ties. Each target institution needed a potential recruit and a standing reviewer on the roster available to applicants.

With the meeting roster known, we chose the costliest institution separately for each pool. With earlier rosters, we chose once using papers available by the due date and kept that choice for both pools (\hyperref[sm:5]{Supplementary Methods S5}). We replaced excluded panel members and assigned zero loss if nobody was affected. We calculated percentage changes in initial advantage and absolute loss separately. Extended Data Table~\ref{tab:price} reports each scenario on its own sample.

Across ranked applications, we used all eligible papers from the preceding five years to identify temporary reviewers without fixed ties who matched or exceeded the best standing match and worked at a different institution.

\textit{Eligible targets at BBSRC.}
BBSRC lists core members and a larger pool of experts in advance \citep{bbsrc_pool,bbsrc_membership}. For 661 applications we held attendance fixed and allowed recruitment from institutions of either all attendees or attending core members only (Fig.~\ref{fig:resilience}b). Both scenarios required potential recruits, drew panelists from all eligible attendees, and had an eligible target on every application (\hyperref[sm:5]{Supplementary Methods S5}).

\subsection*{Statistical inference}

We resampled clusters with replacement, retaining all their applications and pairing scenarios within each draw. For panel fit, clusters were study sections at NIH, meetings at BBSRC, board--meeting date pairs at MRC, and division--deadline pairs at SNSF. For recruitment comparisons, we used the same units at NIH and BBSRC and resampled institutes at SNSF.

We recalculated ratios and contrasts within each draw. We used 2,000 draws for the main panel losses, adjusted recruitment comparisons, and NIH reviewer eligibility (Fig.~\ref{fig:oppprice}b), and 5,000 for Fig.~\ref{fig:oppprice}c, Supplementary Fig.~\ref{fig:commonNIH}, and the analysis using three separate sets of papers for targeting, selection, and evaluation (\hyperlink{si-three-papers}{Supplementary Results}). Two-sided 95\% intervals span the 2.5th and 97.5th percentiles.

To compare funders with different recruitment rates, we expressed each adjusted difference as a percentage of the observed rate (Fig.~\ref{fig:use}c). The reference group comprised recently listed reviewers' institutions at NIH, returning reviewers' institutions at BBSRC, and represented institutes at SNSF.

The one-sided 95\% upper confidence bound for the adjusted NIH excess per 1,000 applications was the 95th bootstrap percentile (Supplementary Table~\ref{tab:copi}).

\hyperref[sm:4]{Supplementary Methods S4} and \hyperref[sm:6]{S6} describe the resampling procedures for reviewer ranks and the effects of panel discussion, respectively.

\subsection*{Ethics}
We analyzed publicly available records of researchers acting in their professional capacities and had no contact with them.

\section*{Data availability}
The source records are public: NIH study section rosters \citep{nih_rosters}, NIH RePORTER award records, NIH ExPORTER project files, OpenAlex, the Research Organization Registry, BBSRC committee membership lists \citep{bbsrc_committees}, MRC board membership lists and funding decisions \citep{mrc_boards,mrc_decisions}, UKRI Gateway to Research \citep{gtr}, and SNSF's annual reports \citep{snsf_reports} and open data on grants and the people named on them \citep{snsf_data}.
We also used publicly available scores from reviews conducted by NIH \citep{erosheva2020nih}, the American Institute of Biological Sciences for an unnamed US funding program \citep{gallo2016influence}, and the Research Council of Norway \citep{hesselberg2026disagree}.
We restrict access to the linked tables because they identify individual applicants and reviewers. A version with coded identifiers is available to editors and reviewers and, for replication, to researchers. Please direct requests to Haining Wang (\href{mailto:hw56@iu.edu}{hw56@iu.edu}), who will respond within two weeks. Use is limited to replication, without attempts to identify individuals and without redistribution.

\section*{Code availability}
Code for linking the source records and running the analyses is available at \url{https://github.com/Wang-Haining/RbR}. Upon acceptance, we will freeze the code and deposit that version in Zenodo.

\section*{Acknowledgements}
We thank University Information Technology Services at Indiana University for providing high-performance computing resources and access to the Scholarly Data Archive.

\section*{Funding}
The authors received no funding for this work.

\section*{Author contributions}
H.W. conceived and designed the study, collected and curated the data, developed the software, conducted the analyses, prepared the figures and tables, and wrote and revised the manuscript. J.S. supervised the study.

\section*{AI use declaration}
H.W. used a language model (OpenAI gpt-6.2-astra) to identify co-PI affiliations from public records and manually checked 1,396 assignments (Methods and \hyperref[sm:2]{Supplementary Methods S2}). H.W. used Codex and Claude Code to help write and check the analysis code and revise the manuscript. H.W. audited all the code. Both authors take full responsibility for the work.

\section*{Competing interests}
J.S. has received NIH funding and served as an NIH grant reviewer. One of his funded applications was included in the analysis. No confidential information obtained through his reviewing service was used in this study. The authors declare no other competing interests.

\Urlmuskip=0mu plus 1mu minus 3mu\relax
\bibliographystyle{unsrtnat}
\bibliography{refs}

\clearpage
\renewcommand{\figurename}{Extended Data Fig.}
\renewcommand{\tablename}{Extended Data Table}
\renewcommand{\theHfigure}{ED\arabic{figure}}
\renewcommand{\theHtable}{ED\arabic{table}}
\setcounter{figure}{0}
\setcounter{table}{0}
\pdfbookmark[1]{Extended Data}{edstart}

\begin{figure}[ht]
\centering
\makebox[\textwidth][c]{\includegraphics[page=6,width=180mm]{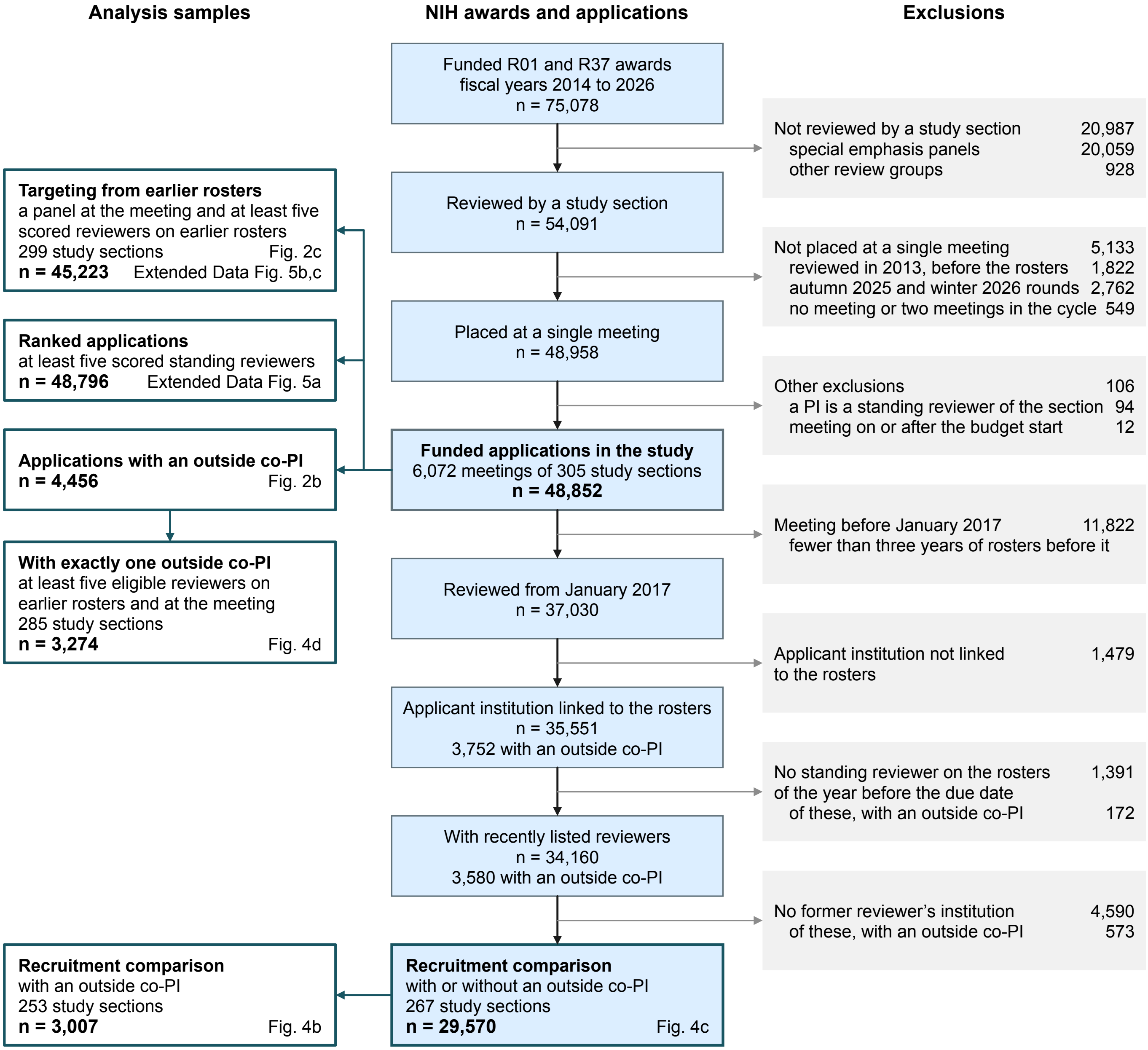}}
\caption{\textbf{Selection of NIH applications for the recruitment analyses.}
Of 75,078 funded R01 and R37 awards, 48,852 entered the study. The center column traces the 29,570 applications with both recently listed and former reviewers' institutions (Fig.~\ref{fig:use}c). Of these, 3,007 had an outside co-PI (Fig.~\ref{fig:use}b). Separate branches show the 45,223 applications used to assess targeting from earlier rosters (Fig.~\ref{fig:oppprice}c) and the 3,274 used to compare two ways of choosing a co-PI (Fig.~\ref{fig:use}d).}
\label{fig:flow}
\end{figure}

\clearpage
\begin{figure}[ht]
\centering
\makebox[\textwidth][c]{\includegraphics[page=7,width=180mm]{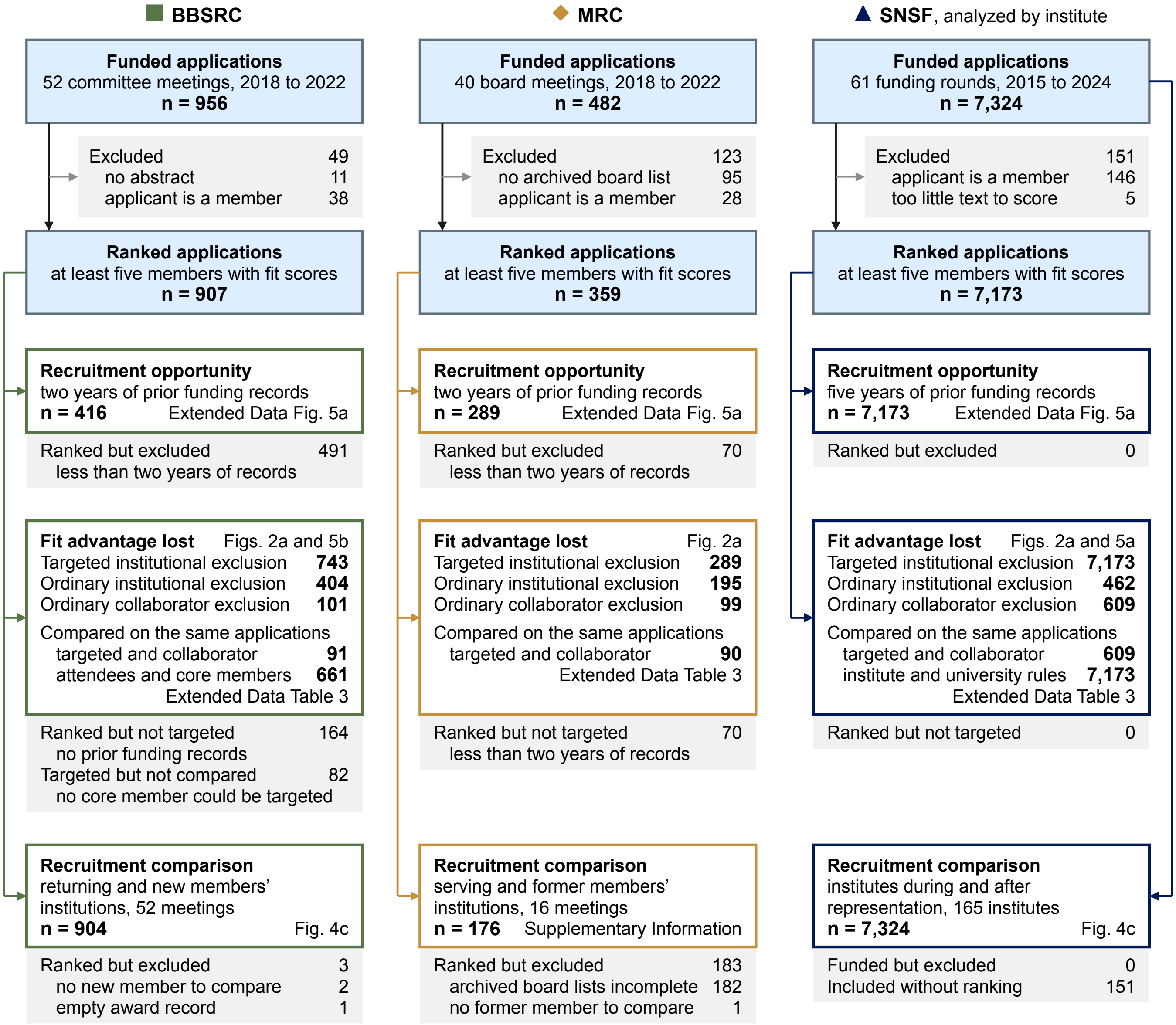}}
\caption{\textbf{Selection of BBSRC, MRC, and SNSF applications.}
Blue boxes show all funded applications and those with fit scores for at least five reviewers (ranked applications). White boxes show the samples used in each analysis. These samples overlap. Colored lines trace each sample to its source. Gray boxes give counts and reasons for exclusion.
For targeted exclusions, we required a potential recruit at an eligible outside institution (institute at SNSF). For ordinary exclusions, we required at least one reviewer with the tie under study. Paired comparisons include applications eligible for both analyses. The SNSF recruitment comparison required no fit scores and included all 7,324 funded applications.}
\label{fig:flowother}
\end{figure}

\begin{figure}[ht]
\centering
\makebox[\textwidth][c]{\includegraphics[page=8,width=180mm]{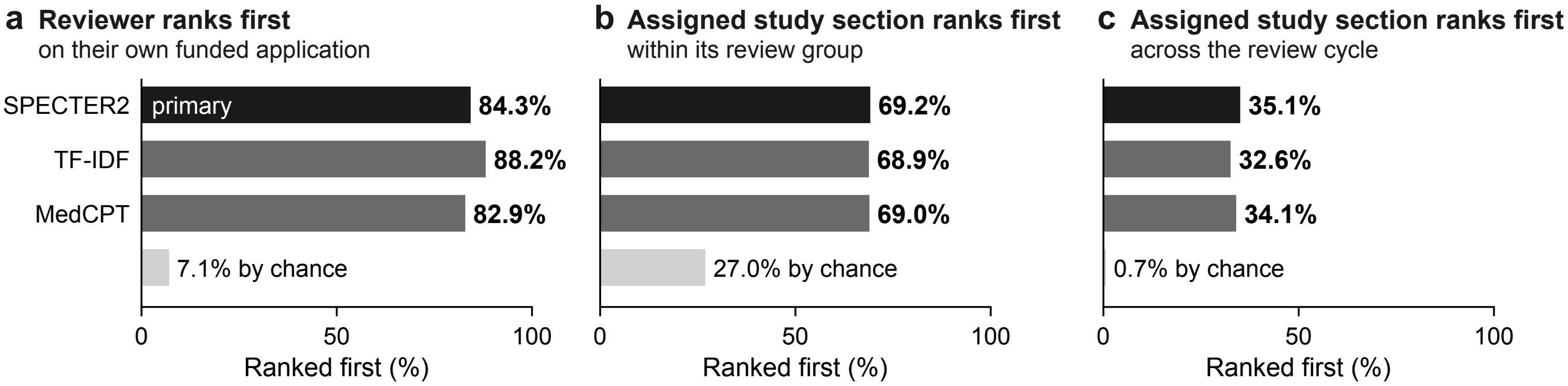}}
\caption{\textbf{Identifying investigators and assigned study sections from research fit.}
\textbf{a}, For 2,960 reviewer--application pairs, we ranked each investigator on their own funded application against other standing reviewers at the first meeting they attended as a standing member after the award began (median, 15 reviewers).
\textbf{b}, We ranked the assigned study section within its NIH integrated review group (1,988 applications, median of 4 sections).
\textbf{c}, We ranked it among all qualifying study sections that met in the same review cycle (3,700 applications, median of 174 sections).
Bars show how often the investigator or assigned section ranked first using SPECTER2 (our primary measure), word frequencies (TF-IDF), or a biomedical search model (MedCPT \citep{jin2023medcpt}). Light gray bars show the rates expected by chance.}
\label{fig:validation}
\end{figure}

\clearpage
\begin{figure}[ht]
\centering
\includegraphics[page=9,width=111.6mm]{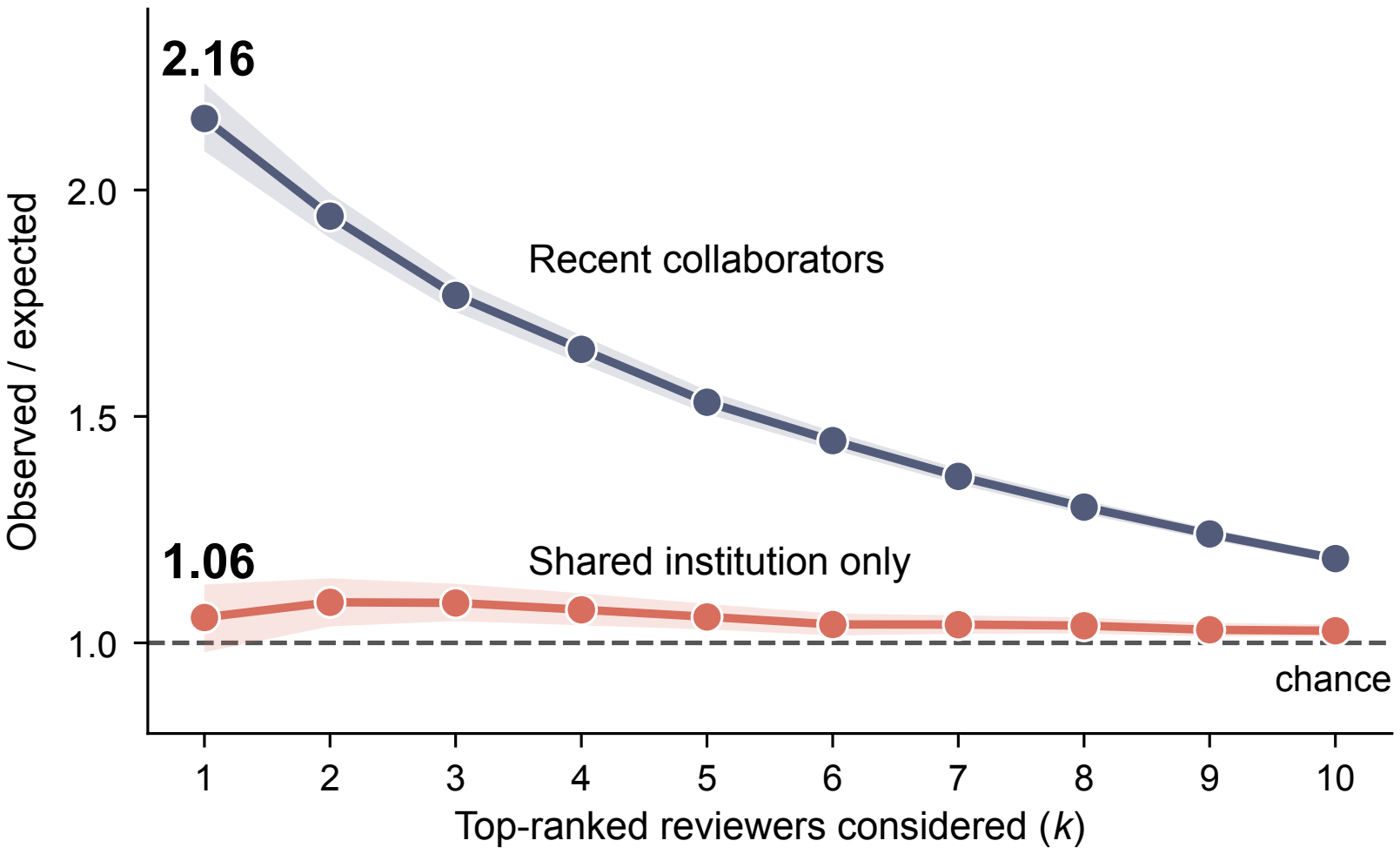}
\caption{\textbf{Recent collaborators rank first by fit twice as often as expected at NIH.}
At NIH, recent collaborators ranked first 2.16 times as often as expected (5,645 applications), compared with 1.06 times for reviewers linked only by institution (5,697 applications). In the three years before the meeting, recent collaborators had coauthored an article or preprint with at most 20 authors or jointly led an NIH grant with one of the application's principal investigators. At each $k$, we divided the observed number of ties among the top $k$ reviewers by the number expected if ties were distributed at random within groups of reviewers with similar publication counts (quintiles). A ratio of 1 indicates chance. Shading shows 95\% confidence intervals from resampling meetings.}
\label{fig:reach}
\end{figure}

\clearpage
\begin{figure}[p]
\centering
\makebox[\textwidth][c]{\includegraphics[page=10,width=180mm]{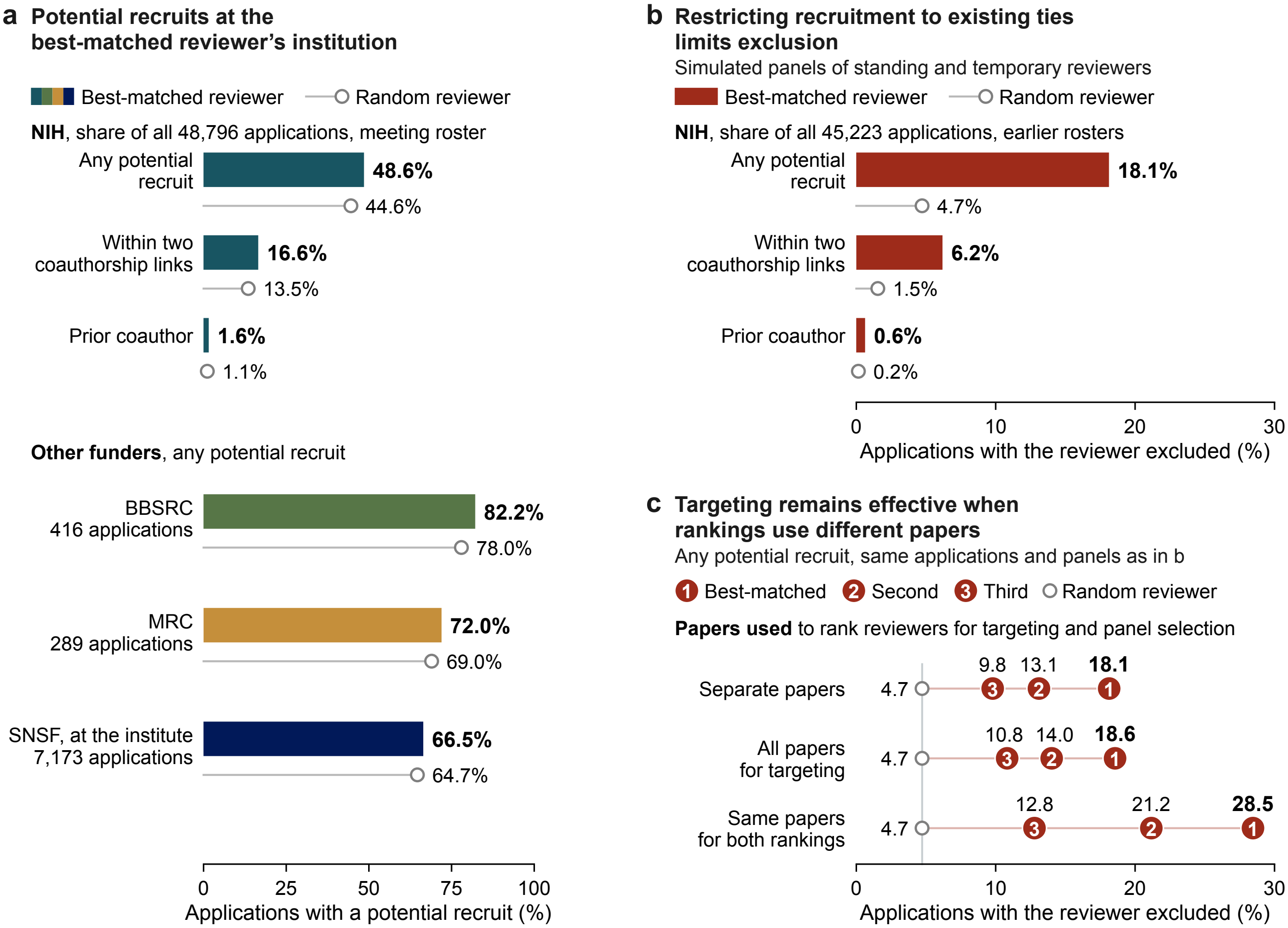}}
\caption{\textbf{Finding a potential recruit and excluding a reviewer.}
\textbf{a}, Share of ranked applications with a potential recruit at the best-matched reviewer's institution (institute at SNSF). At BBSRC and MRC, we required two years of prior funding records. The two shorter NIH bars restrict recruitment to researchers within two coauthorship links of the team and to prior coauthors, respectively.
\textbf{b}, Share of 45,223 NIH applications for which recruitment could exclude the best-matched reviewer on earlier rosters from the simulated panel. Each row uses the same denominator, including applications without a qualifying recruit.
\textbf{c}, Exclusion rates for each of the three best matches. We ranked reviewers using separate papers for targeting and panel selection (as in \textbf{b} and Fig.~\ref{fig:oppprice}c), all available papers for targeting, or the same papers for both rankings. Open circles show rates for a randomly chosen reviewer.}
\label{fig:edopportunity}
\end{figure}

\clearpage
\begin{table}[ht]
\centering
\footnotesize
\caption{\textbf{Funded NIH applications in the full sample and the recruitment comparison.} Values are numbers of applications (\%) unless stated. Extended Data Fig.~\ref{fig:flow} traces both samples. Both new and renewal applications can be resubmitted. The institute is the NIH institute or center that administers the award, and the organization is the type that NIH records for the applicant. IQR, interquartile range.}
\label{tab:cohort}
\begin{tabular}{@{}lrr@{}}
\toprule
Characteristic & In the study & Recruitment comparison \\
 & (n = 48,852) & (n = 29,570) \\
\midrule
Study sections, n & 305 & 267 \\
Meetings, n & 6,072 & 3,850 \\
\addlinespace
Activity code & & \\
\quad R01 & 48,204 (98.7) & 29,148 (98.6) \\
\quad R37 & 648 (1.3) & 422 (1.4) \\
\addlinespace
Application & & \\
\quad New & 38,866 (79.6) & 23,990 (81.1) \\
\quad Renewal & 9,986 (20.4) & 5,580 (18.9) \\
Resubmission (new or renewal) & 25,936 (53.1) & 15,613 (52.8) \\
\addlinespace
Fiscal year of the award & & \\
\quad 2014 to 2016 & 9,772 (20.0) & 0 \\
\quad 2017 to 2019 & 12,741 (26.1) & 9,529 (32.2) \\
\quad 2020 to 2022 & 13,523 (27.7) & 10,389 (35.1) \\
\quad 2023 to 2026 & 12,816 (26.2) & 9,652 (32.6) \\
\addlinespace
Principal investigators & & \\
\quad One & 37,179 (76.1) & 22,107 (74.8) \\
\quad Two & 9,362 (19.2) & 5,970 (20.2) \\
\quad Three or more & 2,311 (4.7) & 1,493 (5.0) \\
With an outside co-PI & 4,456 (9.1) & 3,007 (10.2) \\
\addlinespace
NIH institute & & \\
\quad Heart, lung and blood (NHLBI) & 6,617 (13.5) & 3,854 (13.0) \\
\quad Cancer (NCI) & 6,227 (12.7) & 3,497 (11.8) \\
\quad General medical sciences (NIGMS) & 5,671 (11.6) & 3,126 (10.6) \\
\quad Allergy and infectious diseases (NIAID) & 4,829 (9.9) & 2,932 (9.9) \\
\quad Diabetes, digestive and kidney diseases (NIDDK) & 4,592 (9.4) & 2,766 (9.4) \\
\quad Neurological disorders and stroke (NINDS) & 4,338 (8.9) & 2,851 (9.6) \\
\quad Other institutes and centers & 16,578 (33.9) & 10,544 (35.7) \\
\addlinespace
Applicant organization & & \\
\quad School of medicine & 26,375 (54.0) & 16,282 (55.1) \\
\quad School of arts and sciences & 5,064 (10.4) & 3,102 (10.5) \\
\quad Independent hospital & 4,492 (9.2) & 2,768 (9.4) \\
\quad Research institute & 2,771 (5.7) & 1,337 (4.5) \\
\quad Other & 10,150 (20.8) & 6,081 (20.6) \\
\addlinespace
Standing reviewers on the roster, median (IQR) & & \\
\quad All & 16 (14--18) & 16 (14--18) \\
\quad With a fit score & 14 (12--16) & 15 (13--16) \\
\bottomrule
\end{tabular}
\end{table}

\begin{table}[ht]
\centering
\footnotesize
\caption{\textbf{Characteristics of the funded applications at BBSRC, MRC, and SNSF.} Values are numbers of applications (\%) unless stated. The recruitment comparison includes a subset of applications at BBSRC and MRC and all applications at SNSF. Fields follow each funder's codes. At MRC, IIB is the Infections and Immunity Board, MCMB the Molecular and Cellular Medicine Board, NMHB the Neurosciences and Mental Health Board, and PSMB the Population and Systems Medicine Board. Year refers to the round at BBSRC, the meeting at MRC, and the call deadline at SNSF. We counted PIs and co-investigators at BBSRC and MRC and the responsible applicant and co-applicants at SNSF. Team records were missing for 11 BBSRC applications. Ranked applications had at least five reviewers with fit scores. IQR, interquartile range.}
\label{tab:cohort_funders}
\setlength{\tabcolsep}{4pt}
\resizebox{\textwidth}{!}{%
\begin{tabular}{@{}lrrrrr@{}}
\toprule
 & \multicolumn{2}{c}{BBSRC} & \multicolumn{2}{c}{MRC} & SNSF \\
\cmidrule(lr){2-3}\cmidrule(lr){4-5}\cmidrule(l){6-6}
Characteristic & In the study & Recruitment & In the study & Recruitment & In the study \\
 & (n = 956) & (n = 904) & (n = 482) & (n = 176) & (n = 7,324) \\
\midrule
Meetings (at SNSF, rounds), n & 52 & 52 & 40 & 16 & 61 \\
\addlinespace
Broad field & & & & & \\
\quad  & A: 239 (25.0) & A: 230 (25.4) & IIB: 142 (29.5) & IIB: 48 (27.3) & I: 2,071 (28.3) \\
\quad  & B: 207 (21.7) & B: 195 (21.6) & MCMB: 98 (20.3) & MCMB: 57 (32.4) & II: 2,550 (34.8) \\
\quad  & C: 238 (24.9) & C: 227 (25.1) & NMHB: 158 (32.8) & NMHB: 25 (14.2) & III: 2,703 (36.9) \\
\quad  & D: 272 (28.5) & D: 252 (27.9) & PSMB: 84 (17.4) & PSMB: 46 (26.1) &  \\
\addlinespace
Year & & & & & \\
\quad 2015 to 2017 & 0 & 0 & 0 & 0 & 2,631 (35.9) \\
\quad 2018 to 2019 & 462 (48.3) & 436 (48.2) & 201 (41.7) & 10 (5.7) & 1,524 (20.8) \\
\quad 2020 to 2022 & 494 (51.7) & 468 (51.8) & 281 (58.3) & 166 (94.3) & 1,888 (25.8) \\
\quad 2023 to 2024 & 0 & 0 & 0 & 0 & 1,281 (17.5) \\
\addlinespace
People named on the application & & & & & \\
\quad One & 399 (41.7) & 393 (43.5) & 154 (32.0) & 60 (34.1) & 6,081 (83.0) \\
\quad Two & 254 (26.6) & 237 (26.2) & 126 (26.1) & 50 (28.4) & 960 (13.1) \\
\quad Three or more & 292 (30.5) & 274 (30.3) & 202 (41.9) & 66 (37.5) & 283 (3.9) \\
\addlinespace
Ranked applications & 907 (94.9) & 904 (100.0) & 359 (74.5) & 176 (100.0) & 7,173 (97.9) \\
\quad Reviewers with a fit score, median (IQR) & 20 (17--23) & 20 (17--23) & 21 (19--23) & 21 (19--24) & 22 (20--28) \\
\bottomrule
\end{tabular}}
\end{table}

\clearpage

\begin{table}[ht]
\centering
\footnotesize
\caption{\textbf{Share of the fit advantage lost by three-reviewer panels.} For each existing tie, we included applications where it excluded a reviewer and calculated the expected loss from removing the same number of eligible reviewers at random. For targeted exclusions, we compared the institution predicted to cause the greatest loss with a random choice from the same set. We considered only outside institutions (institutes at SNSF) with a potential recruit unless the row specifies \textit{all outside institutions}. Rows comparing targeted and collaborator exclusions use the same applications and the fit advantage before either exclusion. At BBSRC, the core restriction applied only to target institutions. All eligible attendees could serve. Each NIH scenario uses its own sample here. Figure~\ref{fig:resilience}c compares all four scenarios on the same applications. Differences are in percentage points. The 95\% intervals use 2,000 resamples of study sections at NIH, meetings at BBSRC, and field--date combinations at MRC and SNSF.}
\label{tab:price}
\setlength{\tabcolsep}{3.5pt}
\renewcommand{\arraystretch}{1.02}
\scriptsize
\begin{tabular}{@{}l>{\raggedright\arraybackslash}p{0.46\textwidth}rrrr@{}}
\toprule
Funder & Exclusion or comparison & Applications & Lost (\%) & 95\% CI & At random (\%) \\
\midrule
NIH & Ordinary collaborator exclusion & 5,479 & 17.9 & 16.8 to 18.9 & 4.7 \\
 & Ordinary institutional exclusion & 5,543 & 5.3 & 4.8 to 5.9 & 4.3 \\
 & Targeted institutional exclusion & 45,385 & 20.4 & 19.6 to 21.2 & 5.5 \\
 & \quad Targeted minus collaborator exclusion, 18.0 $-$ 17.7 & 5,127 & 0.2 & $-$1.1 to 1.5 &  \\
 & Targeted institutional exclusion, all outside institutions & 48,726 & 30.3 & 29.5 to 31.2 & 5.0 \\
 & Targeted institutional exclusion, earlier rosters & 43,666 & 14.2 & 13.7 to 14.8 & 3.3 \\
 & Targeted institutional exclusion, earlier rosters restricted to attendees & 42,543 & 18.0 & 17.3 to 18.7 & 5.2 \\
 & Targeted institutional exclusion, temporary reviewers in the pool & 45,389 & 9.6 & 9.1 to 10.1 & 2.2 \\
 & Targeted institutional exclusion, earlier rosters, temporary reviewers in the pool & 43,669 & 7.2 & 6.8 to 7.5 & 1.4 \\
 & \quad Targeted minus random, 7.2 $-$ 1.4 & 43,669 & 5.8 & 5.5 to 6.1 &  \\
\addlinespace
BBSRC & Ordinary collaborator exclusion & 101 & 15.4 & 10.8 to 20.2 & 3.0 \\
 & Ordinary institutional exclusion & 404 & 7.2 & 5.4 to 9.0 & 3.6 \\
 & Targeted institutional exclusion & 743 & 23.1 & 20.7 to 25.8 & 4.1 \\
 & \quad Targeted minus collaborator exclusion, 18.6 $-$ 15.8 & 91 & 2.8 & $-$4.0 to 8.9 &  \\
 & Targeted institutional exclusion, all outside institutions & 907 & 26.5 & 24.0 to 29.1 & 3.7 \\
 & Targeted institutional exclusion, attending core members only & 661 & 13.0 & 10.6 to 15.6 & 4.4 \\
\addlinespace
MRC & Ordinary collaborator exclusion & 99 & 14.1 & 9.5 to 18.8 & 2.9 \\
 & Ordinary institutional exclusion & 195 & 4.7 & 3.3 to 6.1 & 3.1 \\
 & Targeted institutional exclusion & 289 & 19.4 & 17.2 to 21.7 & 3.0 \\
 & \quad Targeted minus collaborator exclusion, 19.6 $-$ 14.8 & 90 & 4.8 & $-$2.9 to 12.3 &  \\
 & Targeted institutional exclusion, all outside institutions & 359 & 26.0 & 24.1 to 27.9 & 3.2 \\
\addlinespace
SNSF & Ordinary collaborator exclusion & 609 & 17.4 & 15.4 to 19.8 & 1.8 \\
 & Ordinary institutional exclusion & 462 & 13.5 & 11.5 to 15.4 & 1.9 \\
 & Targeted institutional exclusion & 7,173 & 19.0 & 17.8 to 20.2 & 2.2 \\
 & \quad Targeted minus collaborator exclusion, 14.6 $-$ 17.4 & 609 & $-$2.8 & $-$5.2 to $-$0.7 &  \\
 & Targeted institutional exclusion, all outside institutions & 7,173 & 22.8 & 21.6 to 23.9 & 2.0 \\
\bottomrule
\end{tabular}
\end{table}

\clearpage

\begin{table}[ht]
\centering
\footnotesize
\caption{\textbf{Recruitment from recently listed and former reviewers' institutions at NIH.} Adjusted difference in institutions hosting a co-PI per 1,000 institutions, recently listed minus former, with 95\% confidence intervals from resampling study sections. The main comparison uses only earlier rosters. Further adjustment adds 13 measures of prior NIH funding, activity in the field, and collaboration (\hyperref[sm:7]{Supplementary Methods S7}). In the comparison conditional on attendance, recently listed reviewers served as standing members at the meeting and no reviewer from a former reviewer's institution attended. Counts give institutions hosting a co-PI out of all institutions in the band.}
\label{tab:duedate}
\setlength{\tabcolsep}{3.3pt}
\renewcommand{\arraystretch}{1.04}
\resizebox{\textwidth}{!}{%
\begin{tabular}{@{}lrrrr@{}}
\toprule
 & Applications & Recently listed & Former & \shortstack{Adjusted difference\\(95\% CI)} \\
\midrule
\multicolumn{5}{@{}l}{\textit{Main comparison, earlier rosters}} \\
Ranks 1--3 & 3,007 & 92 / 7,145 & 9 / 1,310 & 4.5 ($-$0.5 to 9.3) \\
Ranks 4--10 & 3,007 & 165 / 17,283 & 26 / 3,158 & 0.0 ($-$3.6 to 3.6) \\
Ranks 11+ & 3,007 & 192 / 24,107 & 24 / 5,331 & 2.8 (0.5 to 5.1) \\
Ranks 1--3 minus ranks 11+ & 3,007 &  &  & 1.7 ($-$4.0 to 6.8) \\
Ranks 1--3, applications with or without an outside co-PI & 29,570 & 92 / 73,160 & 9 / 12,703 & 0.45 ($-$0.09 to 0.92) \\
\midrule
\multicolumn{5}{@{}l}{\textit{Main comparison, further adjusted for funding and collaboration}} \\
Ranks 1--3 & 3,007 & & & 2.6 ($-$2.2 to 7.1) \\
Ranks 4--10 & 3,007 & & & $-$0.8 ($-$4.3 to 2.6) \\
Ranks 11+ & 3,007 & & & 0.7 ($-$1.6 to 2.9) \\
Ranks 1--3 minus ranks 11+ & 3,007 & & & 1.9 ($-$3.5 to 7.0) \\
\midrule
\multicolumn{5}{@{}l}{\textit{Conditional on attendance}} \\
Ranks 1--3 & 3,010 & 65 / 6,330 & 21 / 2,289 & 0.6 ($-$4.6 to 5.6) \\
Ranks 4--10 & 3,010 & 143 / 15,184 & 51 / 5,439 & $-$0.6 ($-$4.2 to 2.7) \\
Ranks 11+ & 3,010 & 83 / 10,726 & 24 / 4,731 & 1.9 ($-$1.1 to 4.4) \\
Ranks 1--3 minus ranks 11+ & 3,010 &  &  & $-$1.2 ($-$6.9 to 4.3) \\
Ranks 1--3, applications with or without an outside co-PI & 30,014 & 65 / 65,743 & 21 / 22,140 & 0.06 ($-$0.48 to 0.56) \\
\midrule
\multicolumn{5}{@{}l}{\textit{Main comparison, ranks 1--3, robustness}} \\
Earlier ties of the contact PI added & 3,007 & & & 3.8 ($-$1.1 to 8.3) \\
Only institutions with another standing reviewer left out & 3,144 & & & 4.2 ($-$0.1 to 8.6) \\
Exclude applications with a co-PI who served on the section & 2,955 & & & 4.2 ($-$0.9 to 9.1) \\
Remove those reviewers but retain applications & 3,007 & & & 4.3 ($-$0.7 to 9.0) \\
Award dates and application numbers agree on cycle & 1,960 & & & 4.5 ($-$2.2 to 10.4) \\
Same review cycle, stricter rule & 1,435 & & & 0.0 ($-$8.5 to 7.5) \\
Co-PIs placed by any record before the due date & 2,937 & & & 3.1 ($-$2.3 to 8.1) \\
Co-PIs placed by their own awards before the due date & 2,108 & & & 3.4 ($-$3.3 to 9.4) \\
Co-PIs at any school of the university & 3,007 & & & 3.2 ($-$3.2 to 9.1) \\
Co-PIs with a recorded school only & 3,007 & & & 4.0 (0.1 to 7.6) \\
\midrule
\multicolumn{5}{@{}l}{\textit{Conditional on attendance, ranks 1--3, robustness}} \\
Only institutions with another standing reviewer left out & 3,052 & & & 1.6 ($-$3.2 to 6.4) \\
Exclude applications with a co-PI who served on the section & 2,960 & & & 0.4 ($-$4.8 to 5.4) \\
Remove those reviewers but retain applications & 3,010 & & & 0.7 ($-$4.6 to 5.6) \\
Award dates and application numbers agree on cycle & 1,975 & & & 1.9 ($-$4.5 to 6.9) \\
Same review cycle, stricter rule & 1,453 & & & 3.5 ($-$2.3 to 8.8) \\
\bottomrule
\end{tabular}}
\end{table}

\clearpage
\appendix
\renewcommand{\figurename}{Supplementary Fig.}
\renewcommand{\tablename}{Supplementary Table}
\renewcommand{\thefigure}{\arabic{figure}}
\renewcommand{\thetable}{\arabic{table}}
\renewcommand{\theHfigure}{S\arabic{figure}}
\renewcommand{\theHtable}{S\arabic{table}}
\setcounter{figure}{0}
\setcounter{table}{0}
\section*{Supplementary Information}

\subsection*{Supplementary Methods}

\subsubsection*{S1. Applications and reviewer rosters}\label{sm:1}

We identified the reviewers who could have assessed each funded application. At NIH and BBSRC, we used meeting rosters. We used board membership on the meeting date at MRC and Council membership at the call deadline at SNSF.

\textit{NIH rosters.}
We downloaded meeting rosters for 308 standing study sections from the NIH Center for Scientific Review (CSR) \citep{nih_rosters}. Each roster identified the chair, standing and temporary reviewers, and their affiliations. NIH recruits temporary reviewers for individual meetings after receiving applications.
The 6,827 distinct meetings accounted for 208,515 reviewer seats, counting each reviewer once per meeting. We excluded 4,695 seats held by mail reviewers, who do not attend, leaving 203,820 seats.

\textit{Matching NIH awards to review meetings.}
Of 75,078 new and renewal R01 and R37 awards in fiscal years 2014--2026, 54,091 (72.0\%) were reviewed by one of the 308 standing study sections. Special emphasis panels reviewed 20,059 (26.7\%), and other review groups reviewed the remaining 928. We excluded special emphasis panels because they convene for a single round and have no standing reviewers.

To identify the reviewers for each application, we needed the meeting date. RePORTER names the study section but omits that date. We inferred the review cycle from the month of the notice of award and the start date of the current budget period (Supplementary Table~\ref{tab:cycle}). We matched an award to a meeting if the study section met exactly once in the inferred cycle. This identified a meeting for 48,958 of the 54,091 awards.

We could not identify a unique meeting for 5,133 awards. For 1,822 awards, review took place in 2013, before the public rosters begin in January 2014. Another 2,762 awards belonged to the autumn 2025 and winter 2026 rounds. Most study sections held their autumn 2025 meetings in January 2026, leaving two meetings in the winter cycle that award dates alone could not distinguish. For the remaining 549 awards, the study section held either no meeting or two meetings in the inferred cycle.

Two further exclusions removed 106 awards. In 94 cases, a principal investigator (PI) shared a first name and surname with a standing reviewer of the assigned study section. NIH directs applications from standing reviewers elsewhere. In another 12 cases, the assigned meeting fell on or after the start of the budget period.

The final sample comprised 48,852 funded applications reviewed at 6,072 meetings of 305 study sections (Extended Data Fig.~\ref{fig:flow}). We used the standard receipt date for each review cycle as the application due date, shifting it one month later for renewals and resubmissions.

\textit{Inferring the NIH review cycle from application numbers.}
We checked the cycles inferred from award dates using NIH application numbers. Applications submitted in the same cycle tend to have numbers close together.

We grouped RePORTER application numbers (\texttt{APPLICATION\_ID}) for the 54,091 awards into bins of 2,500 consecutive numbers. We retained bins containing at least 35 new applications, excluding renewals and resubmissions, provided that these new applications accounted for at least 85\% of awards in the bin. We joined retained bins at most ten bins apart. We chose these thresholds by inspecting the data.

We matched the resulting 39 clusters in chronological order to the February, June, and October deadlines from February 2013 through October 2025. We assigned each application to the last cluster starting at or below its number. We counted 13 applications preceding the first cluster as earlier than their award dates implied.

Changes in NIH funding announcements provided a check on the inferred timing. All six changes in the predominant parent R01 funding announcement coincided with the first standard deadline after the new announcement opened. Neither method identifies the actual review date, and agreement may depend on time to funding.

\textit{Potential recruits at NIH.}
To assess recruitment opportunities, we searched for eligible investigators at reviewers' institutions. For Fig.~\ref{fig:use}d, we instead matched individual scientists to the actual co-PI (\hyperlink{si-copi-design}{Supplementary Methods S7}).
In the institution search, we considered contact PIs whose new or renewal awards had been reviewed by the same study section and issued in the five years before the application's due date. We matched the institution on the candidate's award to the reviewer's roster institution through researchers appearing in both records (\hyperref[sm:2]{Supplementary Methods S2}). We excluded PIs on the application and standing reviewers at the meeting.

The five-year search window was incomplete for some award types. We extracted R01 and R37 awards for fiscal years 2008--2026 and awards with 15 other activity codes (R03, R15, R21, R34, R35, R61, UG3, DP2, K01, K07, K08, K22, K23, K25, and K99) for fiscal years 2014--2026. For 20,663 of 48,796 ranked applications (42.3\%), the due date preceded October 2018. The five-year window for these applications therefore omitted awards with those 15 codes issued before fiscal year 2014. Thirteen of the 17 codes occurred among potential recruits, predominantly R01 and R21.

\textit{UK Research and Innovation.}
UK Research and Innovation asks assessors to declare an interest if they work at the same institution as anyone named on an application \citep{ukri_doi}. Members with a conflict cannot see the assessment information for that application and may be withdrawn from the discussion. We assumed that this December 2023 guidance described practice during the earlier rounds studied at the Biotechnology and Biological Sciences Research Council (BBSRC) and the Medical Research Council (MRC). At both funders, we treated conflicted members as absent for that application.

\textit{BBSRC applications and meeting attendance.}
We studied the committee stage of BBSRC review, which follows external review \citep{bbsrc_guide}. Across 13 responsive-mode rounds from the first round of 2018 through the first of 2022, four committees held 52 meetings and funded 956 applications. BBSRC publishes attendance lists with affiliations and the awards funded by each committee \citep{bbsrc_committees}. We included both core members and experts drawn from the pool for each meeting. BBSRC usually approaches members 12 weeks before a meeting. Attendance depends on the applications received, conflicts of interest, and availability \citep{bbsrc_membership}.

We obtained titles, abstracts, PIs, and co-investigators from Gateway to Research \citep{gtr}. When several institutions received awards for the same application, we counted the application once and retained all participating institutions. We linked members and applicants to OpenAlex by name and institution, giving precedence to an ORCID on the award record.

We used the NIH definitions of reviewer fit, ranked applications, and panel fit, with meeting attendees as the roster. The publication and coauthorship windows ended at the published deadline for each round. We excluded 11 applications without an abstract and 38 that named a meeting member, leaving 907 ranked applications (Extended Data Fig.~\ref{fig:flowother}).

\textit{BBSRC conflicts.}
BBSRC's September 2016 statement on good scientific practice, still available on its website in December 2021, required assessors to declare conflicts and normally to decline to referee or withdraw from discussion. It identified ``members of the same university or institute department as the applicant(s)'' as ineligible to comment \citep{bbsrc_safeguarding}.
The register of interests for committee members listed institutions at which a member worked or had worked in the preceding four years \citep{bbsrc_register}. BBSRC's February 2022 guidance listed being ``employed by the same institution as the applicant(s)'' as a conflict \citep{bbsrc_reviewer2022}.

We applied the rule at the institutional level, consistent with the register, the 2023 guidance, and the MRC board rule \citep{mrc_meetings}. We counted an institutional tie if a member worked at any institution on the application and a collaborative tie if the member had coauthored a paper with an applicant in the preceding three years. We counted papers with at most 20 authors.

\textit{Potential recruits and recruitment at BBSRC.}
At each deadline, applicants did not yet know the awards from the immediately preceding round. For example, the second round of 2021 closed on 28 April, but the committee assessed the first round on 21 May \citep{bbsrc_standard2021}. We therefore considered PIs of other applications funded at the member's institution by the same committee at least two rounds earlier in the study period. We excluded anyone named on the application or attending the meeting.

To estimate the loss of panel fit from targeting, we used all eligible earlier rounds for 743 applications from the third round of 2018 onward (\hyperref[sm:4]{Supplementary Methods S4}). To measure recruitment opportunity, we required six eligible rounds (two years) and used the six most recent. This left 416 ranked applications from the second round of 2020 onward (Extended Data Fig.~\ref{fig:edopportunity}a).

Of the 907 ranked applications, two lacked a new member for comparison and one had an empty award record. The remaining 904 contributed to the comparison of returning and new members' institutions (Extended Data Fig.~\ref{fig:flowother} and \hyperref[sm:7]{Supplementary Methods S7}).

\textit{MRC applications and board membership.}
Four MRC boards funded 482 applications at 40 meetings held between June 2018 and March 2022 for which closing dates were available \citep{mrc_deadlines}. These were the Infections and Immunity Board, the Molecular and Cellular Medicine Board, the Neurosciences and Mental Health Board, and the Population and Systems Medicine Board \citep{mrc_boards}. We obtained applications from board decisions and Gateway to Research \citep{mrc_decisions,gtr} and scored fit as at BBSRC, using the closing date.

In the absence of attendance records, we used the MRC membership list in force on each meeting date. Lists took effect on 1 April each year. Archived lists covered 33 meetings (387 applications) and were missing for seven (95 applications). We excluded 28 applications that named a board member, leaving 359 ranked applications (Extended Data Fig.~\ref{fig:flowother}).

\textit{MRC conflicts and potential recruits.}
Board members who work at the same research organization as an applicant, co-applicant, or project partner must leave the room during discussion of the application \citep{mrc_meetings}. For the analysis of targeting, we counted a fixed tie if the member worked at the institution leading the application or had coauthored a paper of at most 20 authors with an applicant in the three years before the closing date.

Potential recruits were PIs of other applications led by the member's institution and funded by the same board at meetings in the two years before the closing date. Published funding decisions began in February or March 2017, depending on the board. The 289 ranked applications with two years of prior records contributed to both the opportunity and targeted loss analyses (\hyperref[sm:4]{Supplementary Methods S4}). We repeated the opportunity analysis for the two boards with published decisions for every meeting.

To compare serving and former members' institutions, we excluded 182 applications with incomplete board lists and one without a former member for comparison. This left 176 applications across 16 meetings (\hyperlink{si-mrc-use}{Supplementary Results}).

\textit{SNSF applications and Council membership.}
Across SNSF divisions I to III, 61 funding rounds with call deadlines from January 2015 to October 2024 yielded 7,324 funded applications. Division I covers humanities and social sciences, division II covers mathematics, natural and engineering sciences, and division III covers biology and medicine.

We used Research Council members in office in the application's division at the call deadline. We reconstructed terms from election announcements and annual reports listing members on 31 December each year from 2013 to 2024, using reported start and end dates where available \citep{snsf_reports}.

\textit{SNSF institutes and conflicts.}
SNSF considers institutional size and structure when assessing how closely members are connected to applicants. A shared institute or a closely associated unit generally signals a conflict. SNSF also recommends that the referee and co-referee come from outside the applicant's university where possible \citep[section~3.2.1]{snsf_coi}. We used a shared institute to identify an institutional tie.

For Council members, the reference date for identifying an institute was the midpoint of the term. For co-applicants and project partners, it was the call deadline. We considered grants within five years of the reference date on which the person was the responsible applicant and used the institute on the nearest grant. If none was available, we used the most recent workplace on the person's SNSF record.
Institute names appeared in four languages. We standardized accents, function words, and selected spellings, then required both the research institution and the set of words in the institute name to match.

We counted a fixed tie if the member's institute held the grant or the member had coauthored a paper of at most 20 authors with the responsible applicant or a co-applicant in the three years before the call deadline.

\textit{SNSF reviewer fit and recruitment.}
We scored fit as at BBSRC using application titles and abstracts from SNSF open data \citep{snsf_data}. We linked members to OpenAlex by the ORCID in their SNSF record or by name and institution. Of 183 members, 171 had a fit score.
For analyses requiring reviewer ranks, we excluded 146 applications that named a serving member as responsible applicant or co-applicant. Five of the remaining 7,178 applications had too little text to score, leaving 7,173 ranked applications. For the comparison of recruitment during and after Council representation, we did not need reviewer ranks and could include all 7,324 applications (Extended Data Fig.~\ref{fig:flowother} and \hyperref[sm:7]{Supplementary Methods S7}).

Potential recruits were responsible applicants on other project grants held at the member's institute in the same division. We required the grants to have started in the five years before the call deadline. We excluded the responsible applicant, co-applicants, project partners, and all serving members. We repeated the analysis restricting recruits first to the proposal's discipline group (one of 27) and then to its main discipline (one of 152).

\subsubsection*{S2. Record linkage and institutional affiliations}\label{sm:2}

At NIH, we linked people to their publications to measure fit and linked institutions across rosters and awards to identify conflicts and potential recruits. For co-PIs, we also needed to establish where they worked at the application deadline.

\textit{OpenAlex authors at NIH.}
We linked 35,478 of 38,680 PIs to OpenAlex author records \citep{priem2022openalex}. We first used papers that named the PI as an author and acknowledged the PI's own NIH grant, then supplemented these links with matches by name and institution.

For reviewers, we considered OpenAlex records with at least three works. We required a matching surname and either a matching first name or, when OpenAlex listed only an initial, a matching first initial.
All distinctive words in an OpenAlex affiliation had to appear in the reviewer's roster text. The affiliation's recorded years had to overlap the period from four years before the reviewer's first roster year through one year after the last.
We ranked matches by agreement on the full first name, the number of matching distinctive words in the affiliation, and the number of works. We retained the highest-ranked record and up to two others among the top three if they matched the full first name and listed at least ten works.
This matched 88.2\% of the people listed on the downloaded rosters.

Researchers who appeared both as reviewers and as PIs allowed us to check whether the two procedures identified the same OpenAlex records.
We matched reviewers to PIs by surname, first given name, and Research Organization Registry (ROR) identifier. We identified 20,857 reviewers who matched exactly one PI and whose matched PI had an OpenAlex record. The reviewer procedure identified at least one OpenAlex record for 19,701 of them (94.5\%).
A PI could have several OpenAlex IDs. For these 19,701 reviewers, the PI's records included the top-ranked reviewer ID in 94.8\% of cases and at least one retained ID in 97.7\%.

\textit{Institutional matches at NIH.}
Institutions can appear under different names on NIH rosters and awards. We linked the two sources using people who appeared in both and, separately, ROR identifiers.
We matched reviewers to contact PIs by surname, first given name, and state. We required the award's fiscal year to differ from the roster's calendar year by at most one. We linked a roster institution to an award institution if at least three distinct names matched across the two institutions and these names accounted for at least half of all matched names at the roster institution. We treated institutions connected directly or through a chain of these links as one institution.
These links covered 91,494 of 104,555 standing seats (87.5\%) and 95.9\% of applications.

For the applicant institution, we also used ROR. We matched records that the ROR affiliation service assigned to the same institution in the same state. Matches chosen by the service covered 83.2\% of all 208,515 seats, including mail reviewers, and 84.5\% of the 54,091 awards.
The wider definition added matches inferred from city and state names (another 10.6\% of seats and 12.3\% of awards) and matches across states. We used this definition for fixed ties and as a sensitivity bound.

We treated campuses in different states as separate institutions under the regulatory exception for sufficiently independent components of a large institution \citep{cfr_52h}.
NIH guidance allows a reviewer in one school of a university to review an application from another if the reviewer's responsibilities do not significantly affect that school \citep{nih_coi2012}.
At universities with multiple schools in NIH award records, we counted two people as sharing an institution if their schools matched or either school was unknown.
When a school was unknown, this convention could count ties and potential recruits that would not require recusal \citep{nih_coi2012}.

\textit{Schools within universities in the NIH analysis.}
For Fig.~\ref{fig:oppprice}, Fig.~\ref{fig:resilience}c, and Supplementary Fig.~\ref{fig:commonNIH}, we first looked for the reviewer's school on the roster for that meeting, then on the reviewer's other roster entries at the same institution in any year, and finally on the reviewer's own NIH awards there. For the contact PI, we gave precedence to the award under study. For co-PIs and potential recruits, we used the school most often listed on their awards at that university within three years before or after the meeting. We broke ties using the nearest award and, if no award named a school within that window, used the nearest award that did.

For the NIH recruitment comparisons in Fig.~\ref{fig:use}b,c, we used only roster entries and awards preceding the estimated due date to identify reviewers' and co-PIs' schools. We applied the same cutoff to the schools of reviewers, co-PIs, and potential recruits when choosing a co-PI in Fig.~\ref{fig:use}d. We took the contact PI's school from the application award and used the main school assignments to form panels at the meeting.

To match institution names and identify universities with multiple schools, we used records from all years. We also used later evidence to establish where a co-PI worked at the due date, as described below.

\textit{Co-PI affiliations at NIH.}
We sought each co-PI's primary institution at the application's due date.
We first used the institution on the most recent award the co-PI held as contact PI in the preceding five years, restricting awards to institutions linked through people. The contact PI is NIH's point of contact for an award.
To fill gaps and identify moves, a language model (OpenAI Codex CLI, gpt-6.2-astra) selected one institution per co-PI and due date from a closed list. Evidence came from the person's RePORTER awards as contact PI, OpenAlex profiles linked through acknowledgments of those awards, and affiliations on papers acknowledging the application's grant or coauthored with its contact PI.
The model saw neither the applicant institution nor the reviewer roster.
The prompt is in the code repository.

We retained the institution identified from award records unless manual review changed the assignment. When award records alone did not identify an institution, we considered high- and medium-confidence model assignments, subject to manual corrections. We treated low-confidence or missing model assignments in this group as unknown.

\textit{Manual review of co-PI affiliations.}
We checked 1,396 assignments by hand, each for one co-PI at one due date. The assignments comprised 349 disagreements with award records, 865 medium-confidence assignments to institutions linked to the rosters, 62 unresolved campuses, 20 disagreements between high-confidence assignments and a simpler rule, and a sample of 100 high-confidence assignments for people who had never served as contact PI.
We sampled 50 assignments supported only by coauthored papers and 50 from the other high-confidence assignments in this group. The review confirmed 99 of the 100 sampled high-confidence labels.

Counting each co-PI once per application, we identified an institution for 95.3\% of 14,403 co-PI appearances, up from 48.2\% with awards alone. The identified affiliations include 310 co-PI appearances with unverified medium-confidence assignments to institutions we could not link to the rosters.

\textit{Validation against withheld awards.}
We withheld award records from the preceding five years for 300 co-PIs with a recent award. The model made 261 high-confidence assignments, of which 96.9\% agreed with the withheld records.

\textit{Collaborative and fixed ties at NIH.}
For the collaborative tie, we considered articles and preprints coauthored by a reviewer and a PI in the three years before the meeting.
NIH generally exempts papers with very many authors and names no cutoff.
We used a limit of 20 authors and repeated the analysis with limits of 5, 10, 50, and 100 authors, with no limit, and within each author-count band.
We counted a shared grant if a reviewer and a PI on the application were both PIs on another NIH grant. We included new and renewal awards with nine activity codes (R01, R03, R15, R21, R34, R35, R37, R61, and UG3), mainly R01 and R21. The budget period had to begin before the meeting. We retained projects that overlapped the preceding three years or had no recorded end date.
The main analysis counted both papers and grants. Analyses varying the author limit or following coauthors across applications used papers alone.

A visible tie could thus arise from a shared institution, a qualifying paper, or a shared grant.
For analyses of recruitment, we first set aside reviewers who were PIs on the application, had a collaborative tie with a PI, or worked at the applicant institution. We identified the applicant institution through people or any ROR match, including the wider match. A co-PI's affiliation alone did not count as a fixed tie. We then selected the best-matched standing reviewer among those without fixed ties.
In 95.2\% of the 48,796 ranked applications, this reviewer also ranked first among all standing reviewers.

\subsubsection*{S3. Measurement and validation of reviewer fit}\label{sm:3}

We evaluated reviewer fit in two ways at NIH. We tested whether the measure identified investigators as experts on their own proposals and whether it identified the study section assigned to review each proposal.

\textit{Text and ranking.}
NIH proposal titles and abstracts came from RePORTER. SPECTER2 is a transformer trained on citation links between papers \citep{cohan2020specter,singh2023scirepeval}. In an external comparison limited to titles and abstracts, it best matched researchers' own expertise ratings \citep{stelmakh2023gold}.
For the main NIH ranking, we considered articles and preprints with at most 50 authors published in the five years before the meeting. We omitted papers coauthored with any PI on the application. We ranked a reviewer's eligible papers by cosine similarity to the application and averaged the three highest similarities. We required at least three papers. Using the three most similar papers lets a reviewer with publications in several fields score highly in any one of them.
Reviewers with more papers also have more chances to match an application. We accounted for publication counts when estimating the expected number of ties among the best-matched reviewers (\hyperref[sm:4]{Supplementary Methods S4}).

We paired each NIH application with each standing reviewer at its meeting.
Of the 759,877 reviewer--application pairs, 91.8\% involved a reviewer linked to OpenAlex and 89.6\% received a fit score.
Of 48,852 applications, 48,796 had at least five scored standing reviewers and qualified for ranking. Within each application, we ranked scored reviewers by fit. For comparisons of rank across rosters of different sizes, we spaced positions evenly from 0 (best fit) to 100 (worst fit).

\textit{Reviewers' own applications.}
We identified PIs on new R01 and R37 awards who subsequently served as standing reviewers and selected the first meeting each attended in that role within three years after the award began. We drew 3,000 reviewer--award pairs at random and applied all three text measures to the same pairs.

We ranked each PI against the standing reviewers at that meeting. For everyone, we used papers from the five years before the award began, including the PI's own papers. We recorded how often the PI ranked first. We required a score for the PI and at least five scored standing reviewers, including the PI. All three measures yielded ranks for the same 2,960 pairs.

\textit{Assignment to study sections.}
We considered review cycles with at least 20 applications and at least five meetings after excluding ambiguous meeting assignments. We randomly sampled up to 100 applications per cycle.
For each application, we considered study sections that met in the same cycle. We used papers published in the five years before each section's meeting.
We excluded reviewers whose surname and first given name matched those of a PI, whose institution's ROR identifier matched that of the applicant institution, or who had coauthored a paper with a PI in those five years.
We required at least three remaining standing reviewers with fit scores per section. We averaged the five highest scores, or all available scores if only three or four reviewers qualified. We retained an application only if its assigned section met the same requirement.

For 3,700 applications, we recorded how often the assigned section ranked first among all qualifying sections in the cycle. We then narrowed the comparison to related sections in the same integrated review group (IRG). This comparison required at least one other qualifying section in the assigned section's IRG, leaving 1,988 applications.
We used the CSR list of review groups available at the time of analysis. It covered fewer sections in older cycles, so recent cycles contributed more to the within-group comparison.

\textit{Choosing the text measure.}
We applied the same ranking procedure to SPECTER2, a word-frequency measure (TF-IDF), and a biomedical search model (MedCPT \citep{jin2023medcpt}). For SPECTER2, we used the proximity adapter. For MedCPT, we used the article encoder for both applications and papers. For both models, we limited each input to 512 tokens and normalized the vector for the first token to unit length.

For TF-IDF, we fitted the vocabulary and inverse document frequencies to all application texts and a random sample of up to 1.5 million papers. We removed English stop words, used sublinear term frequencies, and retained up to 500,000 terms appearing in at least five documents and at most half of the documents.
Our initial comparison used the mean reciprocal rank of the assigned section within its IRG. An application contributed 1 if its assigned section ranked first, $1/2$ if it ranked second, and so on. We averaged these values across applications and chose SPECTER2 because it had the highest mean in that comparison.

\textit{Overlap between the initial and final samples.}
For both the initial comparison and the final assessment, we sampled from the same 37 NIH review cycles, using a different random seed for each draw. Of the 3,700 applications in the final sample, 350 also appeared in the initial sample, including 205 of the 1,988 used for the within-IRG comparison. For the analysis of investigators' own applications, the two samples shared 2,952 of 2,960 reviewer--award pairs.

In the final sample, mean reciprocal ranks within IRGs were similar (SPECTER2, 0.8231, MedCPT, 0.8226, and TF-IDF, 0.8192). Extended Data Fig.~\ref{fig:validation} reports how often the investigator or assigned section ranked first in each comparison. For each NIH comparison, we calculated the chance of ranking first by averaging $1/n$ across observations, where $n$ was the number of scored standing reviewers (including the PI) or qualifying study sections.

\subsubsection*{S4. Panel construction, exclusions, and potential recruits}\label{sm:4}

\textit{Selecting and evaluating the panel at NIH.}
Each split applied to all reviewers and applications. A paper coauthored by two reviewers therefore belonged to the same set for both. We sampled five eligible papers per reviewer from each set and omitted reviewers with fewer than five in either set. We applied the panel eligibility criteria separately in each direction (Methods, \textit{Independent assessment of fit}).

\textit{Institutional exclusions at NIH.}
Another school of the applicant's university could qualify as an outside institution.
At universities with several schools, we excluded standing reviewers from the same school together. When choosing a target, we treated each reviewer whose school was unknown as a separate unit.
We repeated both the targeted and random exclusions with all outside institutions, including those without a potential recruit. In this analysis, we treated each reviewer whose institution we could not link as a separate institution.

\textit{Which evaluations contributed to the loss estimate.}
For ordinary exclusions in Fig.~\ref{fig:oppprice}a, we averaged panel fit and loss only over evaluations in which the tie under study excluded at least one reviewer. If the tie excluded reviewers but none sat on the initial panel, we included the evaluation with zero loss. We calculated mean roster fit across all usable evaluations.

Averaging within applications before pooling gave each application one contribution to the numerator and one to the denominator, regardless of the number of usable evaluations.

\begin{figure}[htbp]
\centering
\includegraphics[page=11,width=112mm]{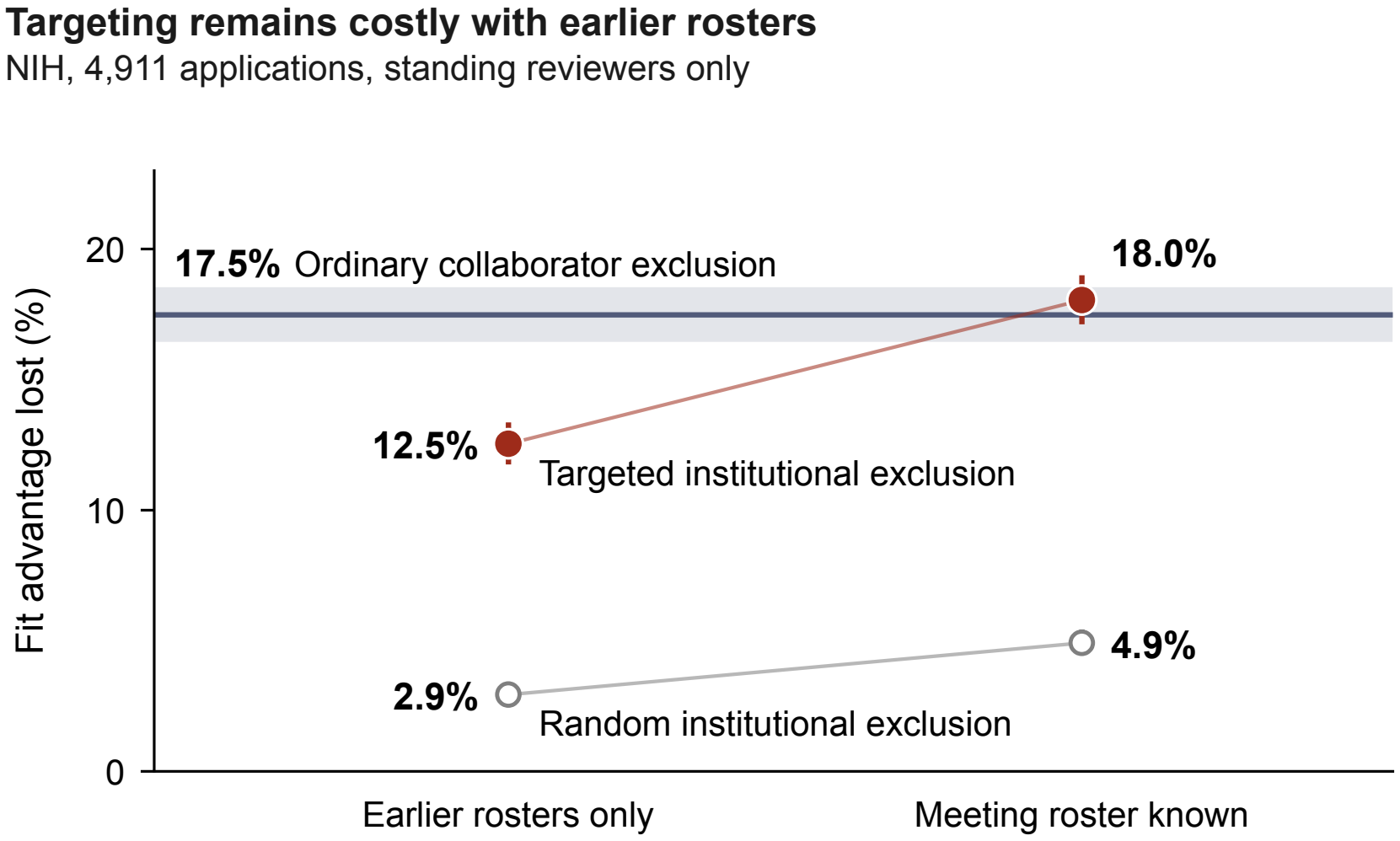}
\caption{\textbf{Targeting with earlier and meeting rosters at NIH.} All five estimates use the same 4,911 applications and the fit advantage before excluding collaborators. We compared the institution predicted to cause the greatest loss with a random choice among the same institutions. The horizontal line shows the loss from excluding collaborators. Bars and shading show 95\% confidence intervals.}
\label{fig:commonNIH}
\end{figure}

\textit{Comparisons on the same NIH applications.}
At NIH, 5,127 applications allowed us to compare collaborator exclusions with targeted institutional exclusions using the meeting roster (Extended Data Table~\ref{tab:price}). Of these, 216 lacked an eligible target on earlier rosters. For 204, we found no standing reviewer listed in the year before the due date. For the other 12, no institution on those rosters had a potential recruit. Supplementary Fig.~\ref{fig:commonNIH} compares the two sources of roster information on the remaining 4,911 applications.

\textit{Random exclusions of reviewers and institutions.}
For ordinary exclusions, we held fixed the number of reviewers removed and gave every subset of that size the same probability. Across these subsets, we calculated each reviewer's probability of serving on the final three-person panel. We multiplied each reviewer's fit on the evaluation papers by that probability, summed the products, and divided by three to obtain the expected panel fit.

For targeted exclusions, the random comparison gave each eligible institution equal weight, regardless of how many reviewers it employed. In the main analysis, an institution qualified if it had a potential recruit and at least three eligible reviewers would remain after its exclusion.

\textit{Distribution of candidates at NIH.}
We next varied which institutions had potential recruits while keeping their number fixed. If $m$ eligible institutions had a potential recruit, we gave equal probability to every subset of $m$ eligible institutions linked to NIH award records.
Within each subset, we chose the institution whose exclusion caused the greatest predicted loss. We measured that loss on the held-out papers and calculated its exact expectation over all subsets (\hyperlink{si-distribution}{Supplementary Results}).

\textit{Panel fit on held-out papers.}
We also expressed panel fit in percentiles. For each panel member, we calculated the percentage of scored reviewers on the roster with lower fit on the held-out papers and added half the percentage with equal fit.
We averaged these percentiles over the three panel members. Higher percentiles indicate better panel fit. By contrast, for individual reviewers in Supplementary Tables~\ref{tab:enrich} and \ref{tab:bands}, we report position from the top of the roster, with 0 indicating the best fit.

\textit{Other funders.}
At BBSRC, we used all eligible earlier rounds to identify potential recruits for the loss analysis (743 applications from the third round of 2018 onward). For recruitment opportunity, we required two years of prior records (416 applications).
At MRC, either affiliation of a member listed with two organizations could establish a fixed tie. For institutional exclusions, we grouped that member with the first organization listed.
We estimated the cost of targeted institutional exclusion for the 289 ranked applications with two years of funding decisions before the closing date.
At SNSF, we applied the exclusion at the institute level.
The resampling units for the loss estimates were committee meetings at BBSRC, combinations of field and meeting date at MRC, and combinations of field and call deadline at SNSF.

\textit{Ties among the best-matched reviewers at NIH.}
We estimated the number of reviewers with visible ties expected among the top $k$ matches if ties were equally likely among reviewers with similar publication counts (Extended Data Fig.~\ref{fig:reach}).
Across ranked applications, we divided scored reviewer--application pairs into fifths by the number of papers representing the reviewer for that application.
Within each application and fifth, we held the number of visible ties fixed.
For each cutoff $k$, we multiplied that count by the fraction of reviewers in the fifth who ranked among the top $k$ for the application.
We summed these expected counts across fifths and applications. The ratio of the observed total to the expected total measures how strongly ties concentrate among the best matches.
Including each tied reviewer in the reference group pulls the ratio toward one in small groups.
We calculated percentile 95\% confidence intervals from 2,000 resamples of meetings because applications at the same meeting share a roster.

\textit{Candidates and coauthorship at NIH.}
We used articles and preprints with 2--20 authors published from 2008 onward and before the due date. We counted a direct link when the candidate had coauthored with any PI on the application.
A shared coauthor had to be outside the team and distinct from both the candidate and the reviewer.
For the random reviewer comparison under each coauthorship restriction, we calculated the fraction of scored standing reviewers without fixed ties whose institutions had a qualifying candidate. The pool included the best match. We averaged the fractions across applications, giving each application equal weight. We estimated paired differences by resampling study sections 5,000 times.
For the comparison with actual team members, we required OpenAlex author records for both the outside co-PI and at least one other PI on the application.

\subsubsection*{S5. Reviewer information and availability}\label{sm:5}

\textit{Earlier NIH rosters.}
We assumed that applicants knew their study section (Figs.~\ref{fig:oppprice}c and \ref{fig:resilience}c, Supplementary Fig.~\ref{fig:commonNIH}). We reconstructed the earlier roster from everyone who held a standing seat on that section in the year before the estimated due date, regardless of subsequent attendance. We used each reviewer's last standing affiliation before the due date and papers published in the preceding five years.

We excluded reviewers whose names matched those of the application's PIs or who were affiliated with the applicant institution. We also excluded reviewers who, in the preceding three years, had coauthored a paper of at most 20 authors with a PI or shared a multi-PI grant with one.

We assumed that applicants knew the schools of reviewers and potential recruits within each university. We used the same school assignments as for meeting rosters, which could draw on records dated after the due date (\hyperref[sm:2]{Supplementary Methods S2}). We required awards to precede the due date. We excluded PIs on the application and reviewers holding standing seats at the meeting from the pool of potential recruits. For the separate comparison in Fig.~\ref{fig:use}d, see \hyperlink{si-copi-design}{selection of potential recruits}.

To test whether later records affected the results in Fig.~\ref{fig:resilience}c and Supplementary Fig.~\ref{fig:commonNIH}, we restricted two decisions to records preceding the estimated due date. We used those records to identify the schools of reviewers and potential recruits and to determine which standing reviewers to exclude from the pool of recruits. We kept the applicant team's school assignments and fixed ties unchanged. We estimated paired differences by resampling study sections 5,000 times for Supplementary Fig.~\ref{fig:commonNIH} and 2,000 times for Fig.~\ref{fig:resilience}c (\hyperlink{si-timing-check}{Supplementary Results}).

\textit{Targeting an institution at NIH.}
For Fig.~\ref{fig:resilience}c and Supplementary Fig.~\ref{fig:commonNIH}, we ranked eligible reviewers on the earlier rosters. For each outside institution with a potential recruit, we predicted how much panel fit would fall if its reviewers were excluded. We chose the institution with the greatest predicted loss. If several tied, we chose the one with the highest-ranked eligible reviewer on the earlier rosters. This rule also applied when all predicted losses were zero because no eligible institution had a reviewer among the three best matches. The random comparison gave each eligible institution equal weight. We also repeated both choices without requiring a potential recruit.

We evaluated each choice on the subsequent meeting roster. We used one set of five papers per reviewer to form the panel and another to measure the loss. Papers used to measure the loss could not enter the earlier ranking. If no eligible reviewer from the chosen institution attended, we recorded zero loss.

In Supplementary Fig.~\ref{fig:commonNIH}, we drew panels from standing reviewers. In Fig.~\ref{fig:resilience}c, we kept the target institution fixed as we expanded the pool from standing reviewers alone to standing and temporary reviewers. When applicants knew the meeting roster, we instead selected the costliest eligible institution separately for each pool.

\textit{Displacing a reviewer from the panel at NIH.}
For Fig.~\ref{fig:oppprice}c, we followed individual reviewers from the earlier rosters to the meeting. We used separate sets of five papers to rank targets and to select the panel. Each evaluation required at least five scored standing reviewers at the meeting, including at least four without fixed ties, and at least five scored reviewers on the earlier rosters, including at least one without a fixed tie.

We took each of the three highest-ranked eligible reviewers in turn as the target. We used a rank only when it was available and three standing reviewers could still serve after exclusion. We recorded whether a potential recruit was available at the target's institution, whether the target also attended, and whether recruitment would have displaced the target from the panel drawn from standing and temporary reviewers. Displacement required the target to sit on the initial panel and still belong to the targeted unit at the meeting. Removing a colleague alone did not count.

The random comparison gave every eligible target in an evaluation equal weight, including the three best matches. For each rank and the random comparison, we averaged over eligible evaluations within each application and then gave all 45,223 applications equal weight. We recorded zero displacement if no recruit was available, the target did not attend, or the target was absent from the initial panel. Extended Data Fig.~\ref{fig:edopportunity}c varies the papers used to rank targets while holding the meeting panels fixed.

\textit{Excluding the best match's institution at NIH.}
We selected the institution of the best-matched reviewer on the earlier rosters and excluded all standing reviewers from that institution. For this analysis, we measured the loss using the full publication record within the five-year window. We recorded zero loss if the chosen institution had no reviewer in the pool at the meeting.

\textit{Earlier NIH rosters restricted to attendees.}
We retained only standing reviewers who appeared on both the earlier rosters and the meeting roster (\hyperlink{si-temporary}{Supplementary Results}).
We used papers from the five years before the due date and the main definitions of ties, ranked applications, the best-matched reviewer, and potential recruits.
We chose the costliest outside institution with a potential recruit on the restricted roster and measured the loss on the full standing roster at the meeting.

\textit{Coverage of BBSRC meeting attendees.}
To assess coverage of meeting attendance, we used the last archived committee and pool lists before each round's deadline \citep{bbsrc_pool}. The median gap between the archived pool list and the deadline was 348 days.
We matched names by surname and first initial. For pool members, we also required a match on the first two letters of the first name or on the institution.
Across 907 applications, the lists covered an average of 85.1\% of scored meeting members and included the best-matched member without a tie in 88.1\% of applications.
Adding the first archived pool list after the deadline raised these shares to 92.9\% and 93.8\%, respectively.

\subsubsection*{S6. Funding probability model}\label{sm:6}

\textit{The two panels.}
For Fig.~\ref{fig:incentive}, we used fit scores from 47,157 NIH applications for which a university-wide exclusion replaced one reviewer. We ranked reviewers without fixed ties by fit. The first three formed the original panel. The fourth replaced the first, with proposal quality and the funding cutoff held fixed. We used the individual fit scores of the outgoing and incoming reviewers. For the two continuing reviewers, only their mean fit was available, so we assigned it to both.

\textit{Reviewer scores.}
We reversed the NIH scale so that higher model scores favored funding.
For an application of quality $q$, the score of reviewer $j$ was
\[
S_j=q+\frac{t}{\sqrt{\rho}}(b f_j-d_j)+\varepsilon_j,
\qquad
\varepsilon_j\sim N\!\left(0,\frac{1-\rho}{\rho}\exp(\lambda f_j)\right).
\]
We standardized proposal quality so that $q\sim N(0,1)$ and expressed reviewer fit $f_j$ in roster standard deviations above or below the roster median. At median fit, quality accounts for a fraction $\rho$ of the variance of an impartial score. The standard deviation of that score is therefore $1/\sqrt{\rho}$ on the quality scale.
Conditional on quality and fit, errors are independent across reviewers. A one-unit increase in fit multiplies the error variance by $\exp(\lambda)$.

The term $b f_j$ captures how the expected score varies with fit. The penalty $d_j$ captures how much more harshly reviewer $j$ scores this particular proposal than its quality and fit would warrant. We expressed $b$ and $d_j$ in standard deviations of a single score at median fit.
The weight $t$ determines how much of each shift carries through discussion relative to the weight on quality. A penalty $d_j$ from one reviewer therefore lowers the three-reviewer mean by $t d_j/(3\sqrt{\rho})$.
In Fig.~\ref{fig:incentive}a,b, we set $b=0$ and assigned a penalty only to the best match. We varied the penalty and its weight in \textbf{b}. In Fig.~\ref{fig:incentive}c, we set all penalties to zero and varied $b$ with $t=1$.

\textit{NIH scores and the two-point deviation.}
The public review data were sampled from 54,740 R01 applications by Black and white PIs evaluated by CSR in council years 2014--2016 \citep{erosheva2020nih}.
We pooled the study groups, counted each application--reviewer pair once (170 reviews appeared in two groups), and retained applications with at least two preliminary scores. This left 13,221 scores for 4,554 applications.
A one-way random-effects model allowing for unequal numbers of reviews attributed 35\% of score variance to differences between applications ($\rho$). Because the public file did not record reviewer fit, we treated the pooled estimates of $\rho$ and the score standard deviation as values for a reviewer of median fit. When $\lambda=0$, these values apply at every level of fit.
Preliminary scores differed by at least two points in 5,524 of 13,005 within-application reviewer pairs (42\%).
For Fig.~\ref{fig:incentive}a, we assumed that the applicant anticipated a two-point penalty and that it carried through discussion in full ($t=1$). Dividing two NIH points by the standard deviation of preliminary scores (1.69 points) gave $d_j=1.18$ for the best match.

\textit{Funding probabilities.}
An application received funding when the mean of its three scores exceeded $c$. For a given panel, the mean score at quality $q$ is normally distributed with expectation $q+\mu$ and variance $\sigma^2$, where
\[
\mu=\frac{t}{3\sqrt{\rho}}\sum_{j=1}^3(b f_j-d_j),\qquad
\sigma^2=\frac{1-\rho}{9\rho}\sum_{j=1}^3\exp(\lambda f_j).
\]
The probability of funding is therefore $\Phi((q+\mu-c)/\sigma)$, where $\Phi$ is the standard normal cumulative distribution function.

\textit{Calibrating the score cutoff.}
We set all penalties to zero on the original panels. To construct a representative panel, we averaged the score shifts $\mu$ and the standard deviations $\sigma$ separately across panels.
For each candidate cutoff, we averaged this panel's funding probability over 2,001 equally spaced midpoint quantiles of the standard normal distribution of quality. We chose the cutoff $c$ that gave the specified funding rate.

We then held $c$ fixed and returned to each application's own panels. At each quality level, we calculated the funding probability before and after replacement for each application. We averaged each probability across applications with equal weights and subtracted the original mean probability from the new one.

\textit{The funding line.}
The cutoff $c$ is a score. The funding line is the proposal quality at which the original panels, with all penalties set to zero, give an average funding probability of 0.5. In Fig.~\ref{fig:incentive}a,b, $b=0$, so at $q=c$ every such panel gives $\Phi(0)=0.5$, regardless of its score variance. In Fig.~\ref{fig:incentive}c, we located the line numerically for each value of $b$.

At the funding line in Fig.~\ref{fig:incentive}a, a single penalty carried through in full gives a funding probability of $\Phi(-d_j/(3\sqrt{\rho}\,\sigma))$ on the original panel. We evaluated this expression using each original panel's own $\sigma$ and averaged across applications to obtain 23\%. Replacing the harsh reviewer removes the only shift in the mean, so the probability returns to 50\%.

\textit{Changing the funding rate.}
Changing the funding rate moves the score cutoff and the funding line by the same amount. At the line, $q-c$ and hence the gain from excluding a reviewer with a given penalty stay constant.
At rates of 10\%, 20\%, and 30\%, the line was near the 96th, 87th, and 76th percentiles, respectively, with $b=0$.
For an application of fixed quality, the gain can differ across rates. At the 80th percentile, excluding the reviewer with a two-point penalty raised the chance of funding from 4\% to 15\% at a 10\% funding rate and from 28\% to 56\% at a 30\% rate with $t=1$ (Fig.~\ref{fig:incentive}a).

\textit{Funding rates and score scales.}
For context, NIH funded 11\% of new and renewal R01 applications in fiscal year 2025 \citep{nih_success2025}. UKRI funded 22\% of applications decided in 2023--24 \citep{ukri_outputs2024}, and SNSF funded 30\% of project funding applications in 2025, excluding Spark and special projects \citep{snsf_annual2025}.
On the NIH scale, the expected impartial score was the preliminary mean of 4.01 minus $1.69\sqrt{\rho}$ (1.00 point) per standard deviation of quality above the mean.
At the funding line, this gave 2.29 at a 10\% funding rate and 2.88 at a 20\% rate. The best 10\% of the 4,554 applications averaged 2.33 or better.
NIH labels scores of 2, 3, 4, and 5 outstanding, excellent, very good, and good \citep{nih_scoring2015}.
At a 20\% funding rate, a two-point deviation thus changes a score near 3 (excellent) to one near 5 (good).
On BBSRC's 1.0 to 6.9 scale, excellent corresponds to 5.0 to 5.9 and good to 3.0 to 3.9 \citep{bbsrc_slola2021}. We matched these labels and assumed the same scoring noise as at NIH.
On MRC's scale of 1 to 10 (best), the corresponding scores are 8 and 6 \citep{mrc_panel2026}.

\textit{Scores after discussion.}
For 2,375 discussed applications, all assigned reviewers had final scores. We used their scores after discussion, excluding the votes of other panel members. Of these applications, 1,976 had three reviewers, 336 had two, 60 had four, and 3 had five.
We estimated two slopes. Within applications, we subtracted the application mean from each reviewer's score, separately for preliminary and final scores. Regressing centered final scores on centered preliminary scores gave $a=0.52$ (95\% confidence interval 0.50 to 0.54).
Across applications, regressing the final mean on the preliminary mean gave $\beta=1.17$ (1.14 to 1.20).

We obtained percentile 95\% confidence intervals for both slopes from 2,000 resamples of applications.

Reviewers can converge without changing the mean score. If each moves the same fraction of the way toward the preliminary mean, their mean stays fixed. In the data, differences between application means tended to widen ($\beta>1$).
To relate these slopes to $t$, let $\kappa>0$ denote the weight on quality in final scores. Suppose a one-point error in one preliminary score shifts each of the other two reviewers' final scores by $h$ points.

Under a common linear response with new errors uncorrelated with preliminary scores, the within-application slope $a$ measures the difference between the original reviewer's response and each colleague's response. The original reviewer therefore responds by $a+h$ points. The preliminary mean changes by $1/3$ point and the final mean by $(a+3h)/3$ points.

For three reviewers at median fit, quality accounts for a fraction $r=3\rho/(1+2\rho)=0.61$ of the variance of the preliminary mean, using unrounded $\rho$. The remaining fraction $1-r$ comes from reviewer errors. The between-application slope weights the responses to these two components by their shares of variance, giving
\[
\beta=\kappa r+(a+3h)(1-r),\qquad
t=\frac{a+3h}{\kappa}=\frac{(a+3h)r}{\beta-(a+3h)(1-r)}.
\]
The two slopes leave $h$ undetermined. If $h\geq 0$ and the penalty carries the same weight as an ordinary error, $t$ reaches its minimum at $h=0$. Substituting $h=0$ gives $t=ar/[\beta-a(1-r)]$. The estimated conditional lower bound was 0.33 with the pooled slopes and 0.31 with slopes from the 1,976 applications with three reviewers.

In Fig.~\ref{fig:incentive}b, we applied the weight of 0.33 to the penalty alone. We held the variance of $\varepsilon_j$ at its preliminary level to isolate the effect of attenuating the penalty. The resulting 40\% funding probability applies to this scenario. The lower bound on the weight does not imply a bound on funding probability after discussion.

\textit{Linking fit to the mean and variance of scores.}
At a US funder (725 applications), we regressed differences in scores between reviewers of the same application on differences in self-rated expertise, standardizing both measures \citep{gallo2016influence}.
One standard deviation more expertise corresponded to a score 0.14 standard deviations less favorable.
To estimate how the dispersion of scores varied with expertise, we regressed $\log(e^2+0.01)$ on the pair's mean standardized expertise, where $e$ was the residual from the score regression.
Residual score differences tended to be more dispersed at higher levels of self-rated expertise. We used the estimated slope $\lambda=0.21$ (95\% confidence interval $-0.001$ to 0.400) for score variance in the main calculation. At the funding line, a two-point unfavorable deviation counted in full reduced the funding probability from 50\% to 20\%, 23\%, or 25\% at $\lambda=0$, 0.21, or 0.40, respectively. At the sensitivity benchmark ($t=0.33$), the corresponding probabilities were 39\%, 40\%, and 41\%.

At the Research Council of Norway (1,947 applications), external experts scored applications 0.15 standard deviations more favorably on average than panel reviewers evaluating the same applications \citep{hesselberg2026disagree}.
We equated one roster standard deviation of fit with one standard deviation of self-rated expertise in the US calculation and with the expert--panel contrast in the Norwegian calculation. Thus $b$ was negative in the US calculation and positive in the Norwegian calculation. We used the US conversion for $\lambda$ in all panels of Fig.~\ref{fig:incentive}.

\subsubsection*{S7. Recruitment from reviewers' institutions and its consequences}\label{sm:7}

\textit{NIH comparison based on earlier rosters.}
For each funded application, we compared institutions represented by recently listed reviewers with those represented by former reviewers on the same study section (Fig.~\ref{fig:use}a,b). We classified institutions from rosters available before the estimated due date, regardless of who later attended. We refer to the two groups as listed and off-roster institutions, respectively.
We used meetings from January 2017 through April 2026 because identifying former reviewers required three years of earlier rosters.

We linked the applicant institution to the rosters and treated all schools of the applicant's university as part of that institution.
Recently listed reviewers held a standing seat in the year before the due date. Former reviewers last held a standing seat more than one but no more than three years before that date and had a single affiliation across their listings in those three years. We excluded a former reviewer's entire university from the comparison group if anyone from it appeared on the section's rosters in the preceding year.

We used records preceding the estimated due date to determine reviewer fit, reviewers' affiliations and schools, and prior ties. To establish where co-PIs worked at the due date, we also used later records as described in \hyperref[sm:2]{Supplementary Methods S2}.
We distinguished schools using the rules described below for the attendance comparison, with reviewer records limited to the period before the due date. If an institution had both listed and former reviewers, we classified it as listed and used only its listed reviewers to determine its rank.

We excluded the entire university if a listed or former reviewer shared a name with a PI elsewhere or had published or held an NIH award with that PI in the preceding three years. Ties to a co-PI at the reviewer's own university did not count. We also excluded universities sharing a Research Organization Registry identifier with the applicant institution. We measured institution size by the number of NIH PIs with an award there in the three complete fiscal years before the due date.

\textit{NIH samples and units of analysis.}
The sample depended on whether we required an outside co-PI. For Fig.~\ref{fig:use}b, 3,007 of the 3,752 applications with an outside co-PI and a linked applicant institution had both types of institution (253 study sections). For Fig.~\ref{fig:use}c, we also included applications without an outside co-PI. This expanded the sample to 29,570 applications across 267 study sections without adding recruitment events.

The 3,007 applications in Fig.~\ref{fig:use}b contributed 64,808 application--institution pairs. Each institution counted once per application, regardless of how many reviewers represented it or how many co-PIs it hosted. The outcome was one if the institution hosted at least one outside co-PI and zero otherwise.

We assigned each institution the rank of its best-matched reviewer and grouped ranks into three bands (1--3, 4--10, and 11+). We ranked both groups against the same reference set of scored standing reviewers listed in the preceding year. We retained the 6,474 pairs without a scored reviewer in a separate category.

\textit{Estimating differences by rank.}
For application $a$ and institution $i$, we fitted the linear probability model
\[
Y_{ai}=\alpha_a+\gamma_{b(ai)}+\beta_{b(ai)}L_{ai}+\delta_{s(ai)}+\theta_{p(ai)}+\varepsilon_{ai}.
\]
Here $Y_{ai}$ indicates that the institution hosted a co-PI and $L_{ai}$ indicates that it was recently listed. We gave each pair equal weight. The indices $b$, $s$, and $p$ denote rank band, institution size quintile, and publication count quintile for the best-matched reviewer. The reference categories were ranks 1--3 and the lowest quintiles. Each application had a single fixed effect $\alpha_a$. The coefficient $\beta_b$ estimates the adjusted difference between listed and off-roster institutions in band $b$.

The model uses comparisons across rank bands within applications and assumes that differences between bands are common across applications. Of the 3,007 applications, 995 had both types of institution at ranks 1--3, 1,884 at ranks 4--10, and 2,459 at ranks 11 and below. The 995 applications with both types in the top band accounted for 29 of the 92 listed institutions hosting a co-PI in that band and all nine off-roster cases.

\textit{From institutions to applications.}
Multiplying $\hat{\beta}_b$ by 1,000 gives the excess per 1,000 institutions. To express the excess for the top three ranks per 1,000 applications, we multiplied that rate by the mean number of listed institutions in that band per application ($7{,}145/3{,}007$).

\textit{Further adjustment at NIH.}
The main model adjusted for institution size and the publication count of its best-matched reviewer. We added 13 measures from records preceding the due date (Fig.~\ref{fig:use}b, open circles, and Supplementary Table~\ref{tab:furtheradjusted}).

Three measures described NIH funding. We counted distinct projects held at the institution in the last three complete fiscal years, summed their costs, and compared the project count with that in the previous three fiscal years.
Three measures described activity in the proposal's field. Over the preceding five years, we counted contact PIs at the institution with a new or renewal award reviewed by the study section and repeated the count for its integrated review group. We also counted the institution's awards among the 200 R01 and R37 awards from those years most similar to the application by SPECTER2. We omitted the application's own contact PI and project.

The CSR list covered 180 of the 305 study sections. We assigned 107 others to the integrated review group (IRG) in which the largest number of their standing reviewers (at least three) next held a seat. We assigned the remaining 18 to the most common IRG among the three listed sections closest in topic.

Six measures described prior collaboration. We recorded whether the contact PI had published with anyone at the institution in the preceding five years, how many papers they had written together, and how many of the contact PI's coauthors had also published with someone there. We counted papers linking the two institutions, both in absolute terms and relative to the output of both institutions, and multi-PI projects linking them. A seventh indicator identified institutions for which we could not retrieve publications because they lacked a Research Organization Registry identifier (8.6\% of application--institution pairs).
We counted funding and awards by school where the university had several and the school was known, and collaboration by university. We coded missing counts as zero. Costs were in millions of dollars. Counts and costs entered as $\log(1+x)$, and the change in projects as the difference of two such logarithms.
We used the same application--institution pairs and the same resamples of study sections in both models. Although all measures preceded the due date, some covered periods after a reviewer joined the section. The change between models therefore cannot isolate the contribution of any one measure.

\textit{Prior connections at NIH.}
We counted a prior tie to an institution if the contact PI had coauthored a paper with an NIH PI who held an award there or at another school of the same university in the five years before the due date. We included articles and preprints with 2--20 authors published from 2008 onward and before that date.
We excluded coauthors who had held a standing seat on the study section before the due date to isolate ties to the institution. In the attendance comparison, we excluded coauthors who had ever held such a seat.
We first tested for an excess of prior ties at listed institutions. We then added the prior tie as a covariate in the model for hosting a co-PI.
Separately, we identified institutions where the contact PI had an outside co-PI on a previously funded project with a different project number and added this indicator to the model.

\textit{Robustness of the main NIH comparison.}
We varied the definition of the comparison group, the criteria for assigning applications to review cycles, and the evidence used to locate co-PIs (Extended Data Table~\ref{tab:duedate}). For the top three ranks, we repeated the analysis with the prior coauthorship indicator described above. We also relaxed the rule for former reviewers' universities, allowing recent listings if no reviewer from that university held a standing seat in the preceding year.

We identified co-PIs who had held a standing seat on the section in the three years before the due date by matching first name, last name, and institution. We either omitted their applications or retained the applications and removed those reviewers from the lists.

We restricted the sample to applications whose award dates and application numbers indicated the same review cycle, then to those whose numbers also fell within a cluster. To locate co-PIs using only earlier records, we used either their own NIH awards in the preceding five years or any record before the due date. In each case, we required that we could locate every outside co-PI. Finally, we repeated the analysis counting co-PIs at any school of the university and, separately, counting only co-PIs with a recorded school.

\textit{NIH recruitment before and after changes in representation.}
We tracked recruitment from an institution before and after it gained or lost a standing seat on a given study section. We analyzed gains and losses separately. A gain was the institution's first standing listing on the section's rosters since January 2014, or its first in more than three years. A loss was its last standing listing, provided that it did not return within three years. We required one year of rosters before a gain and after a loss. We used all 46,853 funded applications with a linked applicant institution, with or without an outside co-PI, and counted all schools of a university as one institution. We used up to six review cycles before and nine after each change, with at least two on each side.

As in the main comparison, we classified applications using the rosters available before the estimated due date.

For a gain, earlier applications were due no later than the first meeting with a standing reviewer from the institution. They were due at least one year after the section's first roster and at a time when the institution was not recently listed. Later applications were due after that meeting while the institution was recently listed, including the year after its last standing listing.

For a loss, earlier applications were due while the institution held its seat, from its first to its last standing listing. Later applications were due more than one year after the last.

We matched each institution to up to ten others with a similar number of funded investigators in the study section's IRG. We counted contact PIs with a new or renewal R01 or R37 award reviewed by any section of the IRG in the five years before the first due date. Each institution needed at least one such PI. We ranked matches by the absolute difference in $\log(1+x)$, where $x$ is the PI count, and required at least three matches within 0.7. For a gain, matched institutions were not recently listed at any due date in the window. For a loss, they were recently listed at every due date. If fewer than three institutions qualified, we shortened the window.

For each due date, we counted the applications from other institutions and multiplied that number by the rate at which the matched institutions hosted an outside co-PI. This gave the expected number of cases. In each period, the gap was the observed minus the expected number, divided by the number of applications. We subtracted the earlier gap from the later gap separately for each change in representation. We averaged gaps and changes with weights $n_0n_1/(n_0+n_1)$, where $n_0$ and $n_1$ are the numbers of applications in the two periods. To obtain 95\% confidence intervals, we resampled the 37 IRGs 2,000 times.

To examine reviewer rank, we ranked the reviewer who brought or ended the seat against the section's recently listed standing reviewers for every application in the window, including those due before that reviewer joined. We estimated the change separately in each rank band.

We repeated the analysis with at least three review cycles before and six after the change, and for institutions without a standing seat on another section of the IRG in the year before a gain or after a loss. We also restricted it to gains without anyone from the institution on the section's rosters in another role, such as temporary reviewer, from a year before the window until the seat began, and to losses without anyone there after the seat ended.

We also fitted a linear model to all institutions with a funded investigator in the IRG, pooling gains and losses. For each institution, section, and review cycle, it related the share of applications with a co-PI at the institution to the share for which the institution was recently listed. It included fixed effects for institution by section and section by cycle. We then added effects for institution by cycle or for institution by IRG by cycle. We weighted by applications and clustered standard errors by IRG.

NIH assigns applications from a section's standing reviewers to another section \citep{nih_coi2012, nih_coi}. We therefore repeated each analysis without co-PIs who ever held a standing seat on the section.

\textit{NIH recruitment on comparable study sections.}
We compared institutions recently listed on the study section that reviewed the application with institutions recently listed on the most similar section of the same IRG.

Eligible sections had met in the year before the due date, had rosters from at least three years before it, and had at least ten R01 or R37 awards in those three years. The actual section also needed at least ten. We represented each section by the mean SPECTER2 embedding of these awards' titles and abstracts, centered on the mean of all awards from those years, and chose the section with the highest cosine similarity to the actual one. We used only awards issued before the due date and left out the application's own project.

We scored, ranked, and screened reviewers on both sections as in the main comparison. We compared institutions listed only on the actual section with institutions listed only on the similar section. Nobody from the university could appear on the other section's rosters in the preceding year. We removed an institution if any of its reviewers on either section had a tie to the application. We kept applications for which the third-best-matched reviewer on the similar section fit at least as well as the tenth on the actual section.

We fitted a linear probability model with application fixed effects and separate coefficients for each type of institution in each rank band. Each institution took its rank and fit from the section on which it was listed. We adjusted for fit (linear and squared), quintiles of institution size and of the best-matched reviewer's publication count, the 13 measures of the further adjusted model, and the number of contact PIs at the institution funded through the similar section. The estimate was the coefficient for the actual section minus that for the similar section. For all ranks combined, we weighted each band by its number of institutions listed on only one section. We resampled the 37 IRGs 2,000 times.

\textit{NIH comparison conditional on attendance.}
For this comparison, recently listed reviewers had to serve as standing members at the meeting. We excluded former reviewers' universities if anyone from them attended (Extended Data Table~\ref{tab:duedate}). We selected this sample separately from the 3,007 applications in Fig.~\ref{fig:use}b (\hyperlink{si-earlier-rosters}{Supplementary Results}). At least one co-PI had to have a known outside affiliation that we could link to the rosters.
We excluded applications on which a meeting reviewer shared an NIH grant with a PI. We made an exception only if every such grant linked a reviewer to a co-PI at the reviewer's own institution outside the applicant institution.

Of 3,650 applications with an outside co-PI, 3,483 contributed listed institutions. Of these, 3,010 also contributed off-roster institutions and entered the comparison (258 study sections). Of the 167 applications without listed institutions, 166 had a due date before the first available roster for their study section. Among these, 150 contributed only institutions of reviewers first listed at the meeting and 16 contributed no institutions. The remaining application had fewer than five scored standing reviewers.

\textit{NIH institutions in the attendance comparison.}
For listed and off-roster reviewers, we used the school most often named on the reviewer's roster entries at that institution up to the meeting. We broke ties in a fixed order, giving precedence to the medical school. If the rosters gave no school, we used the reviewer's NIH awards at that university.
We treated a university as one unit if its award records identified fewer than two schools. Otherwise, we grouped reviewers with unknown schools together and treated a co-PI as belonging to a different school only if both schools were known and differed.
We used roster records only through the meeting. A former reviewer could therefore return to the study section later.
All listings of an off-roster reviewer from three years before the due date through the meeting had to give the same institution.
We ranked institutions and counted co-PI affiliations by school, but applied exclusions across the university. We excluded all schools if any current or former reviewer at the university shared a name with a PI elsewhere or had coauthored a paper of any size with that PI in the three years before the meeting. Ties to a co-PI at the reviewer's own university did not count.
Institutions represented only by returning standing reviewers who had appeared on earlier rosters but held no standing seat in the year before the due date entered neither group.

For standing reviewers at the meeting, we excluded all schools of a university if we linked it to the applicant institution through people or if both resolved to the same ROR record. For off-roster reviewers, we used only the link through people.
We grouped institutions into fifths by the number of NIH PIs in the three fiscal years centered on the award year. For fiscal year 2026, we used the last three years.
We also grouped institutions into fifths by the paper count of their highest-ranked reviewer.

\textit{New NIH reviewers as a comparison group.}
As an alternative to former reviewers' institutions, we used the institutions of standing reviewers first listed at the meeting. We required applications to have both recently listed reviewers' institutions and these new reviewers' institutions.

\textit{Detection of reassigned co-PIs using earlier rosters.}
We estimated how often the NIH analysis would detect an excess of recruitment if we reassigned co-PIs on a specified fraction of applications. We drew 253 study sections with replacement from the 3,007-application sample, retaining all applications, institutions, and outcomes in each selected section.
Repeated draws of a section counted as separate clusters.
We used the same 2,000 simulated samples at every reassignment level, including zero.

We set the number of reassignments as a percentage of all applications in each sample (0.25\% to 3\%). We drew applications at random from those with at least one listed institution in the top band that hosted no co-PI.
Selections at lower levels were subsets of those at higher levels.
For each selected application, we randomly chose one such institution and set its outcome to one. If any institution in the comparison already hosted a co-PI on that application, we set one such institution's outcome to zero. All other outcomes and funding decisions stayed fixed.

\textit{Detection criterion.}
We refitted the model in each simulated sample. To obtain a 95\% percentile interval for that sample, we drew 2,000 bootstrap resamples of its study sections.
The observed data already showed an excess in the top band. To measure detection of the excess introduced by reassignment alone, we subtracted the top-band coefficient estimated in the original data from each simulated estimate and both limits of its interval. This shifts the reference value to zero without changing the interval width.
We counted an excess as detected when the centered lower limit exceeded zero. The fraction of simulated samples meeting this criterion estimated the detection probability at each reassignment level and the false-positive rate at zero reassignment.
For estimates per 1,000 applications, we used the simulated sample's mean number of listed top-band institutions per application. We repeated the procedure for the attendance comparison (3,010 applications in 258 study sections).

\textit{Alternative reassignment scenarios.}
To concentrate reassignments, we took study sections in random order and selected all eligible applications in each section before moving to the next, stopping at the specified total.
Separately, we preserved each application's count of institutions hosting a co-PI but redrew their identities using rates based on fit band, institution size, and reviewer paper count, omitting listed status.
We centered these estimates on the model's expected coefficient under this allocation before reassignment (see \hyperlink{si-detection}{Detection of reassigned co-PIs}).

\textit{Calibration of the lower limit.}
We drew two independent sets of 20,000 samples from the centered NIH population without reassigning any co-PIs.
In the first set, we chose the bootstrap percentile that placed the lower confidence limit above zero in 2.5\% of samples.
We checked that percentile in the second set and applied it to the original 2,000 simulated samples at each reassignment level.
This sensitivity analysis left the reported confidence intervals for the observed data unchanged.

\textit{BBSRC.}
We used Gateway to Research to identify co-investigators and awards at institutions other than the lead institution.
We compared institutions represented at the meeting by previously listed members with those represented only by new members. A listed member also attended at least one of the committee's three most recent meetings before the deadline. These were the second to fourth previous rounds.
New members had no recorded attendance at that committee from the first round of 2017 through the deadline and appeared on no archived core list on or before the deadline.
We excluded an institution if a member qualifying it for either group was named on the application or had published with an applicant from another institution in the three years before the deadline.

We included funded applications with both types of institution.
We ranked reviewers among scored meeting members and included indicators for fit bands, listed institutions within bands, and categories of institution size and paper count of the highest-ranked member.
We measured size by the number of PIs on awards led by the institution in our sample in the three years around the round. Institutions leading no awards formed a separate category.

\textit{Former members at BBSRC.}
We also compared listed institutions with former members' institutions, using the same model and resampling meetings.
Off-roster members were absent from the meeting and the four before it, last attended the fifth to tenth preceding meeting, and appeared on no core list from a year before the deadline through the meeting.
Earlier attendance lists had to give a single institution for each off-roster member. Off-roster institutions hosted at least one such member and no member of the current meeting.
Institutions represented at the meeting whose members had attended none of the three meetings before the deadline formed a separate group.
We required an off-roster institution and at least one institution represented at the meeting.
This analysis began with the third round of 2018 because attendance records began in 2017.

\textit{SNSF.}
At SNSF, we compared the same institute within the same division during and after its representation on the Research Council. For each funded application, we considered all institutes represented in the division at any time from 2013 to 2024 except the institute holding the grant.
We identified co-applicants from named roles in SNSF records. A second outcome included project partners.
We excluded people who served as members of the three divisions during 2013--2024.

We excluded rounds before an institute's first member took office (81,091 application--institute pairs) and pairs with ambiguous dates of service or an election announced after the call deadline (7,866 pairs).
We fitted a linear probability model with fixed effects for applications and for institutes within divisions. Of 166 institute--division pairs, 82 contributed observations both during and after representation.

Figure~\ref{fig:use}c reports the adjusted difference per 1,000 application--institute pairs. To obtain the excess per 1,000 applications, we multiplied that rate by the mean number of listed institutes per application.

\hypertarget{si-copi-design}{}\textit{Choosing a co-PI to exclude a particular reviewer at NIH.}
For Fig.~\ref{fig:use}d, we held the application and the pool of potential recruits fixed and varied how the team chose its outside co-PI. We used earlier rosters to identify targets and the subsequent meeting roster to assess the consequences.

\textit{Eligible applications.}
Of 4,456 applications with outside co-PIs, 3,815 had exactly one. We could estimate a due date for 3,812 and link the outside co-PI to OpenAlex for 3,682. We required the outside co-PI to have published 5--300 articles or preprints in the preceding five years (3,541 applications) and the study section to have a standing roster in the preceding year (3,304). We retained 3,274 applications that met the panel requirements in all 40 evaluations (20 random splits of the papers, each used in both directions).

For each evaluation we required at least five standing reviewers scored on the selection papers on the earlier rosters and at least five standing reviewers scored on both sets of papers at the meeting.

We checked that a panel could form regardless of whom the team recruited. For this check, we excluded all reviewers at the applicant's institution regardless of school. We also excluded reviewers with fixed ties to any PI and those with institutional or collaborative ties to the outside co-PI. On each roster, at least three eligible reviewers had to remain after we removed the institution with the most eligible reviewers.

\textit{Identifying potential substitutes.}
We sought scientists who had received a new or renewed NIH research grant as contact PI in the preceding five years, through any study section. Eligible activity codes were R01, R37, RF1, R35, RM1, RL1, R21, R33, R61, R03, R15, R16, R34, R56, R18, RC1, RC2, and RC4.

We used the most recent contact PI record of any type in that window to identify an outside institution in our institution list. For ties on the same day we preferred a listed institution, then used alphabetical order. Records without an approval date qualified only if the fiscal year had ended before the deadline.

We excluded team members and reviewers listed on the study section during the preceding year. We imposed the same publication limits as for the co-PI, counting each work once and retaining works with at most 50 authors.

\textit{Matching scientists by research topic.}
We compared each candidate with the actual co-PI. We removed papers the two scientists had written together and required at least three remaining papers per scientist. For each paper by the co-PI, we averaged its cosine similarities to the three closest papers by the candidate, using SPECTER2 representations of titles and abstracts. We then averaged over the co-PI's papers. To avoid favoring prolific candidates, when the candidate had more papers we calculated the exact expected score over random subsets of the same size as the co-PI's publication record.

We retained up to ten of the closest matches at or above the 75th percentile of similarity between scientists funded through the same study section. We calibrated the threshold on 172,685 pairs by publication count for the co-PI (5--9, 10--19, 20--49, or 50--300) and deadline year (2013--2016, 2017--2019, 2020--2022, or 2023--2025).

We included the actual co-PI in every pool regardless of the grant, institutional record, and roster requirements for substitutes. In 2,939 applications we found ten alternatives. In 156 we found none, so the strategies coincided.

\textit{Choosing a recruit for a given target.}
The records do not identify which reviewers applicants expected to be unfavorable. We therefore took each eligible reviewer on the earlier roster in turn as the target, giving each equal weight within an evaluation. For the comparison itself, we determined reviewer eligibility with the outside co-PI removed from the team. In both the eligibility check and the comparison, we omitted papers coauthored with the remaining team. Coauthorship with the outside co-PI alone did not remove a paper.

Random recruitment gave each person in the pool equal weight. Targeted recruitment gave equal weight to those whose affiliation would disqualify the target. If none could, both strategies used the full pool. Only the chosen recruit's institutional ties triggered new exclusions.

\textit{Evaluating the choice at the meeting.}
We distinguished disqualification from displacement. Disqualification required the target to attend the meeting and become ineligible because of the recruit's affiliation. Displacement also required the target to sit on the initial three-person panel. Targets who did not attend remained in the analysis and counted toward neither outcome.

For each choice we filled vacancies in order of fit and measured the change in panel fit on the papers held out for evaluation. We averaged over targets within each evaluation and then over evaluations within each application. We divided the difference in total loss between targeted and random recruitment by the total initial fit advantage.

We repeated the comparison by the target's rank on the earlier roster. Both strategies used the same evaluations and initial fit advantage within each band. All 130,960 evaluations included at least one eligible target in each of the first two bands (ranks 1--3 and 4--10). Both bands therefore shared the overall random benchmark and denominator. For ranks 11 and below, we averaged within applications over evaluations containing a target in that band (123,186 evaluations across 3,146 applications).

We used the same 2,000 bootstrap samples of the 285 study sections for all strategies and rank bands. Each draw included all applications in the sampled sections. We calculated each paired difference within the draw, using only contributing applications for each band.

\textit{Separating opportunity from cost.}
In a follow-up analysis, we restricted both strategies to targets whom at least one recruit could disqualify on the earlier roster, regardless of subsequent attendance. We retained each target's original weight and used the same bootstrap samples. Random recruitment still drew from the full pool. Because the strategies coincided for targets outside the team's reach, the overall difference equals the difference for targets within reach multiplied by their share of the total initial fit advantage.

\textit{Choosing a recruit to maximize predicted loss.}
In a separate comparison, we let the team choose a recruit without first specifying a reviewer. We selected the candidate whose affiliation was predicted to cause the greatest loss of panel fit on the earlier roster. We gave equal weight to candidates tied for the largest predicted loss. When no candidate could disqualify a top-three reviewer, we used random recruitment. In a sensitivity analysis, we instead targeted the highest-ranked reviewer within reach in these cases, reverting to random recruitment if none was within reach. See \hyperlink{si-max-cost}{Supplementary Results}.

For the rule with random recruitment as the fallback, we separately varied the number of alternatives, restricted qualifying grants to R01 and R37, and excluded the actual co-PI. When excluding the co-PI left no candidates, we assigned zero to the paired difference.

\subsection*{Supplementary Results}

\subsubsection*{Reviewer fit and validation}

\textit{Investigators' own applications.}
At NIH, investigators ranked first on their own applications in 84.3\% of 2,960 reviewer--application pairs, compared with 7.1\% by chance (Extended Data Fig.~\ref{fig:validation} and \hyperref[sm:3]{Supplementary Methods S3}). We used papers from the five years before the award and compared each investigator with the other standing reviewers at the first meeting the investigator attended as a standing member after the award began.
At SNSF, the responsible applicant served on the Research Council and had a fit score for 134 applications. These applicants ranked first in 95.5\% of cases, compared with 4.1\% by chance. Both comparisons included the applicants' own papers.

\textit{Assignment to NIH study sections.}
After excluding reviewers with ties to the applicants, we ranked NIH study sections by fit.
Within the same integrated review group (median, 4 sections), the assigned section ranked first for 69.2\% of 1,988 applications, compared with 27.0\% by chance.
When we included all qualifying sections in the same review cycle (median, 174 sections), the assigned section ranked first for 35.1\% of 3,700 applications, compared with 0.7\% by chance.

\textit{Fit based on NIH subject terms.}
NIH subject terms and SPECTER2 identified the assigned study section at similar rates. On the 1,949 applications scored by both methods, the assigned section ranked first within its integrated review group in 67.2\% of cases with NIH's Research, Condition, and Disease Categorization (RCDC) terms and 69.5\% with SPECTER2. For individual reviewers, the median within-application correlation between the two rankings was 0.43.

To measure fit with RCDC, we compared each application's RCDC terms in RePORTER with those of each reviewer's competing NIH awards as contact PI in the five years before the meeting. We omitted awards that shared a PI with the application. We weighted terms by their inverse document frequency across awards and used the highest cosine similarity between the application and any of the reviewer's eligible awards. Only 57.2\% of reviewer--application pairs had an eligible award. We therefore used SPECTER2 in the main analysis.

We next restricted the comparison to reviewer--application pairs scored by both methods. For RCDC, we calculated expected counts within groups of reviewers with similar numbers of eligible awards (one, two, three, or four or more). The ratio of observed to expected first-place counts for prior coauthors was 1.82 with RCDC (95\% CI 1.75 to 1.89) and 1.66 with SPECTER2. For reviewers whose only visible tie was institutional, the corresponding ratios were 1.09 (1.01 to 1.16) and 1.03.

\hypertarget{si-cycle}{}\textit{Sensitivity to the inferred NIH review cycle.}
Award dates and application numbers indicated the same cycle for 32,390 of 48,852 applications (66.3\%, \hyperref[sm:1]{Supplementary Methods S1}). Relative to application numbers, award dates indicated an earlier cycle for 7,138 and a later one for 9,324. Of the disagreements, 86.2\% spanned one cycle.
Restricting each analysis to applications with matching cycles changed the NIH estimates in Figs.~\ref{fig:oppprice}a,c and \ref{fig:resilience}c and in Supplementary Fig.~\ref{fig:commonNIH} by at most 0.15 percentage points before rounding. With earlier rosters alone, targeted exclusions cost panels 12.6\% of their fit advantage (95\% CI 11.8 to 13.4, 3,292 applications), compared with 12.5\% in Supplementary Fig.~\ref{fig:commonNIH}. We applied the same restriction to the \hyperlink{si-cycle-use}{NIH recruitment comparison}.

\subsubsection*{Cost to the panel}

\textit{Visible ties at NIH.}
Of 48,852 funded applications, 23.4\% had at least one standing reviewer with a visible tie. The categories overlapped. The shares were 15.4\% for a shared institution, 11.4\% for a coauthored paper, and 0.7\% for a shared NIH grant.
The share with any visible tie ranged from 21.6\% to 25.3\% across meeting years. We included only winter meetings in 2026 because awards from the next regular cycle were scheduled for fiscal year 2027, beyond the study period.

\textit{Ties to the top-ranked standing reviewer.}
Before exclusions, the best-matched standing reviewer had a visible tie on 2,347 of 48,796 ranked applications (4.8\%, compared with 2.7\% expected after accounting for publication counts). On 1,852 of these applications, the reviewer was a recent collaborator. The reviewer had coauthored a paper with a PI on 1,828 of them and jointly led an NIH grant with a PI on the rest. On the remaining 495 applications, the only visible tie was institutional.

\textit{Availability of substitutes.}
We focused on standing reviewers because most appeared on rosters before the due date. Applications also had a median of 12 temporary reviewers with a fit score and no fixed tie. When the best-matched standing reviewer had a visible tie, an eligible temporary reviewer matched or exceeded that reviewer's fit on 580 of the 2,347 applications (24.7\%). On 1,760 applications, the best eligible temporary reviewer scored lower. On the remaining 7, no eligible temporary reviewer had a score. When the best-matched standing reviewer had no visible tie, an eligible temporary reviewer matched or exceeded that reviewer's fit on 36.7\% of applications.

We excluded temporary reviewers who were PIs on the application, shared a grant with a PI, had coauthored a paper of at most 20 authors with a PI, or matched an applicant institution under either institutional definition. Here the temporary reviewer could work at the same institution as the standing reviewer. In \textit{Sources of resilience}, we required the substitute to work at a different institution.

\textit{Reviewers with similar publication counts.}
Reviewers with more papers have more opportunities to match a proposal. We therefore compared reviewers on the same application within fifths of publication count (\hyperref[sm:4]{Supplementary Methods S4}).
Among 6,642 reviewer--application pairs involving recent collaborators (5,645 applications), collaborators ranked first 1,852 times, compared with 858.2 expected. Among 5,885 pairs linked only by institution (5,697 applications), reviewers ranked first 495 times, compared with 468.8 expected (Extended Data Fig.~\ref{fig:reach}).

Accounting for publication counts reduced the observed-to-expected ratio from 3.92 to 2.16 for collaborators and from 1.17 to 1.06 for institutional ties alone (Supplementary Table~\ref{tab:enrich}).

\textit{Coauthors' ranks across applications.}
For coauthors, we examined ranks across the full roster, counting shared papers with at most 20 authors. On a scale from 0 (best fit) to 100 (worst fit), coauthors ranked at 23.9 on average, compared with 41.4 expected among reviewers with similar publication counts. This placed coauthors 17.6 points closer to the top than expected, compared with 1.7 points for reviewers linked only by institution (95\% CI 1.0 to 2.4).

To account for reviewers who ranked highly on many proposals, we compared each reviewer's rank on a coauthor's application with their mean rank on other applications at the same meeting. For these other applications, we required no shared institution even under the wider definition, no coauthored paper of any size in the preceding three years, and no shared grant active in those years.
We could make this comparison for 6,502 of 6,547 coauthor--application pairs (3,403 reviewers). On applications without ties, these reviewers ranked at 39.3 on average, 15.4 points farther from the top than on their coauthors' applications (95\% CI 14.7 to 16.2). We averaged differences across pairs and resampled reviewers for the interval.

\textit{Rank cutoffs and study sections.}
Coauthors appeared 1.77 times as often as expected among the top three reviewers and 1.19 times as often among the top ten. For institutional ties alone, the ratio ranged from 1.03 to 1.09 across cutoffs from two to ten. Including coauthors among reviewers who shared a PI's institution raised the ratio at first place to 1.27 (95\% CI 1.20 to 1.33).
Of 121 study sections with at least 20 coauthor--application pairs, 119 placed coauthors in the top three more often than expected. In 103, the 95\% confidence interval lay entirely above one.

\textit{Number of authors on a shared paper.}
When we counted only papers with at most 5 authors, 2.2\% of applications had a coauthor among the standing reviewers. Including papers of any size raised this share to 15.5\%. Across the same limits, coauthors' mean rank ranged from 22.6 to 25.4 and their observed-to-expected ratio at first place from 2.05 to 2.24.

Coauthors ranked lower when their only shared papers had more than 100 authors. Across these 2,059 pairs, the mean rank was 32.6, compared with 22.3 to 25.9 across author-count bands up to 100 (Supplementary Table~\ref{tab:bands}). These coauthors still ranked 10.4 points closer to the top than expected (95\% CI 9.3 to 11.5), compared with 16.2 to 18.8 points in the other bands. They ranked first 1.49 times as often as expected.

\textit{Panel size.}
At NIH, larger panels lost a greater share of their fit advantage, mainly because they started with a smaller advantage. We held the selection procedure fixed. Excluding recent collaborators cost panels of one and five reviewers 14.5\% and 21.7\% of their fit advantage, respectively. The corresponding losses were 3.2\% and 8.0\% for ordinary institutional exclusions and 15.6\% and 26.3\% for targeted institutional exclusions.

\hypertarget{si-assignment}{}\textit{Alternative assignments.}
The three reviewers assigned to a proposal may differ from the three best matches. If three reviewers are drawn at random from the top five, their expected mean fit equals the mean fit of all five.

To allow for assignment error, we added normal noise to each reviewer's fit score on the selection papers and chose the three highest scores. The standard deviation of the noise equaled that of fit scores on the roster. We used the same draw for each reviewer--application pair before and after exclusion. We added no noise to the scores on the papers used for evaluation. Applicants still targeted the institution whose exclusion would most reduce the mean fit of the three best matches.

Under this assignment rule, the three reviewers who originally ranked highest occupied 58.3\% of panel seats. Targeted institutional exclusions cost 26.5\% of the fit advantage (95\% CI 25.5 to 27.6), compared with 5.6\% for random exclusions. The absolute loss fell slightly, from 0.16 to 0.14 roster SD. The share lost rose because the initial advantage fell more sharply, from 0.75 to 0.52 roster SD.
Excluding collaborators cost 22.6\% of the fit advantage (95\% CI 21.2 to 23.9), compared with 4.5\% at random. Ordinary institutional exclusions cost 5.9\% (5.2 to 6.7), compared with 4.2\% at random.

\textit{Loss from excluding the best-matched reviewer's institution.}
We next measured the absolute loss in fit at NIH. We excluded the best-matched reviewer and all other standing reviewers at that institution. If we could not link the institution to award records, we excluded only the best match. We divided the fall in mean panel fit by the standard deviation of fit among scored standing reviewers on that application's roster (one roster SD).
When only the best match leaves a panel of three, the fourth-ranked reviewer takes that seat. Mean fit therefore falls by one third of the gap between the first and fourth reviewers. When we measured the change in fit of the best match alone, the median loss was 0.37 roster SD (interquartile range 0.16 to 0.70).

\textit{Selecting and evaluating reviewers with different measures.}
To separate selection from evaluation, we retained 43,718 applications with at least five reviewers scored by both SPECTER2 and RCDC. Among standing reviewers with both scores and no fixed tie, we used one measure to select panels before and after exclusion. We evaluated both panels in roster SDs of the other measure.

When SPECTER2 selected the reviewers and RCDC measured fit, the median loss was 0.28 RCDC roster SD (interquartile range $-0.09$ to 0.63). Fit fell on 69.4\% of applications. Reversing the measures gave a median loss of 0.25 SPECTER2 roster SD (interquartile range $-0.07$ to 0.55), with fit falling on 70.0\% of applications.
On the same applications and reviewers, using one measure for both steps gave median losses of 0.43 roster SD with SPECTER2 and 0.59 with RCDC. In the larger sample of 45,543 applications, RCDC alone gave a median loss of 0.58 RCDC roster SD (interquartile range 0.42 to 0.71).

\textit{Recruitment constraints at NIH.}
For the 23,696 applications with a potential recruit at the best match's institution, excluding that institution cost a median of 0.32 roster SD.

We returned to the targeting rule in Fig.~\ref{fig:oppprice}a. Among institutions with a potential recruit, we chose the one whose exclusion was predicted to cost the panel the most expertise. To ensure that recruitment would create a new tie, we excluded institutions that already hosted a team member. The loss was 20.4\% of the fit advantage (95\% CI 19.6 to 21.2, 45,381 applications), unchanged from the main estimate of 20.4\%. A random choice cost 5.5\%.
Allowing applicants to target any outside institution, regardless of whether it had a potential recruit, raised the loss to 30.3\% (95\% CI 29.5 to 31.2, 48,726 applications). Under this unrestricted rule, the institution with the greatest predicted loss was the best match's institution 99.8\% of the time.

\textit{Percentile ranks.}
We also expressed panel fit as the mean percentile rank of the three reviewers on the held-out papers \citep{boudreau2016looking} (\hyperref[sm:4]{Supplementary Methods S4}). On this scale, higher percentiles indicate better fit.
At NIH, targeted institutional exclusion lowered mean panel fit from the 72nd to the 68th percentile, a drop of 4.4 percentile points compared with 1.2 for a random choice among institutions with a potential recruit. At BBSRC, mean fit fell from the 78th to the 73rd percentile, a drop of 5.4 points compared with 1.0 at random.

\hypertarget{si-distribution}{}\textit{Distribution of potential recruits across institutions.}
At NIH, we held the number of outside institutions with a potential recruit fixed and varied which institutions had one (\hyperref[sm:4]{Supplementary Methods S4}). With candidates distributed at random, the costliest exclusion erased 19.2\% of the fit advantage (95\% CI 18.4 to 20.0), compared with 20.4\% under the observed distribution.

At SNSF, we restricted the comparison to the 4,569 applications with a potential recruit in the same discipline. In this sample, targeted exclusion cost 20.1\% of the fit advantage when applicants could recruit across the broad field and 15.0\% (95\% CI 13.4 to 16.3) when they could recruit only within their discipline.
Choosing at random among institutes with a same-discipline candidate cost 9.3\%. To separate the number of institutes from their identities, we drew the same number at random from all eligible institutes. Choosing the costliest institute in each set erased 4.0\%.

\subsubsection*{Opportunity for gaming}

\hypertarget{si-candidates}{}\textit{Coverage of outside co-PIs and their institutions at NIH.}
We found a potential recruit at the best-matched reviewer's institution for 48.6\% of ranked NIH applications. When we could not link that institution to NIH award records (12.4\% of ranked applications), we counted no potential recruit.

To assess the reach of this search, we applied the award criterion to actual outside co-PIs and their institutions. We counted each co-PI once per application and treated each university as one institution. In 10.5\% of 5,186 appearances, the co-PI had served as contact PI on an award reviewed by the same study section and issued in the five years before the due date. In 54.4\%, someone at the co-PI's institution met that criterion. This check covered only co-PIs, although other roles can also trigger recusal.

\hypertarget{si-prior-coauthors}{}\textit{Recruitment through prior coauthors.}
We could trace 4,857 outside co-PI appearances in the coauthorship network, covering 4,067 distinct outside co-PIs on 4,175 applications. In 70.0\% of the traced appearances, the co-PI had published with another team member. Including connections through a shared coauthor raised this share to 86.5\%.

We applied these two restrictions to the search for potential recruits (Extended Data Fig.~\ref{fig:edopportunity}a). On 16.6\% of ranked NIH applications, the best-matched reviewer's institution had a potential recruit within two coauthorship links of the team, compared with 13.5\% for a randomly chosen standing reviewer without a fixed tie (paired difference, 3.0 percentage points, 95\% CI 2.5 to 3.6). Restricting the search to prior coauthors reduced these shares to 1.6\% and 1.1\%, respectively (paired difference, 0.5 percentage points, 95\% CI 0.3 to 0.6).

\textit{Opportunity by reviewer rank.}
At each funder, the share of applications with a potential recruit varied little across the three best matches without fixed ties. For reviewers ranked first, second, and third, respectively, the shares were 48.6\%, 48.1\%, and 47.5\% at NIH, 72.0\%, 69.2\%, and 72.7\% at MRC, and 82.2\%, 82.0\%, and 80.8\% at BBSRC. At SNSF, the corresponding shares for institutes were 66.5\%, 67.5\%, and 66.8\%.
For the two MRC boards with complete records (173 applications), the shares were 74.6\% for the best-matched reviewer and 73.7\% for a random reviewer.

\hypertarget{si-snsf-discipline}{}\textit{Recruitment within a discipline at SNSF.}
At SNSF, restricting recruitment by discipline made differences by reviewer rank more pronounced. For 35.9\% of 7,173 applications, the best-matched member's institute had a potential recruit in the proposal's discipline group, compared with 16.6\% for a random member. Requiring the same main discipline reduced these shares to 22.7\% and 6.6\%, respectively. Under this restriction, the share fell to 14.8\% at ranks 2--3, 7.2\% at ranks 4--10, and 3.7\% thereafter.

\hypertarget{si-five-years}{}\textit{Coauthorship window.}
MRC and SNSF guidance refers to close collaboration over the preceding five years \citep{mrc_peer2021,snsf_coi}. Extending the coauthorship window from three to five years identified more applications with a collaborator to exclude but had little effect on the estimated cost of targeted institutional exclusions.

At MRC, the number of applications with a collaborator to exclude rose from 99 to 122. Excluding collaborators cost 14.1\% of the fit advantage with the three-year window and 14.9\% with the five-year window. The share of applications with a potential recruit at the best-matched reviewer's institution fell from 72.0\% to 70.9\%, and the loss from targeted institutional exclusions fell from 19.4\% to 19.0\%.

At SNSF, the number of applications with a collaborator to exclude rose from 609 to 805, and the loss from excluding collaborators fell from 17.4\% to 17.0\%. The share with a potential recruit at the best-matched member's institute remained at 66.5\%, and the loss from targeted institutional exclusions changed from 19.0\% to 19.1\%.

\subsubsection*{Recruitment in funded applications}

\textit{NIH recruitment from recently listed reviewers' institutions.}
We compared institutions of standing reviewers listed in the year before the due date with former reviewers' institutions absent from those rosters (listed and off-roster institutions, \hyperref[sm:7]{Supplementary Methods S7}). Each institution counted once per application. We assigned it to the top band if its best-matched reviewer ranked among the first three.

Of 3,752 funded applications with an outside co-PI and a linked applicant institution, 3,580 had an earlier roster. Among listed institutions, the share hosting a co-PI declined with reviewer rank. The rate per 1,000 institutions was 13.6 in the top band (115 of 8,467), 9.9 at ranks 4--10 (203 of 20,522), and 8.1 at rank 11 or lower (225 of 27,630). The 115 top-band cases came from 115 distinct applications (3.2\%).

Of the 3,580 applications, 573 had listed institutions but no off-roster institutions for comparison. In this group, 23 of 1,322 listed institutions in the top band hosted a co-PI (17.4 per 1,000).

The remaining 3,007 applications had both types of institution and formed the sample for Fig.~\ref{fig:use}b. In the top band, 92 of 7,145 listed institutions hosted a co-PI, compared with 9 of 1,310 off-roster institutions (12.9 versus 6.9 per 1,000).

Both models used the same 3,007 applications and 64,808 application--institution pairs across 253 study sections. The three plotted rank bands covered 58,334 pairs. We retained the 6,474 pairs without a scored reviewer in a separate category. On 63 applications, a co-PI was at a listed institution without a scored reviewer. In two other applications, a co-PI shared a unit with a top-band listed reviewer, but another reviewer's tie excluded the university from the comparison.

\textit{From institutions to applications at NIH.}
After accounting for differences between applications, institution size, and the publication count of each institution's best-matched reviewer, the estimated excess was 4.5 per 1,000 top-band institutions (95\% CI $-0.5$ to 9.3). Each application contributed an average of 2.38 listed institutions in this band. Multiplying the estimated excess by this average before rounding gave 10.8 additional institutions hosting a co-PI per 1,000 applications (95\% CI $-1.2$ to 22.1).

The 92 observed cases among 3,007 applications correspond to 30.6 per 1,000 applications. The one-sided 95\% upper confidence bound on the excess was 20.1 per 1,000 applications, about two thirds of the observed rate (Supplementary Table~\ref{tab:copi}).

\textit{NIH sample for the comparison across funders.}
Including applications without an outside co-PI expanded the sample to 29,570 applications in 267 study sections (Fig.~\ref{fig:use}c). This increased both denominators without adding any top-band recruitment events. The rates were 1.26 per 1,000 listed institutions (92 of 73,160) and 0.71 per 1,000 off-roster institutions (9 of 12,703). The adjusted excess was 0.45 per 1,000 institutions (95\% CI $-0.09$ to 0.92).

\textit{Prior ties at NIH.}
Applicants may recruit from institutions where they already have collaborators. In the top band, the contact PI had a prior coauthorship tie to 119.8 per 1,000 off-roster institutions (\hyperref[sm:7]{Supplementary Methods S7}). The estimated excess of such ties at listed institutions was 19.6 per 1,000 (95\% CI $-1.0$ to 38.5). Adding this indicator to the main model reduced the estimated excess of institutions hosting a co-PI to 3.8 per 1,000 institutions (95\% CI $-1.1$ to 8.3).

Institutions that had hosted an outside co-PI on an earlier project with the contact PI were more likely to host a co-PI on the current application. The difference was 303 per 1,000 institutions (95\% CI 216 to 402, 100 institutions on 94 applications).

\textit{Reviewer rank at NIH.}
Widening the top band to ranks 1--5 reduced the estimated excess to 2.6 per 1,000 institutions (95\% CI $-1.7$ to 6.9). Including ranks 1--10 reduced it to 1.4 ($-1.5$ to 4.2). Subtracting the excess at ranks 11+ from that at ranks 1--3 gave a difference of 1.7 per 1,000 institutions (95\% CI $-4.0$ to 6.8).

\textit{Uncertainty in NIH co-PI affiliations.}
Using only award records and high-confidence assignments identified institutions for 87.3\% of co-PI appearances. The ratios of observed to expected counts at rank one changed little, and the estimated opportunity for recruitment remained at 48.6\% (Supplementary Table~\ref{tab:copi}).
Across the 2,829 applications eligible for this analysis, the estimated excess was 10.7 institutions hosting a co-PI per 1,000 applications (95\% CI $-2.6$ to 22.7, one-sided 95\% upper bound 20.8).

On the 2,794 applications eligible under both rules, the excess per 1,000 applications was 10.9 with the stricter rule and 10.7 when we also included medium-confidence assignments, as in the main analysis.

\hypertarget{si-earlier-rosters}{}\textit{Subsequent service on the NIH study section.}
We first kept the groups defined by earlier rosters and examined who subsequently served. Across 34,160 applications from January 2017 onward, reviewers listed as standing members in the year before the due date served in that role at the meeting in 64.7\% of 728,057 reviewer--application pairs. The share was 73.6\% when the reviewer first held a seat less than 3.5 years before the due date and 26.3\% otherwise.

Among the 3,007 applications in 253 study sections, the adjusted excess per 1,000 top-band institutions was greater when the best-matched listed reviewer did not serve as a standing member than when that reviewer did (8.9 versus 2.2, difference 6.7, 95\% CI 0.7 to 12.8). The excess did not clearly differ by time since the reviewer's first seat (Supplementary Table~\ref{tab:served}).

Where the best-matched listed reviewer did not serve as a standing member, no listed reviewer at that institution was a PI on the application. NIH generally requires reviewers with an institutional conflict to recuse themselves from that application but allows them to review others at the same meeting \citep{nih_coi2012}. Uncertainty about who would serve does not by itself explain why the excess was larger when the reviewer did not serve as a standing member.

\textit{NIH comparison conditional on attendance.}
We next changed which institutions qualified for each group. We required recently listed reviewers to serve as standing members at the meeting and excluded former reviewers' universities if anyone from them attended. In this separately selected sample of 3,010 applications, the adjusted excess was 0.6 per 1,000 top-band institutions (95\% CI $-4.6$ to 5.6, Extended Data Table~\ref{tab:duedate}). Matching the applicant institution only through people in both groups gave the same estimate and interval (50,647 application--institution pairs).

On the application scale, the adjusted excess was 1.3 additional institutions hosting a co-PI per 1,000 applications (95\% CI $-9.8$ to 11.7, one-sided 95\% upper bound 10.2). With high-confidence affiliations only, the estimate was 2.4 ($-8.3$ to 12.2).

\textit{Comparing the two estimates on the same applications.}
Among the 2,898 applications eligible for both analyses, the adjusted excess per 1,000 applications was 9.6 using earlier rosters and 0.4 when we required attendance (paired difference 9.2, 95\% CI $-3.1$ to 21.1).
Of the 9.6 additional institutions per 1,000 applications, 6.7 (95\% CI 1.1 to 12.2) came from institutions whose best-matched listed reviewer did not serve as a standing member and 2.9 ($-5.5$ to 10.9) from those whose reviewer did. The contribution from reviewers who served exceeded the estimate from the separately defined attendance comparison by 2.5 per 1,000 applications (95\% CI $-6.8$ to 12.3).

\textit{Alternative comparisons conditional on attendance.}
The estimated excess per 1,000 institutions was $-0.7$ for ranks 1--5 (95\% CI $-5.0$ to 3.0) and $-0.2$ for ranks 1--10 ($-3.2$ to 2.4). Subtracting the excess at ranks 11+ from that at ranks 1--3 gave a difference of $-1.2$ per 1,000 institutions (95\% CI $-6.9$ to 4.3).

We also compared listed institutions with those of standing reviewers first listed at the meeting. These new reviewers could be recused but had not appeared on earlier rosters. Among 843 applications with both types of institution across 230 study sections, the top-band excess was 6.9 per 1,000 institutions (95\% CI $-10.3$ to 21.6). Only 3 of the 256 comparison institutions in the top band hosted a co-PI.

\hypertarget{si-cycle-use}{}\textit{NIH recruitment when two estimates of the review cycle agreed.}
We required \hyperlink{si-cycle}{matching cycles} and then also required application numbers to fall within a cluster of consecutive numbers. Among applications with an outside co-PI, the adjusted excess per 1,000 top-band institutions was 4.5 under the first restriction (95\% CI $-2.2$ to 10.4, 1,960 applications) and 0.0 under both ($-8.5$ to 7.5, 1,435 applications).
Including applications without an outside co-PI gave estimates of 0.46 ($-0.20$ to 1.06, 19,412 applications) and 0.00 ($-0.81$ to 0.69, 15,839 applications), respectively.

In the comparison based on earlier rosters, the estimated excess was greater when the best-matched recently listed reviewer did not serve as a standing member at the meeting than when that reviewer did. The difference was 6.7 per 1,000 institutions in the full comparison (Supplementary Table~\ref{tab:served}), 10.7 with matching cycles (95\% CI 3.4 to 18.2), and 7.3 under the stricter rule ($-0.6$ to 15.4).

\textit{Cycle restrictions in the attendance comparison.}
We repeated the comparison requiring recently listed reviewers to serve as standing members at the meeting. Among applications with an outside co-PI, the adjusted excess per 1,000 top-band institutions was 1.9 with matching cycles (95\% CI $-4.5$ to 6.9, 1,975 applications) and 3.5 under the stricter rule ($-2.3$ to 8.8, 1,453 applications). Including applications without an outside co-PI gave estimates of 0.19 ($-0.37$ to 0.71, 19,737 applications) and 0.34 ($-0.15$ to 0.87, 16,109 applications), respectively.

\hypertarget{si-seatchange}{}\textit{Recruitment before and after changes in NIH representation.}
Applicants recruited more often from institutions about to gain a standing seat than from matched institutions. Across 4,169 gains, the excess was 0.33 per 1,000 applications before the gain (95\% CI 0.16 to 0.53) and 0.18 afterward (0.03 to 0.35). The paired change was $-0.16$ ($-0.33$ to 0.03, Supplementary Table~\ref{tab:seat}).

In 3,386 gains, someone from the institution had already appeared on the roster in another role. Without these gains, the gap before entry was 0.30 ($-0.09$ to 0.72).

When the new reviewer ranked among the top three, the change was 0.53 per 1,000 applications (95\% CI $-0.14$ to 1.15), based on 23 cases before and 40 after entry. The contrast with lower ranks was 0.70 ($-0.05$ to 1.45).

After a gain, recruitment fell relative to matched institutions when we required longer observation windows or excluded institutions with seats elsewhere in the IRG. Reassignment of standing reviewers' own applications could contribute to these declines. Excluding co-PIs who had held a seat on the section attenuated both estimates (Supplementary Table~\ref{tab:seat}).

After a seat was lost, recruitment changed by 0.36 per 1,000 applications ($-0.14$ to 0.93) relative to institutions that remained listed.

\textit{Recruitment on comparable NIH study sections.}
Across 2,193 applications with an outside co-PI, we compared institutions represented only on the assigned section with those represented only on the most similar section. For the top three ranks, the adjusted difference (assigned minus similar section) was 0.19 per 1,000 institutions (95\% CI $-4.30$ to 5.07, Supplementary Table~\ref{tab:similar}). Across all ranks it was $-0.09$ ($-1.50$ to 1.40). With three comparison sections, the corresponding all-rank estimate was $-1.28$ ($-2.32$ to $-0.18$) and fell in magnitude to $-0.87$ ($-1.90$ to 0.23) when we omitted standing reviewers' awards from the field measures.

\textit{Reviewer eligibility at NIH.}
Among 4,456 applications with an outside co-PI, the share with at least one newly ineligible reviewer ranged from 13.9\% when we required evidence of a shared school to 24.0\% when we counted the entire university (Supplementary Table~\ref{tab:newlyineligible}).

\hypertarget{si-bbsrc}{}\textit{BBSRC comparisons.}
We compared returning and new members at the same meeting, counting institutions that supplied a co-investigator or held a joint award. Across 904 funded applications at 52 meetings, 22 of 1,511 returning members' institutions in the top band participated in the application (14.6 per 1,000), compared with 7 of 596 new members' institutions (11.7 per 1,000). Including researcher co-investigators and project partners gave an estimated excess of 4.5 per 1,000 institutions (95\% CI $-7.2$ to 16.7).

For most of the 596 new members' institutions, the best-matched member already appeared in BBSRC's pool of experts before the deadline. Recruitment aimed at excluding these members would raise the rate in the comparison group and narrow the observed difference.

We then used former members' institutions as the comparison group, as at NIH. Across 701 funded applications at 42 meetings, 15 of 1,155 returning members' institutions in the top band participated (13.0 per 1,000), compared with none of 385 former members' institutions. The adjusted excess was 13.3 per 1,000 institutions (95\% CI 5.2 to 22.7). With no events among former members' institutions, their observed rate remained zero in every bootstrap sample.

\hypertarget{si-mrc-use}{}\textit{MRC comparison with former members.}
MRC boards publish membership lists but no attendance lists \citep{mrc_boards}. We treated members in office on the meeting date as attendees and compared their institutions with former members' institutions as at BBSRC (\hyperref[sm:7]{Supplementary Methods S7}).
Across 176 applications at 16 meetings, the estimated excess was $-9.8$ per 1,000 top-band institutions (95\% CI $-71.0$ to 37.6). Only 2 of 54 former members' institutions in this band hosted a team member.

\textit{SNSF comparisons.}
We compared each institute during and after its representation on the Research Council. Across 7,324 funded applications with deadlines from 2015 to 2024, an institute hosted a co-applicant in 36 of 168,345 application--institute pairs during representation (0.21 per 1,000) and 21 of 150,327 pairs after representation (0.14 per 1,000).
An average of 23.0 institutes were represented per application. Multiplying the adjusted difference per 1,000 application--institute pairs by this average gave 2.3 additional institutes hosting a co-applicant per 1,000 applications (95\% CI $-2.1$ to 6.6).

SNSF's rule also covers closely associated units and takes account of institutional size and structure. We used the subject terms in unit names to identify units at the same research institution that contained the institute or fell within it. Including these units gave an excess of 0.11 per 1,000 application--institute pairs (95\% CI $-0.15$ to 0.38). Treating each of 24 research institutions as a single unit gave an excess of $-1.10$ per 1,000 application--institution pairs ($-3.01$ to 0.51). Keeping the institute as the unit and including project partners gave an excess of $-0.08$ per 1,000 application--institute pairs ($-0.62$ to 0.43).

\hypertarget{si-detection}{}\textit{Detection of reassigned co-PIs.}
An excess was harder to detect when reassignments were concentrated in a few study sections. In the observed sample, each reassignment per 1,000 applications raised the estimated excess by 1.00 per 1,000 on average.

At a reassignment rate of 2\% of all applications, random selection among eligible applications spread the reassignments over 51.0 study sections on average. We detected an excess in 84.8\% of samples (Supplementary Table~\ref{tab:power}). Concentrating the same number of reassignments in an average of 5.9 sections raised the mean bootstrap standard error from 6.4 to 11.8 per 1,000 applications. Detection fell to 46.9\%. In the attendance comparison, detection fell from 92.4\% to 52.3\%.

\textit{Interval coverage without reassignment.}
After centering on the original estimate (\hyperref[sm:7]{Supplementary Methods S7}), the estimated excess averaged 0.0 per 1,000 applications across 2,000 samples without reassignment (standard deviation 5.9). The 95\% interval included zero in 93.7\% of samples. It lay entirely above zero in 4.45\% and entirely below zero in 1.90\%. Larger estimates tended to have smaller bootstrap standard errors (correlation $-0.69$). Redrawing co-PI institutions without using listed status gave 94.0\% coverage.

\textit{Calibration of the detection criterion.}
An interval entirely above zero counted as a detection, giving a false-positive rate of 4.45\% in the first 2,000 samples. Across 40,000 additional samples without reassignment, the same criterion gave a false-positive rate of 3.97\%. We used the first half of these samples to choose a stricter detection threshold. Using the 0.013 quantile of the bootstrap distribution as the lower limit gave a false-positive rate of 2.52\% in the independent validation half.

Under this stricter criterion, we detected random reassignments on 1\% and 2\% of applications in 28.5\% and 77.6\% of samples, respectively. For concentrated reassignments, the corresponding rates were 12.2\% and 33.3\%.
In the attendance comparison, the original false-positive rate was 3.41\%. Using the 1.70th percentile as the lower limit gave a rate of 2.46\% in the validation half. At reassignment levels of 1\% and 2\%, detection rates were 37.2\% and 89.6\% for random reassignments and 14.4\% and 42.5\% for concentrated reassignments. Calibration affected only the simulations. We retained the original confidence intervals for the observed data.

\subsubsection*{Collaborative ties and recruitment}

\hypertarget{si-collaborators}{}\textit{Recruiting a recent collaborator of the reviewer.}
Recruiting a reviewer's recent collaborator could trigger recusal even if the two worked at different institutions. We therefore searched across institutions using the same NIH funding criteria as for institutional ties. We counted articles and preprints with at most 20 authors that the reviewer and potential recruit published together in the three years before the meeting, provided the paper appeared before the due date. We also counted multi-PI awards they held together if the budget period began before the due date and the project overlapped those three years.

Among 48,796 ranked applications, we found a potential recruit who had collaborated with the best-matched reviewer in 54.1\% of cases (95\% CI 51.7 to 56.5), compared with 41.0\% for a randomly chosen standing reviewer without a fixed tie (39.0 to 43.0). For recruitment from the reviewer's institution, the corresponding shares were 48.6\% and 44.6\%.

The institutional search required a link to NIH award records. On the 42,765 applications for which we could link the best match's institution, we found a potential recruit at that reviewer's institution for 55.4\% and a potential recruit who had collaborated with the reviewer for 54.0\% (difference 1.4 percentage points, 95\% CI $-0.7$ to 3.5). We resampled study sections to estimate the intervals. We assessed recruitment opportunities for both types of tie and examined use and cost only for institutional ties.

\textit{Timing of first joint papers.}
We compared the rate at which reviewers and PIs first published together in two windows. A paper published in the year before the due date could trigger recusal. One published in the year after the meeting could no longer affect that review.

The NIH attendance comparison included 30,014 funded applications with or without an outside co-PI. We restricted this analysis to the 27,616 reviewed before 2025. We paired these applications with recently listed reviewers who served as standing members at the meeting (351,425 pairs) and with former reviewers who did not attend (200,327 pairs). We excluded reviewers at the applicant institution and identified each reviewer's first article or preprint with any PI on the application, counting papers with at most 20 authors.

In the year before the due date, the rate of first joint publications per 10,000 pairs was 13.0 for listed reviewers and 11.5 for former reviewers (difference 1.5, 95\% CI $-0.5$ to 3.3). In the year after the meeting, the rates were 11.8 and 10.7 (difference 1.1, $-0.7$ to 2.9). The gap was 0.4 per 10,000 pairs larger before the due date than after the meeting (95\% CI $-2.2$ to 2.9, resampling study sections).

Of the first joint papers published in the year before the due date, 41 of 456 (9.0\%) for listed reviewers and 19 of 230 (8.3\%) for former reviewers appeared in the final 30 days. We omitted January 1 dates because they can indicate a missing month and day. Restoring those dates, we found first joint papers with listed reviewers on 188 applications (0.68\%) from 30 days before the due date through the meeting. These included 18 preprints.

\hypertarget{si-target-reviewer}{}\subsubsection*{Choosing a co-PI to exclude a particular reviewer at NIH}
Across 3,274 applications, teams could trigger recusal for 7.27\% of targets by choosing a member of their candidate pool (95\% CI 6.93 to 7.61, \hyperlink{si-copi-design}{Supplementary Methods S7}). At the meeting, targeted recruitment would have disqualified 4.68\% of targets, compared with 0.55\% under random recruitment. Fewer targets would have lost a seat on the three-person panel (1.33\% versus 0.16\%). The two strategies would have disqualified similar numbers of other reviewers (0.121 versus 0.125 on average).

\textit{Loss of panel fit by target rank.}
Across all targets, panels lost 0.66\% of their fit advantage under random recruitment and 0.88\% when teams targeted a particular reviewer. The paired difference was 0.21 percentage points (95\% CI 0.18 to 0.25), calculated before rounding.
The additional loss depended on the target's rank on the earlier roster (Fig.~\ref{fig:use}d). It was 1.132 percentage points (95\% CI 0.995 to 1.276) for ranks 1--3, 0.039 (0.022 to 0.060) for ranks 4--10, and $-0.032$ ($-0.042$ to $-0.021$) for ranks 11 and below. A replacement could score higher than the original reviewer on the papers held out for evaluation.

\textit{Cost when the target was within reach.}
Across all targets within reach, panels lost 4.08\% of their fit advantage under targeted recruitment and 1.14\% under random recruitment, a difference of 2.94 percentage points (95\% CI 2.56 to 3.36).

For ranks 1--3, teams could reach 9.03\% of individual targets (95\% CI 8.47 to 9.59). These targets accounted for 9.49\% of the initial fit advantage in this rank band. For them, panels lost 14.23\% of their fit advantage under targeted recruitment (95\% CI 12.98 to 15.55) and 2.31\% under random recruitment (2.03 to 2.58). The paired difference of 11.93 percentage points (10.86 to 13.07), weighted by the 9.49\% share, gives the overall difference of 1.13 points for this band. At the meeting, targeted recruitment would have displaced 56.3\% of these reviewers from the initial panel, compared with 6.9\% under random recruitment.

Among targets within reach at ranks 4--10, the additional loss was 0.54 percentage points (95\% CI 0.29 to 0.81). For ranks 11 and below, it was $-0.50$ ($-0.65$ to $-0.33$).

\textit{Loss with the actual co-PI.}
Retaining the actual co-PI cost panels 0.44\% of their fit advantage (95\% CI 0.28 to 0.62). We report this estimate separately because the prior funding and institutional eligibility criteria for substitutes did not apply to the actual co-PI.

\textit{Reach by rank.}
In 24.31\% of evaluations, the team could disqualify at least one of the three best matches on the earlier roster. Only lower ranks were within reach in 43.86\%, and none in 31.83\%. Considered separately, the first, second, and third matches were within reach in 10.01\%, 8.72\%, and 8.35\% of evaluations, respectively. Disregarding reviewers tied to the actual co-PI reduced the share for any of the three to 22.11\%.

\hypertarget{si-max-cost}{}\textit{Targeting the greatest predicted loss.}
We next let the team choose the recruit predicted to cost the panel the most expertise, without specifying a reviewer in advance. Panels lost 3.84\% of their fit advantage (95\% CI 3.39 to 4.32), or 3.17 percentage points more than random recruitment (2.79 to 3.59). If only lower-ranked reviewers were within reach, the team recruited at random. Switching to the highest-ranked reachable reviewer in those cases increased the overall difference by 0.26 points (0.18 to 0.34).

Under the rule with random recruitment as the fallback, the extra loss rose with the number of alternatives allowed. With limits of 1, 3, 5, 10, 20, and 50, it was 0.40, 1.21, 1.78, 3.17, 4.93, and 8.08 points, respectively. Restricting alternatives to R01 and R37 investigators gave 2.94 points (2.58 to 3.33) and omitting the actual co-PI gave 2.92 (2.55 to 3.31).

We also checked whether maximizing predicted loss would exclude the highest-ranked reviewer within reach. We restricted this check to evaluations with at least one of the top three within reach. In 99.95\% of these evaluations, every choice that maximized predicted loss also excluded that reviewer. Agreement was automatic in 89.88\% because the same set of recruits could exclude each reachable member of the top three. In the remaining evaluations, agreement was 99.50\%.

\subsubsection*{Sources of resilience}

\hypertarget{si-snsf-boundaries}{}\textit{Institutional boundaries at SNSF.}
At SNSF, narrowing the rule from university to institute preserved about four percentage points of the initial fit advantage under both ordinary and targeted exclusions.

We compared university-wide and institute-level exclusions on the same 7,173 applications (Fig.~\ref{fig:resilience}a). Before any institutional exclusion, we formed each panel from the three best-matched members without collaborative ties.

For ordinary exclusions, we applied the rule to the responsible applicant's own affiliation. We retained applications with no exclusions and assigned them zero loss. Figure~\ref{fig:oppprice}a reports ordinary losses only for affected applications. For targeted exclusions, we chose the costliest eligible university and the costliest eligible institute separately.

The share of the fit advantage lost to ordinary exclusions fell from 5.0\% to 1.0\%, a decrease of 4.0 percentage points (95\% CI 3.6 to 4.4) or 79.9\% of the original loss (75.3 to 83.8). For targeted exclusions, the share fell from 22.8\% to 18.6\%, a decrease of 4.2 points (3.5 to 4.9) or 18.4\% of the original loss (15.5 to 21.5).

\textit{Exclusions from the pool and the panel.}
The narrower rule spared many members of the pool but few of the initial three panelists. Across the full pool, targeting excluded an average of 3.07 members (95\% CI 2.82 to 3.31) under the university rule and 1.02 (1.01 to 1.03) under the institute rule, a reduction of 2.05 (1.80 to 2.29). Among the three initial panel members, the corresponding averages were 1.16 (1.14 to 1.18) and 0.97 (0.96 to 0.98), a reduction of 0.19 (0.17 to 0.22).
We averaged over 40 evaluations for each of the 7,173 applications, including those in which targeting excluded none of the three. We estimated paired differences by resampling the 61 combinations of division and call deadline 2,000 times.

\textit{Choice of institution.}
Under each rule, we compared targeting with a random choice from the same eligible institutions. Targeting cost an additional 18.2 percentage points of the fit advantage under the university rule (95\% CI 17.5 to 18.9) and 16.5 points under the institute rule (15.4 to 17.4). The paired reduction was 1.8 points (1.1 to 2.4).

We then held the choice of university fixed and allowed applicants to choose only among eligible institutes within that university. Targeting the costliest of these institutes erased 15.4\% of the fit advantage (95\% CI 14.3 to 16.5), or 83\% (81 to 85) of the loss when all eligible institutes were available.

\textit{Disciplinary limits on recruitment.}
The narrower rule protected more expertise as we restricted whom applicants could recruit. It reduced the loss from targeting by 18.4\% when candidates came from the proposal's broad field, 40.2\% (95\% CI 36.9 to 43.9) when they came from the same discipline group, and 50.8\% (47.0 to 55.1) when they came from the same main discipline.
For each restriction, we retained all 7,173 applications and counted zero loss when no eligible candidate was available. The analysis in \textit{Cost to the panel} held the institute rule fixed and varied the candidate pool for the 4,569 applications with a candidate in the same discipline.

\textit{Disciplines of actual SNSF co-applicants.}
To assess how closely actual recruitment followed disciplinary boundaries, we examined 573 appearances by co-applicants from other universities. In 151 cases, the co-applicant had led another SNSF project in the same broad field that began in the five years before the call deadline. In 150 of these cases, at least one other investigator at the same university met those criteria.

In 59\% of these 150 cases, the co-applicant had led a project in the proposal's discipline group, compared with 25\% expected for another eligible investigator drawn at random from the same university (paired difference, 34 percentage points, 95\% CI 26 to 41). For the same main discipline, the corresponding shares were 39\% and 9\% (difference, 30 percentage points, 95\% CI 22 to 39). These 150 appearances came from 42 of the 61 division--deadline combinations resampled.

\textit{Limiting targets to core members' institutions at BBSRC.}
Applicants knew who attended in both scenarios. Core members accounted for 32.3\% of scored attendees. We drew panels from all eligible attendees and varied only whose institution applicants could target.
Across 661 applications with an eligible target in both scenarios (Fig.~\ref{fig:resilience}b), panels lost 22.9\% of their fit advantage when applicants could target any attendee's institution and 13.0\% when they could target only the institutions of attending core members. The paired difference, calculated before rounding, was 9.8 percentage points (95\% CI 7.4 to 12.8). We resampled meetings jointly across scenarios.

\hypertarget{si-four-scenarios}{}\textit{Temporary reviewers and targeted exclusions at NIH.}
We varied which roster applicants saw and whether temporary reviewers could serve. We compared all four scenarios in Fig.~\ref{fig:resilience}c on the 43,256 applications with an eligible target in each.

Adding temporary reviewers increased the initial fit advantage by 24.3\% (95\% CI 23.2 to 25.5) regardless of which roster applicants saw. It also reduced the absolute loss in panel fit by 41.4\% (95\% CI 39.9 to 42.9) when applicants knew the meeting roster and by 37.1\% (35.6 to 38.7) when they relied on earlier rosters, a difference of 4.3 percentage points (3.8 to 4.9).

Together, these changes roughly halved the share of the initial advantage lost. With the meeting roster known, the share fell from 20.4\% (95\% CI 19.6 to 21.2) to 9.6\% (9.1 to 10.1), a relative reduction of 52.8\% (51.4 to 54.3). With only earlier rosters, it fell from 14.3\% (13.8 to 14.9) to 7.3\% (6.9 to 7.6), a relative reduction of 49.4\% (47.9 to 50.9). A random choice with earlier rosters and temporary reviewers cost 1.4\% (1.4 to 1.5).

In a separate analysis of the broader sample of ranked NIH applications, 37.4\% had a temporary reviewer from a different institution who had no fixed tie and matched the proposal at least as closely as the best-matched standing reviewer.

\hypertarget{si-observed-loss}{}\textit{Temporary reviewers and observed recruitment at NIH.}
We held the meeting roster fixed and compared the loss attributable to actual outside co-PIs with and without temporary reviewers in the eligible pool. We paired estimates within 2,000 resamples of study sections.

We first considered the 492 applications on which an outside co-PI disqualified a standing reviewer. Of these, 51 lacked a fit score and 18 had too few papers for split-sample assessment. Among the remaining 423, adding temporary reviewers reduced the absolute loss in panel fit by 37\% (95\% CI 24 to 49). The share of each pool's initial fit advantage lost fell from 4.3\% to 2.3\%.

An outside co-PI could also disqualify a temporary reviewer while leaving all standing reviewers eligible. Including these cases gave 862 applications. Of these, 98 lacked fit scores, 44 had too few papers, and two could not form a three-reviewer panel under both conditions. Across the remaining 718, the estimated reduction in absolute loss was 3\% (95\% CI $-27$ to 25). The share of the fit advantage lost fell from 2.6\% to 2.0\%, in part because temporary reviewers increased the initial advantage.

\hypertarget{si-timing-check}{}\textit{Information available before the NIH due date.}
We used only pre-deadline records to identify reviewers' and potential recruits' schools and exclude standing reviewers from the recruit pool. The estimated share of fit advantage lost changed by less than 0.3 percentage points in each comparison (\hyperref[sm:5]{Supplementary Methods S5}). For the 4,911 applications in Supplementary Fig.~\ref{fig:commonNIH}, the loss rose from 12.54\% to 12.83\% (paired increase, 0.29 percentage points, 95\% CI 0.15 to 0.45). For the 43,256 applications in Fig.~\ref{fig:resilience}c, the increase was 0.26 percentage points (0.20 to 0.33) with standing reviewers alone and 0.08 points (0.05 to 0.11) with temporary reviewers also eligible.

\hypertarget{si-three-papers}{}\textit{Separate papers for targeting, panel selection, and evaluation at NIH.}
We drew five additional papers per reviewer for targeting, raising the minimum in the five-year window from 10 to 15 papers. For earlier rosters, we used OpenAlex work identifiers to exclude the ten papers used for panel selection and evaluation before sampling papers available by the due date.

We compared both procedures on the same restricted reviewer pools and 42,670 applications. With the meeting roster known, using separate papers for targeting reduced the share of the fit advantage lost from 21.6\% to 20.6\% with standing reviewers alone and from 10.4\% to 9.9\% with temporary reviewers included. With earlier rosters, the corresponding changes were from 15.2\% to 14.5\% and from 7.9\% to 7.4\%.
With separate papers for targeting, temporary reviewers still reduced the loss in panel fit by 40.5\% with the meeting roster known and by 36.5\% with earlier rosters.

\hypertarget{si-temporary}{}\textit{Representation at the NIH meeting.}
For 66.9\% of the 45,328 applications ranked on earlier rosters, at least one standing reviewer from the best-matched reviewer's institution attended the meeting. Figure~\ref{fig:oppprice}c and the loss estimate below required a panel at the meeting. For 105 applications, no split met the requirement of five standing attendees scored on both sets of papers, including four without fixed ties.

\textit{Targeting without a recruitment constraint.}
On the remaining 45,223 applications, we allowed applicants to target any outside institution. Panels of standing reviewers lost 20.2\% of their fit advantage with earlier rosters (95\% CI 19.7 to 20.8) and 30.3\% with the meeting roster. Extended Data Table~\ref{tab:price} reports scenario-specific estimates requiring a potential recruit.

\textit{Earlier NIH rosters restricted to attendees.}
We restricted the earlier rosters to standing reviewers who attended the meeting (\hyperref[sm:5]{Supplementary Methods S5}). They accounted for 80.0\% of standing seats. Using only papers published before the due date, we could rank reviewers for 44,928 applications. The best match was the same as in the main ranking for 79.6\% of applications. A potential recruit was available at the best-matched reviewer's institution for 50.3\% of applications, compared with 46.1\% for a random reviewer.
Among institutions on the restricted roster with a potential recruit, the costliest choice erased 18.0\% of the fit advantage at the meeting (95\% CI 17.3 to 18.7, 42,543 applications).

\clearpage
\setlength{\belowcaptionskip}{5pt}
\makeatletter\setlength{\@fptop}{0pt}\makeatother
\begin{table}[ht]
\centering
\footnotesize
\caption{\textbf{NIH recruitment by subsequent reviewer attendance.} For ranks 1--3, we report the adjusted excess of institutions hosting a co-PI per 1,000 institutions and per 1,000 applications. We compared recently listed reviewers' institutions with former reviewers' institutions and resampled study sections for 95\% confidence intervals. Whether a reviewer served was known only after the due date. Counts give institutions hosting a co-PI out of all institutions in each group. Each institution counts once per application.}
\label{tab:served}
\setlength{\tabcolsep}{3pt}
\renewcommand{\arraystretch}{1.14}
\begin{tabular}{@{}>{\raggedright\arraybackslash}p{13em}rrrll@{}}
\toprule
 & Applications & Recently listed & Former & \shortstack{Per 1,000\\institutions} & \shortstack{Per 1,000\\applications} \\
\midrule
\multicolumn{6}{@{}l}{\textit{Main comparison, earlier rosters}} \\
All recently listed institutions & 3,007 & 92 / 7,145 & 9 / 1,310 & 4.5 ($-$0.5 to 9.3) & 10.8 ($-$1.2 to 22.1) \\
With earlier ties of the contact PI added & 3,007 & 92 / 7,145 & 9 / 1,310 & 3.8 ($-$1.1 to 8.3) & 9.0 ($-$2.6 to 19.8) \\
Best-matched listed reviewer served as a standing member & 3,007 & 50 / 4,680 & 9 / 1,310 & 2.2 ($-$3.0 to 7.3) & 3.5 ($-$4.6 to 11.4) \\
Best-matched reviewer did not serve & 3,007 & 42 / 2,465 & 9 / 1,310 & 8.9 (2.4 to 15.3) & 7.3 (2.0 to 12.5) \\
Did not serve minus served & 3,007 &  &  & 6.7 (0.7 to 12.8) &  \\
Difference adjusted for prior ties and roster history & 3,007 &  &  & 9.5 (2.6 to 16.6) &  \\
Any listed reviewer from the institution served & 3,007 & 55 / 4,785 & 9 / 1,310 & 3.0 ($-$2.2 to 8.0) & 4.8 ($-$3.5 to 12.7) \\
None served & 3,007 & 37 / 2,360 & 9 / 1,310 & 7.7 (1.2 to 13.9) & 6.0 (0.9 to 10.9) \\
None served minus any served & 3,007 &  &  & 4.6 ($-$1.3 to 10.7) &  \\
Best-matched reviewer's first seat less than 3.5 years before deadline & 3,007 & 75 / 5,722 & 9 / 1,310 & 4.7 ($-$0.4 to 9.4) & 8.9 ($-$0.8 to 17.9) \\
First seat at least 3.5 years before deadline & 3,007 & 17 / 1,423 & 9 / 1,310 & 3.8 ($-$3.1 to 11.2) & 1.8 ($-$1.4 to 5.3) \\
Earlier minus later first seat & 3,007 &  &  & $-$0.9 ($-$6.7 to 5.5) &  \\
\midrule
\multicolumn{6}{@{}l}{\textit{Conditional on attendance}} \\
All listed institutions & 3,010 & 65 / 6,330 & 21 / 2,289 & 0.6 ($-$4.6 to 5.6) & 1.3 ($-$9.8 to 11.7) \\
Fit from papers of the five years before the due date & 3,010 & 64 / 6,319 & 23 / 2,270 & $-$0.4 ($-$5.7 to 4.5) & $-$0.9 ($-$12.0 to 9.4) \\
\midrule
\multicolumn{6}{@{}l}{\textit{The 2,898 applications in both comparisons}} \\
Conditional on attendance & 2,898 &  &  &  & 0.4 ($-$10.8 to 10.8) \\
Main comparison, earlier rosters & 2,898 &  &  &  & 9.6 ($-$2.7 to 21.5) \\
Earlier rosters minus conditional on attendance & 2,898 &  &  &  & 9.2 ($-$3.1 to 21.1) \\
\bottomrule
\end{tabular}
\end{table}

\begin{table}[ht]
\centering
\footnotesize
\caption{\textbf{Identifying the NIH review meeting from award dates.}
We assigned an award to a meeting only if its study section met exactly once in the indicated window. $Y$ is the year of the award notice.
For a renewal, the start is that of the current budget period.}
\label{tab:cycle}
\renewcommand{\arraystretch}{1.15}
\begin{tabular}{@{}lll@{}}
\toprule
Notice of award & Budget period starts & Meeting held in \\
\midrule
October to December of year $Y$ & any month & May to August of $Y$ \\
January to March of $Y$ & April to September & September to December of $Y-1$ \\
January to March of $Y$ & other months & May to August of $Y-1$ \\
April or May of $Y$ & any month & September to December of $Y-1$ \\
June of $Y$ & July or later & January to April of $Y$ \\
June of $Y$ & before July & September to December of $Y-1$ \\
July to September of $Y$ & any month & January to April of $Y$ \\
\bottomrule
\end{tabular}
\end{table}

\clearpage

\begin{table}[ht]
\centering
\footnotesize
\caption{\textbf{NIH recruitment after accounting for prior funding, research field, and collaboration.} Adjusted difference in institutions hosting a co-PI per 1,000 institutions, recently listed minus former, with 95\% confidence intervals from the same 2,000 resamples of study sections for every model. All models use 64,808 application--institution pairs from 3,007 applications in 253 study sections. The added covariates come from records before the due date (\hyperref[sm:7]{Supplementary Methods S7}). The lower panel reports the main estimate minus each further adjusted estimate within each resample. Some records postdate the reviewer's first seat, so the changes cannot isolate the contribution of any single covariate.}
\label{tab:furtheradjusted}
\setlength{\tabcolsep}{1.9pt}
\renewcommand{\arraystretch}{1.14}
\begin{tabular}{@{}>{\raggedright\arraybackslash}p{13em}rrrr@{}}
\toprule
 & Ranks 1--3 & Ranks 4--10 & Ranks 11+ & \shortstack{Ranks 1--3\\minus ranks 11+} \\
\midrule
\multicolumn{5}{@{}l}{\textit{Adjusted difference}} \\
Main analysis & 4.5 ($-$0.5 to 9.3) & 0.0 ($-$3.6 to 3.6) & 2.8 (0.5 to 5.1) & 1.7 ($-$4.0 to 6.8) \\
NIH funding added & 4.5 ($-$0.6 to 9.2) & 0.0 ($-$3.7 to 3.5) & 2.8 (0.5 to 5.1) & 1.7 ($-$4.1 to 6.8) \\
Funded investigators and awards in the field added & 3.6 ($-$1.5 to 8.2) & $-$1.0 ($-$4.7 to 2.5) & 1.6 ($-$0.8 to 3.9) & 2.0 ($-$3.6 to 7.3) \\
Collaboration added & 3.2 ($-$1.6 to 7.6) & $-$0.1 ($-$3.6 to 3.3) & 1.4 ($-$0.8 to 3.6) & 1.8 ($-$3.7 to 6.8) \\
Further adjusted, all three added & 2.6 ($-$2.2 to 7.1) & $-$0.8 ($-$4.3 to 2.6) & 0.7 ($-$1.6 to 2.9) & 1.9 ($-$3.5 to 7.0) \\
without awards of the section's standing reviewers & 2.7 ($-$2.1 to 7.2) & $-$0.7 ($-$4.2 to 2.7) & 0.8 ($-$1.4 to 3.0) & 1.9 ($-$3.5 to 7.0) \\
measures available for both periods, up to the due date & 2.5 ($-$2.2 to 7.0) & $-$0.6 ($-$4.1 to 2.8) & 0.8 ($-$1.4 to 2.9) & 1.8 ($-$3.6 to 6.9) \\
the same measures, up to three years before the due date & 3.2 ($-$1.7 to 7.7) & $-$0.3 ($-$3.9 to 3.2) & 1.1 ($-$1.3 to 3.3) & 2.1 ($-$3.4 to 7.2) \\
\midrule
\multicolumn{5}{@{}l}{\textit{Main analysis minus this model}} \\
NIH funding added & 0.05 ($-$0.06 to 0.15) & 0.04 ($-$0.03 to 0.13) & 0.01 ($-$0.04 to 0.06) & 0.04 ($-$0.06 to 0.14) \\
Funded investigators and awards in the field added & 0.89 (0.44 to 1.37) & 1.05 (0.70 to 1.43) & 1.21 (0.89 to 1.60) & $-$0.32 ($-$0.83 to 0.18) \\
Collaboration added & 1.35 (0.19 to 2.47) & 0.17 ($-$0.79 to 1.05) & 1.40 (0.91 to 1.86) & $-$0.05 ($-$1.22 to 1.07) \\
Further adjusted, all three added & 1.95 (0.69 to 3.20) & 0.87 ($-$0.15 to 1.87) & 2.15 (1.60 to 2.70) & $-$0.20 ($-$1.43 to 1.00) \\
without awards of the section's standing reviewers & 1.82 (0.52 to 3.06) & 0.77 ($-$0.27 to 1.76) & 2.01 (1.48 to 2.55) & $-$0.19 ($-$1.42 to 0.99) \\
measures available for both periods, up to the due date & 2.01 (0.75 to 3.28) & 0.64 ($-$0.38 to 1.66) & 2.07 (1.51 to 2.61) & $-$0.06 ($-$1.33 to 1.13) \\
the same measures, up to three years before the due date & 1.36 (0.29 to 2.41) & 0.31 ($-$0.57 to 1.22) & 1.77 (1.29 to 2.28) & $-$0.41 ($-$1.51 to 0.63) \\
\bottomrule
\end{tabular}
\end{table}

\clearpage

\begin{table}[ht]
\centering
\footnotesize
\caption{\textbf{Reviewer ties and fit at NIH.} Position is mean rank by fit (0 best, 100 worst). Chance is the expected position. Ratios compare observed and expected counts of reviewers with each tie in first place or among the top three. Within each application, we assumed ties were equally likely within publication-count quintiles or, in the last column, across all scored standing reviewers. We resampled meetings for 95\% confidence intervals.}
\label{tab:enrich}
\setlength{\tabcolsep}{3pt}
\renewcommand{\arraystretch}{1.15}
\begin{tabular}{@{}>{\raggedright\arraybackslash}p{11em}rrrrlll@{}}
\toprule
Tie & Pairs & Applications & Position & Chance & \shortstack{Rank 1\\ratio} & \shortstack{Top 3\\ratio} & \shortstack{Rank 1 ratio\\whole roster} \\
\midrule
Coauthor, paper with at most 20 authors & 6,547 & 5,568 & 23.9 & 41.4 & 2.16 (2.08--2.23) & 1.77 (1.73--1.81) & 3.93 \\
Coauthor or shared NIH grant & 6,642 & 5,645 & 24.0 & 41.5 & 2.16 (2.09--2.24) & 1.77 (1.73--1.81) & 3.92 \\
Same institution only & 5,885 & 5,697 & 46.7 & 48.4 & 1.06 (0.98--1.13) & 1.09 (1.05--1.13) & 1.17 \\
Same institution & 7,100 & 6,853 & 43.8 & 47.7 & 1.27 (1.20--1.33) & 1.21 (1.17--1.24) & 1.49 \\
Same institution, wider match & 7,282 & 7,019 & 43.8 & 47.7 & 1.27 (1.20--1.33) & 1.20 (1.17--1.24) & 1.49 \\
Any visible tie & 12,527 & 10,772 & 34.6 & 44.7 & 1.77 (1.72--1.82) & 1.50 (1.47--1.53) & 2.63 \\
\bottomrule
\end{tabular}
\end{table}

\begin{table}[ht]
\centering
\footnotesize
\caption{\textbf{NIH reviewer fit by size of the smallest coauthor team.} We used the fewest authors on any paper a reviewer shared with a PI in the three years before the meeting. Position runs from 0 (best fit) to 100 (worst). A positive gap means reviewers ranked closer to the top than expected (chance minus observed position). Rank 1 ratios, expectations, and 95\% confidence intervals follow Supplementary Table~\ref{tab:enrich}.}
\label{tab:bands}
\begin{tabular}{@{}lrrrrll@{}}
\toprule
Authors & Pairs & Applications & Position & Chance & Gap & Rank 1 ratio \\
\midrule
2 to 5 & 1,111 & 1,071 & 22.6 & 41.4 & 18.8 (17.5--20.3) & 2.16 (2.00--2.34) \\
6 to 10 & 2,768 & 2,562 & 24.7 & 42.4 & 17.7 (16.8--18.6) & 2.28 (2.17--2.38) \\
11 to 20 & 2,668 & 2,382 & 23.5 & 40.4 & 17.0 (16.1--17.9) & 2.04 (1.93--2.15) \\
21 to 50 & 1,447 & 1,243 & 22.3 & 39.8 & 17.5 (16.4--18.7) & 2.12 (1.97--2.28) \\
51 to 100 & 595 & 493 & 25.9 & 42.1 & 16.2 (14.4--18.1) & 2.24 (1.98--2.51) \\
more than 100 & 2,059 & 1,336 & 32.6 & 43.0 & 10.4 (9.3--11.5) & 1.49 (1.37--1.62) \\
\bottomrule
\end{tabular}
\end{table}

\clearpage

\begin{table}[ht]
\centering
\footnotesize
\caption{\textbf{Reviewers made ineligible by the affiliation of an outside co-PI.} Funded NIH applications with a co-PI at another institution (n = 4,456). Reviewers are those on the meeting roster, without mail reviewers. All other conflicts of interest are kept. The lower section follows the applications in the first row. An application counts as undetermined if none of its newly ineligible reviewers was found among the three with the highest fit and at least one could not be ranked. Confidence intervals (95\%) come from resampling study sections.}
\label{tab:newlyineligible}
\setlength{\tabcolsep}{3pt}
\renewcommand{\arraystretch}{1.12}
\renewcommand{\arraystretch}{1.15}
\begin{tabular}{@{}lrrrr@{}}
\toprule
 & \multicolumn{2}{c}{Standing or temporary} & \multicolumn{2}{c@{}}{Standing only} \\
\cmidrule(lr){2-3}\cmidrule(l){4-5}
 & n & \% (95\% CI) & n & \% (95\% CI) \\
\midrule
\multicolumn{5}{@{}l}{\textit{At least one newly ineligible reviewer, by definition of the tie}} \\
Same university, schools not known to differ (Fig.~\ref{fig:oppprice}b) & 862 & 19.3 (18.0 to 20.6) & 492 & 11.0 (9.9 to 12.1) \\
Confirmed school match & 621 & 13.9 (12.9 to 14.9) & 356 & 8.0 (7.1 to 8.8) \\
Any school of the university & 1,068 & 24.0 (22.6 to 25.3) & 615 & 13.8 (12.7 to 14.9) \\
Institution or recent collaboration of outside co-PIs & 1,375 & 30.9 (28.9 to 32.9) & 856 & 19.2 (17.5 to 20.8) \\
\midrule
\multicolumn{5}{@{}l}{\textit{At least one newly excluded reviewer among the original top three}} \\
Yes & 110 & & 103 & \\
No & 641 & & 334 & \\
Undetermined & 111 & & 55 & \\
\quad No newly ineligible reviewer ranked & 100 & & 51 & \\
\quad One outside the top three, another unranked & 11 & & 4 & \\
\midrule
\multicolumn{5}{@{}l}{\textit{Share losing a top-three reviewer, by denominator}} \\
 & Base $n$ & \% (95\% CI) & Base $n$ & \% (95\% CI) \\
All affected applications & 862 & 12.8 (10.5 to 15.3) & 492 & 20.9 (17.5 to 24.6) \\
At least one excluded reviewer ranked & 762 & 14.4 (11.9 to 17.3) & 441 & 23.4 (19.7 to 27.3) \\
Excluding undetermined applications & 751 & 14.6 (12.1 to 17.6) & 437 & 23.6 (19.9 to 27.5) \\
\bottomrule
\end{tabular}
\end{table}

\begin{table}[ht]
\centering
\footnotesize
\caption{\textbf{Sensitivity to uncertainty in co-PI affiliations at NIH.} The main analysis assigns co-PI institutions from awards, high-confidence labels, and medium-confidence labels (95.3\% of co-PI appearances). Restricting the evidence to awards and high-confidence labels reduced coverage to 87.3\%. Rank 1 ratios compare how often reviewers ranked first by SPECTER2 fit with how often we expected them to rank first given their publication counts, as in Supplementary Table~\ref{tab:enrich}, with 95\% intervals. Coauthor ties do not depend on co-PI institutions. For recruitment, a co-PI's affiliation alone does not constitute a fixed tie. The excess counts institutions hosting a co-PI per 1,000 applications with an outside co-PI, with the 95\% interval and the one-sided 95\% upper bound.}
\label{tab:copi}
\setlength{\tabcolsep}{3pt}
\renewcommand{\arraystretch}{1.15}
\begin{tabular}{@{}>{\raggedright\arraybackslash}p{14em}rlrl@{}}
\toprule
 & \multicolumn{2}{c}{Main} & \multicolumn{2}{c}{High-confidence only} \\
\cmidrule(lr){2-3}\cmidrule(lr){4-5}
Tie & Pairs & Rank 1 ratio & Pairs & Rank 1 ratio \\
\midrule
Coauthor, paper with at most 20 authors & 6,547 & 2.16 (2.08--2.23) & 6,547 & 2.16 (2.08--2.23) \\
Coauthor or shared NIH grant & 6,642 & 2.16 (2.09--2.24) & 6,642 & 2.16 (2.09--2.24) \\
Same institution only & 5,885 & 1.06 (0.98--1.13) & 5,845 & 1.06 (0.99--1.14) \\
Same institution & 7,100 & 1.27 (1.20--1.33) & 7,058 & 1.27 (1.20--1.34) \\
Same institution, wider match & 7,282 & 1.27 (1.20--1.33) & 7,241 & 1.27 (1.20--1.34) \\
Any visible tie & 12,527 & 1.77 (1.72--1.82) & 12,487 & 1.77 (1.72--1.83) \\
\midrule
 & Applications & Estimate & Applications & Estimate \\
\midrule
Opportunity (\% of ranked applications) & 48,796 & 48.6 & 48,796 & 48.6 \\
Excess per 1,000 applications, earlier rosters & 3,007 & 10.8 ($-$1.2 to 22.1; 20.1) & 2,829 & 10.7 ($-$2.6 to 22.7; 20.8) \\
Excess per 1,000 applications, conditional on attendance & 3,010 & 1.3 ($-$9.8 to 11.7; 10.2) & 2,835 & 2.4 ($-$8.3 to 12.2; 10.9) \\
\bottomrule
\end{tabular}
\end{table}

\clearpage

\begin{table}[ht]
\centering
\footnotesize
\caption{\textbf{How often the NIH comparison detects simulated recruitment.} We generated 2,000 samples for each comparison by resampling study sections. We reassigned one co-PI on the indicated share of applications to a recently listed institution in ranks 1--3 and refitted the model (\hyperref[sm:7]{Supplementary Methods S7}). Within each sample, we resampled study sections 2,000 times. We counted an excess as detected if the lower limit of the centered 95\% interval exceeded zero. The row with no reassignments gives the false-positive rate. We selected applications at random, either retaining observed outcomes or redrawing them without a term for listed status. To concentrate reassignments, we selected eligible applications one study section at a time. \textit{Sections} gives the mean number of affected study sections. \textit{Estimate} gives the mean excess of institutions hosting a co-PI per 1,000 applications. Monte Carlo standard errors for detection rates were at most 1.2 percentage points.}
\label{tab:power}
\setlength{\tabcolsep}{3pt}
\renewcommand{\arraystretch}{1.15}
\begin{tabular}{@{}rrrrrrrr@{}}
\toprule
 & & \multicolumn{3}{c}{At random} & \multicolumn{1}{c}{Outcomes redrawn} & \multicolumn{2}{c}{By study section} \\
\cmidrule(lr){3-5}\cmidrule(lr){6-6}\cmidrule(l){7-8}
\shortstack{Applications\\reassigned (\%)} & \shortstack{Reassigned\\per 1,000} & Sections & Estimate & Detected (\%) & Detected (\%) & Sections & Detected (\%) \\
\midrule
\multicolumn{8}{@{}l}{\textit{Main comparison, 3,007 applications in 253 study sections}} \\
0 & 0.0 & 0.0 & 0.0 & 4.5 & 4.2 & 0.0 & 4.5 \\
0.25 & 2.5 & 7.4 & 2.5 & 8.5 & 7.1 & 1.4 & 7.2 \\
0.5 & 5.0 & 14.4 & 5.0 & 15.2 & 11.3 & 2.0 & 9.9 \\
1 & 10.0 & 27.6 & 10.0 & 37.4 & 28.5 & 3.3 & 18.5 \\
1.5 & 15.0 & 39.8 & 15.0 & 64.3 & 51.0 & 4.6 & 30.5 \\
2 & 20.0 & 51.0 & 20.0 & 84.8 & 71.0 & 5.9 & 46.9 \\
3 & 30.0 & 71.0 & 30.0 & 99.1 & 94.5 & 8.5 & 77.9 \\
\addlinespace
\multicolumn{8}{@{}l}{\textit{Conditional on attendance, 3,010 applications in 258 study sections}} \\
0 & 0.0 & 0.0 & 0.0 & 3.7 & 3.1 & 0.0 & 3.7 \\
0.25 & 2.5 & 7.4 & 2.6 & 7.7 & 8.3 & 1.5 & 6.1 \\
0.5 & 5.0 & 14.5 & 5.1 & 15.2 & 17.2 & 2.1 & 9.6 \\
1 & 10.0 & 27.8 & 10.2 & 43.0 & 46.8 & 3.5 & 18.9 \\
1.5 & 15.0 & 40.0 & 15.2 & 73.3 & 78.5 & 4.8 & 34.1 \\
2 & 20.0 & 51.3 & 20.3 & 92.4 & 94.1 & 6.1 & 52.3 \\
3 & 30.0 & 71.5 & 30.4 & 99.9 & 99.9 & 8.8 & 84.4 \\
\bottomrule
\end{tabular}
\end{table}

\begin{landscape}
\linespread{1}\selectfont
\begin{table}[ht]
\centering
\footnotesize
\caption{\textbf{NIH recruitment before and after an institution gained or lost a standing seat.} Cases count funded applications with a co-PI at the institution. Denominators count funded applications from elsewhere, once per relevant seat change. Rates per 1,000 applications are weighted averages across seat changes. Changes are relative to matched institutions (\hyperref[sm:7]{Supplementary Methods S7}). The last column excludes co-PIs who ever held a standing seat on the section. IRG, integrated review group. We resampled 37 IRGs for matched comparisons. $^{*}$Gains and losses pooled. Cases are shown over application--institution pairs (3,108 cases in the last column). The basic model has fixed effects for institution by section and section by cycle. Standard errors are clustered by IRG.}
\label{tab:seat}
\setlength{\tabcolsep}{2.6pt}
\renewcommand{\arraystretch}{1.04}
\begin{tabular}{@{}>{\raggedright\arraybackslash}p{158pt}rrrrrrrrr@{}}
\toprule
 & & \multicolumn{2}{c}{Cases/applications} & \multicolumn{2}{c}{Institution} & \multicolumn{2}{c}{Matched} & \multicolumn{2}{c@{}}{Change (95\% CI)} \\
\cmidrule(lr){3-4}\cmidrule(lr){5-6}\cmidrule(lr){7-8}\cmidrule(l){9-10}
 & \shortstack[r]{Seat\\changes} & Earlier & Later & Earlier & Later & Earlier & Later & All co-PIs & \shortstack[r]{Without the section's\\standing reviewers} \\
\midrule
\multicolumn{10}{@{}l}{\textit{Institution gained a standing seat}} \\
All ranks & 4,169 & 189/156,420 & 234/214,260 & 1.20 & 1.17 & 0.86 & 0.99 & $-$0.16 ($-$0.33 to 0.03) & $-$0.06 ($-$0.22 to 0.11) \\
Ranks 1--3 & 2,985 & 23/19,717 & 40/28,774 & 1.04 & 1.44 & 0.95 & 0.83 & 0.53 ($-$0.14 to 1.15) & 0.56 ($-$0.09 to 1.19) \\
Ranks 4--10 & 3,592 & 72/50,164 & 88/69,344 & 1.47 & 1.44 & 0.90 & 1.00 & $-$0.13 ($-$0.46 to 0.23) & $-$0.01 ($-$0.32 to 0.33) \\
Ranks 11+ & 3,558 & 69/68,532 & 84/92,032 & 0.98 & 0.95 & 0.86 & 1.03 & $-$0.20 ($-$0.53 to 0.14) & $-$0.23 ($-$0.55 to 0.10) \\
Ranks 4+ & 3,731 & 141/119,274 & 174/162,233 & 1.20 & 1.15 & 0.88 & 1.02 & $-$0.18 ($-$0.40 to 0.05) & $-$0.14 ($-$0.37 to 0.07) \\
Ranks 1--3 minus ranks 4+ & & & & & & & & 0.70 ($-$0.05 to 1.45) & 0.70 ($-$0.01 to 1.41) \\
At least 3 prior and 6 later cycles & 2,731 & 125/105,149 & 166/176,956 & 1.19 & 0.95 & 0.78 & 0.95 & $-$0.41 ($-$0.65 to $-$0.18) & $-$0.29 ($-$0.52 to $-$0.07) \\
No other standing seat in the IRG & 1,950 & 81/72,832 & 80/100,980 & 1.06 & 0.86 & 0.68 & 0.81 & $-$0.33 ($-$0.63 to $-$0.05) & $-$0.23 ($-$0.50 to 0.02) \\
No earlier listing in another role & 783 & 28/27,178 & 35/41,553 & 1.06 & 0.91 & 0.75 & 0.73 & $-$0.12 ($-$0.65 to 0.43) & $-$0.04 ($-$0.55 to 0.49) \\
\midrule
\multicolumn{10}{@{}l}{\textit{Institution lost its standing seat}} \\
All ranks & 3,008 & 103/94,313 & 160/113,421 & 1.04 & 1.60 & 1.35 & 1.54 & 0.36 ($-$0.14 to 0.93) & 0.32 ($-$0.17 to 0.88) \\
Ranks 1--3 & 1,959 & 18/13,154 & 24/13,914 & 1.26 & 1.81 & 1.19 & 1.77 & $-$0.02 ($-$1.29 to 1.41) & 0.06 ($-$1.19 to 1.42) \\
Ranks 4--10 & 2,512 & 32/30,809 & 55/34,154 & 0.98 & 2.00 & 1.29 & 1.39 & 0.92 (0.11 to 1.67) & 1.00 (0.27 to 1.67) \\
Ranks 11+ & 2,391 & 43/38,657 & 51/48,721 & 1.15 & 1.15 & 1.51 & 1.58 & $-$0.07 ($-$0.78 to 0.69) & $-$0.15 ($-$0.81 to 0.59) \\
Ranks 4+ & 2,677 & 75/70,175 & 107/85,548 & 1.05 & 1.53 & 1.40 & 1.50 & 0.37 ($-$0.15 to 0.95) & 0.37 ($-$0.13 to 0.94) \\
Ranks 1--3 minus ranks 4+ & & & & & & & & $-$0.40 ($-$1.50 to 0.87) & $-$0.31 ($-$1.33 to 0.85) \\
At least 3 prior and 6 later cycles & 1,066 & 35/38,110 & 75/57,318 & 0.91 & 1.36 & 1.56 & 1.69 & 0.32 ($-$0.47 to 1.18) & 0.28 ($-$0.48 to 1.12) \\
No other standing seat in the IRG & 1,348 & 39/42,122 & 66/49,669 & 0.90 & 1.43 & 1.27 & 1.54 & 0.26 ($-$0.33 to 0.86) & 0.28 ($-$0.28 to 0.88) \\
No later listing in another role & 1,334 & 41/41,759 & 42/44,933 & 0.96 & 1.14 & 1.11 & 1.42 & $-$0.13 ($-$0.73 to 0.53) & $-$0.19 ($-$0.77 to 0.40) \\
\midrule
\multicolumn{10}{@{}l}{\textit{Recently listed minus not listed, linear model of all institutions$^{*}$}} \\
Basic model & & \multicolumn{2}{r}{3,271/4,904,312} & & & & & $-$0.14 ($-$0.31 to 0.03) & $-$0.05 ($-$0.20 to 0.11) \\
Institution by cycle added & & \multicolumn{2}{r}{3,271/4,904,312} & & & & & $-$0.14 ($-$0.31 to 0.02) & $-$0.05 ($-$0.20 to 0.11) \\
Institution by IRG by cycle added & & \multicolumn{2}{r}{3,271/4,904,312} & & & & & $-$0.20 ($-$0.37 to $-$0.04) & $-$0.09 ($-$0.25 to 0.06) \\
\bottomrule
\end{tabular}
\end{table}

\begin{table}[ht]
\centering
\footnotesize
\caption{\textbf{NIH recruitment from institutions listed on the actual study section and on the most similar section.} Funded applications with an outside co-PI unless stated otherwise. Each institution was recently listed on one of the two sections, and nobody from its university appeared on the other section's rosters in the year before the due date. The full adjustment adds the 13 measures of the further adjusted model and the number of contact PIs at the institution funded through the similar section (\hyperref[sm:7]{Supplementary Methods S7}). The combined estimate includes institutions without a scored reviewer. With three similar sections, each received equal weight within the application. IRG, integrated review group. Confidence intervals (95\%) come from resampling the 37 IRGs.}
\label{tab:similar}
\setlength{\tabcolsep}{2.3pt}
\renewcommand{\arraystretch}{1.14}
\begin{tabular}{@{}>{\raggedright\arraybackslash}p{202pt}rrrrr@{}}
\toprule
 & Applications & Ranks 1--3 & Ranks 4--10 & Ranks 11+ & All ranks \\
\midrule
\multicolumn{6}{@{}l}{\textit{Institutions hosting a co-PI/all institutions}} \\
Actual section only & 2,193 & 25/2,754 & 51/6,985 & 56/9,704 & 147/21,610 \\
Similar section only & 2,193 & 21/2,747 & 41/6,800 & 51/10,340 & 127/21,966 \\
\midrule
\multicolumn{6}{@{}l}{\textit{Actual minus similar section, per 1,000 institutions (95\% CI)}} \\
Application fixed effects only & 2,193 & 1.35 ($-$3.23 to 6.26) & 1.24 ($-$1.87 to 4.21) & 0.46 ($-$1.55 to 2.37) & 0.78 ($-$0.72 to 2.33) \\
Fit, institution size, and publication count added & 2,193 & 0.99 ($-$3.62 to 5.91) & 1.07 ($-$1.88 to 3.91) & 0.46 ($-$1.53 to 2.35) & 0.69 ($-$0.71 to 2.14) \\
Fully adjusted & 2,193 & 0.19 ($-$4.30 to 5.07) & 0.35 ($-$2.72 to 3.25) & $-$0.16 ($-$2.08 to 1.72) & $-$0.09 ($-$1.50 to 1.40) \\
\quad without sections assigned to an IRG by topic & 2,117 & 0.50 ($-$4.26 to 5.64) & 0.35 ($-$2.78 to 3.33) & $-$0.05 ($-$1.87 to 1.73) & 0.10 ($-$1.31 to 1.60) \\
\quad without former institutions of the other section & 2,193 & 0.36 ($-$4.47 to 5.22) & 0.08 ($-$3.01 to 3.11) & 0.15 ($-$1.68 to 1.89) & $-$0.02 ($-$1.54 to 1.53) \\
\quad field measures without standing reviewers' awards & 2,193 & 0.90 ($-$3.59 to 5.83) & 0.75 ($-$2.37 to 3.64) & 0.06 ($-$1.87 to 1.93) & 0.23 ($-$1.15 to 1.74) \\
\quad without the requirement on reviewer fit & 3,064 & $-$0.05 ($-$3.76 to 3.84) & 0.78 ($-$1.87 to 3.32) & 0.02 ($-$1.64 to 1.68) & 0.25 ($-$1.08 to 1.60) \\
\quad \quad application fixed effects only & 3,064 & 2.20 ($-$1.61 to 6.13) & 2.30 ($-$0.41 to 4.98) & 1.18 ($-$0.36 to 2.81) & 1.74 (0.40 to 3.12) \\
\quad three similar sections & 2,416 & 0.25 ($-$3.88 to 4.61) & $-$1.97 ($-$4.25 to 0.16) & $-$1.48 ($-$3.10 to 0.16) & $-$1.28 ($-$2.32 to $-$0.18) \\
\quad three similar sections, excluding standing reviewers' awards from field measures & 2,416 & 1.04 ($-$3.05 to 5.37) & $-$1.46 ($-$3.78 to 0.68) & $-$1.16 ($-$2.75 to 0.48) & $-$0.87 ($-$1.90 to 0.23) \\
\midrule
\multicolumn{6}{@{}l}{\textit{All funded applications, with or without an outside co-PI}} \\
Actual section only & 20,887 & 25/27,903 & 51/68,301 & 56/91,647 & 147/209,537 \\
Similar section only & 20,887 & 21/27,137 & 41/66,781 & 51/98,126 & 127/213,285 \\
Fully adjusted & 20,887 & 0.01 ($-$0.47 to 0.49) & 0.02 ($-$0.28 to 0.32) & $-$0.02 ($-$0.24 to 0.17) & $-$0.01 ($-$0.14 to 0.13) \\
\quad three similar sections & 22,990 & 0.01 ($-$0.39 to 0.43) & $-$0.20 ($-$0.45 to 0.02) & $-$0.16 ($-$0.35 to 0.01) & $-$0.13 ($-$0.25 to $-$0.02) \\
\quad three similar sections, excluding standing reviewers' awards from field measures & 22,990 & 0.10 ($-$0.31 to 0.52) & $-$0.14 ($-$0.40 to 0.09) & $-$0.13 ($-$0.31 to 0.05) & $-$0.09 ($-$0.21 to 0.03) \\
\bottomrule
\end{tabular}
\end{table}

\end{landscape}

\end{document}